\documentclass[11pt,a4paper]{article}

\usepackage[T1]{fontenc}
\usepackage[utf8]{inputenc}
\usepackage{lmodern}
\usepackage[margin=1in]{geometry}
\usepackage{microtype}
\usepackage{amsmath,amssymb}
\usepackage{graphicx}
\usepackage{xcolor}
\usepackage{booktabs,array,tabularx,makecell}
\usepackage[font=small,labelfont=bf,labelsep=period]{caption}
\usepackage{enumitem}
\usepackage{authblk}
\usepackage{float}
\usepackage{needspace}
\usepackage[numbers,sort&compress]{natbib}
\usepackage{url}
\usepackage[colorlinks=true,linkcolor=blue!55!black,citecolor=blue!55!black,urlcolor=blue!55!black]{hyperref}

\hypersetup{
  pdftitle={LLM-Agent Workflow for Automated Code-Compliant Preliminary Excavation Support Design with Cost-Effective Optimization},
  pdfauthor={Wen-Bo Chen, Jian-Da Deng, Yeui-Lung Lei, Pan Zhang, Dong Su, Wan-Huan Zhou, Xiang-Sheng Chen}
}

\providecommand{\doi}[1]{\href{https://doi.org/#1}{\nolinkurl{https://doi.org/#1}}}

\newcolumntype{L}[1]{>{\raggedright\arraybackslash}p{#1}}
\newcolumntype{Y}{>{\raggedright\arraybackslash}X}
\newcommand{\tablenote}[1]{\par\smallskip{\footnotesize\raggedright #1\par}}
\newcommand{\layer}[1]{\textcircled{\scriptsize #1}}

\newcounter{suppfile}
\newcommand{\suppfile}[3]{
  \refstepcounter{suppfile}%
  \section*{Supplementary File \thesuppfile: #1}%
  \addcontentsline{toc}{section}{Supplementary File \thesuppfile: #1}%
  \setcounter{subsection}{0}\setcounter{equation}{0}\setcounter{figure}{0}\setcounter{table}{0}%
  \renewcommand{\thesubsection}{#2\arabic{subsection}}%
  \renewcommand{\theequation}{#3.\arabic{equation}}%
  \renewcommand{\thefigure}{#3.\arabic{figure}}%
  \renewcommand{\thetable}{#3.\arabic{table}}%
  \renewcommand{\theHsubsection}{supp\thesuppfile.\arabic{subsection}}%
  \renewcommand{\theHequation}{supp\thesuppfile.\arabic{equation}}%
  \renewcommand{\theHfigure}{supp\thesuppfile.\arabic{figure}}%
  \renewcommand{\theHtable}{supp\thesuppfile.\arabic{table}}%
}

\title{\bfseries LLM-Agent Workflow for Automated Code-Compliant Preliminary Excavation Support Design with Cost-Effective Optimization}

\author[a,b,c]{Wen-Bo Chen}
\author[a,b,c]{Jian-Da Deng}
\author[a,d,*]{Yeui-Lung Lei}
\author[a,b,c]{Pan Zhang}
\author[a,b,c]{Dong Su}
\author[e]{Wan-Huan Zhou}
\author[a,b,c]{Xiang-Sheng Chen}
\affil[a]{College of Civil and Transportation Engineering, Shenzhen University, 518060, Shenzhen, China}
\affil[b]{State Key Laboratory of Intelligent Geotechnics and Tunnelling, Shenzhen University, 518060, Shenzhen, China}
\affil[c]{Key Laboratory of Coastal Urban Soil-Water Environmental Evolution, Ministry of Ecology and Environment (under construction), Shenzhen University, 518060, Shenzhen, China}
\affil[d]{Department of Civil and Environmental Engineering, The Hong Kong Polytechnic University, Hung Hom, Kowloon, Hong Kong, China}
\affil[e]{State Key Laboratory of Internet of Things for Smart City and Department of Civil and Environmental Engineering, University of Macau, Macau SAR, 999078, China}
\affil[*]{Corresponding author: \textup{\href{mailto:yeui-lung-cee.li@polyu.edu.hk}{\nolinkurl{yeui-lung-cee.li@polyu.edu.hk}}}}
\date{}

\begin{document}
\maketitle

\begin{abstract}
\noindent Excavation support system (ESS) design is a technically demanding, time-consuming, multi-stage task. This paper presents PIT (Pit-support Intelligent Team), a knowledge-driven LLM-agent workflow for preliminary ESS design. From a geotechnical investigation report, PIT automates site information extraction, code-compliant scheme generation, Particle Swarm Optimization-based cost optimization, multi-criteria decision-making-based scheme recommendation, design drawing generation, and report compilation. Domain knowledge is delivered progressively through task-specific Agent Skills, and the agents orchestrate deterministic calculation tools for stability and deformation checking and cost optimization. Evaluated on 20 geotechnical investigation reports with two independently developed LLMs, PIT achieved extraction F1 scores above 0.98, design pass rates above 94\%, and drawing accuracies above 97\%, completing preliminary design in approximately 1 h versus 2--3 working days manually. An ablation study indicates this reliability derives primarily from how knowledge and computation are organized around the model, rather than the model itself.

\end{abstract}

\section{Introduction}
\label{sec:introduction}

Excavation plays an important role in urban construction, including building foundations, metro systems, and utility tunnels. Excavation support systems (ESSs), whether temporary or permanent, must ensure excavation stability, protect adjacent structures, satisfy code requirements, and remain economically viable. ESS design is an iterative process involving site investigation interpretation, preliminary system selection, stability and deformation assessment, cost optimization, and design documentation~\cite{park2025end,yoo2024automated,huang2025intelligent,shin2009application,luo2015bim}. Traditionally, these tasks rely heavily on engineering judgment, while site information extraction, code-compliance checking, and documentation require substantial manual effort~\cite{park2025end,yoo2024automated}. Consequently, conventional ESS design is labor-intensive, inefficient, and susceptible to human error, making it increasingly difficult to meet the growing demands of urban development~\cite{yu2023development,zhang2025knowledge}.

Existing research based on rule-based and data-driven approaches has attempted to automate several tasks in the ESS design workflow, but each category of approach is subject to fundamental limitations. For information extraction, named entity recognition (NER) methods have been used to identify and extract geotechnical parameters from investigation reports~\cite{park2025end,yoo2024automated,shao2024integrated,zhang2016semantic}. However, these methods are sensitive to variations in report format and structure and lack the contextual understanding needed to interpret the engineering significance of extracted information. For preliminary ESS selection, expert systems and case-based reasoning encode domain knowledge into rule bases or repositories of prior cases~\cite{zhou2025named,yang2003expert}. However, their predefined logic is difficult to adapt to complex site conditions, and knowledge expansion requires substantial manual effort. Data-driven machine learning methods have subsequently been applied to learn selection patterns from data~\cite{huang2025intelligent,shin2009application,choi2010decision}. Roh et al.~\cite{roh2026hybrid} developed the Hybrid Automated Design of Excavation Support Systems (HADES), which recommends side-specific ESS components and design parameters through a multi-step machine learning pipeline and generates early-stage BIM models. Although these approaches improve design automation, their reliance on historical design patterns and predefined modelling rules limits generalizability across varying site conditions. Furthermore, the black-box nature of machine learning models reduces interpretability, while engineering design decisions must remain transparent, justifiable, and subject to safety verification.

Large language models (LLMs) have demonstrated significant potential across diverse science and engineering domains, including structural engineering~\cite{chen2025multi}, mechanical engineering~\cite{huang2025leveraging}, and software engineering~\cite{hou2024large}. Built on transformer architectures and trained on large-scale text corpora, LLMs support contextual understanding, complex reasoning, planning, and problem solving, offering an alternative to rule-based and data-driven engineering automation. Unlike pattern-based NER methods, LLMs can interpret unstructured text contextually; unlike conventional machine learning models, their reasoning process can be interrogated. However, LLMs lack intrinsic mechanisms for orchestrating multi-step workflows or executing actions beyond text generation. LLM-based agents address this limitation by invoking external tools through iterative reasoning--action cycles~\cite{yao2023react,wang2024survey}. Multi-agent systems extend this approach by assigning specialized agents to different workflow stages, providing a modular framework for engineering automation~\cite{hong2024metagpt,wu2024autogen,ni2024mechagents}.

In geotechnical engineering, LLM-based approaches have begun to demonstrate promise across a range of tasks, including information extraction~\cite{zhou2025named,ge2026leveraging}, risk assessment~\cite{wu2025future,areerob2025multimodal,wang2025integrated}, site characterization~\cite{qian2025large}, numerical simulation~\cite{kim2024chatgpt,kim2025chatgpt}, and automated design~\cite{xu2025multimodal,xu2025geollm}. For example, Ge et al.~\cite{ge2026leveraging} investigated LLM-based knowledge graph construction and question answering from unstructured geological reports. Xu et al.~\cite{xu2025geollm} introduced GeoLLM, a specialized LLM framework combining hybrid prompt engineering and a mathematical toolset for automated parameter extraction and single-pile bearing capacity and settlement calculations. Kim et al.~\cite{kim2024chatgpt,kim2025chatgpt} investigated LLM-driven code generation for geotechnical analyses, including seepage, slope stability, consolidation, and foundation settlement. Qian et al.~\cite{qian2025large} developed an LLM-empowered paradigm for automated site planning and geological characterization. Xu et al.~\cite{xu2025multimodal} constructed a multi-agent workflow processing multimodal inputs to perform bearing capacity checking and generate design drawings for shallow foundations. These studies demonstrate the potential of LLMs to interpret geotechnical information, coordinating analytical procedures, and generating engineering outputs. However, most existing applications remain focused on individual tasks or relatively constrained design scenarios, and the multi-stage workflow of excavation support design has not yet been systematically addressed.

ESS design presents a more integrated and constraint-intensive problem. Its workflow must coordinate site investigation interpretation, ESS screening, stability and deformation assessment, cost optimization, drawing generation, and report compilation. Roh et al.~\cite{roh2026hybrid} benchmarked general purpose LLMs for ESS component and design parameter recommendation, showing that direct LLM-based recommendations were substantially outperformed by machine learning models. This suggests that using LLMs directly as design predictors is insufficient for excavation support design. Instead, LLMs need to be embedded within a knowledge-grounded workflow in which design reasoning is constrained by engineering procedures, code requirements, and deterministic checking tools. How to realize such an integrated LLM-agent workflow for practical preliminary excavation support design remains insufficiently explored.

To address these gaps, this paper presents PIT (Pit-support Intelligent Team), an LLM-agent-based workflow for rapid preliminary ESS design. Built on LangGraph~\cite{langgraph2024}, PIT comprises four specialized agents---Extraction Agent, Design Agent, Drawing Agent, and Reporting Agent---that operate sequentially and exchange information through a shared artifact. From original geotechnical investigation reports, PIT generates code-compliant and cost-optimized design schemes, drawings, and a compiled report. The main contributions are as follows:

(1) \textbf{Developing an LLM-agent-based workflow for rapid preliminary excavation support design.} PIT takes raw geotechnical investigation reports as input and autonomously produces code-compliant and economically optimized designs, design drawings, and compiled reports through four specialized agents, significantly reducing turnaround time, demonstrating that its performance stems from architectural design rather than model-specific capabilities.

(2) \textbf{Proposing a knowledge-driven design process approach for safe, code-compliant, and cost-optimized design.} Guided by domain knowledge, PIT generates candidate schemes under design code constraints, invokes deterministic tools for stability and deformation checking, and uses Particle Swarm Optimization (PSO) for constrained cost optimization. In this approach, LLM reasoning is grounded in engineering procedures, code requirements, calculation results, and optimization constraints, reducing reliance on unconstrained text generation for safety-critical design decisions.

(3) \textbf{Maintaining transparency and interpretability throughout the workflow.} All intermediate outputs are visualized at each pipeline stage through a graphical user interface, and engineers can query design rationale through natural language interaction, ensuring automated decisions remain explainable and subject to human oversight.

\section{Methods}
\label{sec:methods}

PIT takes a geotechnical investigation report as input and produces a complied design report consisting of preliminary excavation system (ESS) designs. This is achieved through a pipeline of site information extraction, ESS design, technical drawing generation, and report compilation. The process is carried out by four specialized LLM agents---Extraction Agent, Design Agent, Drawing Agent, and Reporting Agent---operating in sequence (Fig.~\ref{fig:framework}).

\subsection{Agent Architecture}
\label{sec:agent-architecture}

All agents in PIT adopt the Reason-and-Act (ReAct) architecture~\cite{yao2023react}. Each agent operates through iterative cycles, reasoning over the available information to determine the next action, executing that action, and incorporating the returned results into subsequent reasoning. This loop governs how an agent proceeds through a task, but it does not by itself determine what information the agent reasons over or how reliably each action is performed.

Reliable preliminary ESS design imposes three requirements that a general-purpose LLM does not satisfy on its own. First, the design must be grounded in project-specific site conditions, which are documented in the geotechnical investigation report and are therefore unavailable to a model trained on a static corpus~\cite{gao2023retrieval}. Second, the design must follow established engineering practice, which comprises both procedural knowledge---the sequence in which components are designed, checked, and optimized---and prior knowledge such as design-code provisions and reference schemes. General-purpose LLMs possess only limited and unverifiable knowledge of these domain-specific requirements. Third, quantities such as stability safety factors, deformations, and construction costs must be obtained through reproducible computation, whereas values produced by probabilistic text generation are neither verifiable nor consistent across runs. These three requirements are addressed in PIT through two mechanisms: tools, which connect the agents to external resources and deterministic computation, and Agent Skills, which organize domain knowledge into procedural guidance for the design workflow.

\begin{table}[tbp]
  \centering
  \caption{Tools and toolsets employed in PIT}
  \label{tab:tools}
  \small
  \begin{tabularx}{\textwidth}{@{}L{2.6cm}L{3.1cm}L{2.0cm}Y@{}}
    \toprule
    Function group & Tool/Toolset & Agent & Description \\
    \midrule
    Project-information access & Get TOC & Extraction & Extracts the table of contents (TOC) from the report; invokes a vision-language model (VLM) when the table of contents is not digitally parseable \\
    \cmidrule(l){2-4}
     & Get Page Content & Extraction & Converts identified pages to Markdown via OCR and VLM analysis, preserving tabular structure \\
    \cmidrule(l){2-4}
     & Hybrid Retrieval & Extraction, Reporting & Retrieves targeted content by semantic and keyword search with reranking; invoked only to supplement fields identified as incomplete \\
    \midrule
    Knowledge access & Skill Access & Design & Lists and reads Skill files from the Skill library according to the current design stage and ESS type \\
    \cmidrule(l){2-4}
     & CodeBase Access & Drawing & Reads the reference drawing script corresponding to the ESS type from the CodeBase \\
    \midrule
    Engineering computation & Stability Checks & Design & Calculate safety factors for overall, anti-uplift, embedment, and seepage stability \\
    \cmidrule(l){2-4}
     & Deformation Check & Design & Calculates lateral retaining wall displacement and ground surface settlement \\
    \cmidrule(l){2-4}
     & PSO Cost Optimization & Design & Performs PSO to minimize construction cost under stability, deformation, and geometric constraints \\
    \cmidrule(l){2-4}
     & Cost Calculation & Design & Calculates construction cost from component quantities and unit rates \\
    \midrule
    Utilities & Python Shell & Drawing & Executes the generated drawing script \\
    \cmidrule(l){2-4}
     & Pandoc & Reporting & Converts the Markdown report to .docx format \\
    \bottomrule
  \end{tabularx}
\end{table}

Tools extend the Act step of the ReAct loop beyond text generation by connecting agents to external resources and processes. As summarized in Table~\ref{tab:tools}, PIT employs four tool groups. Project-information access tools retrieve site conditions from geotechnical investigation reports. Knowledge access tools directly retrieve curated engineering resources, including Agent Skills and reference drawing scripts, rather than through search. Engineering computation tools implement fixed algorithms for stability, deformation, cost, and optimization calculations, returning identical results for identical inputs. Utility tools support script execution and document format conversion. Thus, the tools provide deterministic operations, while agents determine which tools to invoke and when through their reasoning~\cite{yao2023react}.

\begin{figure}[tbp]
  \centering
  \includegraphics[width=\textwidth]{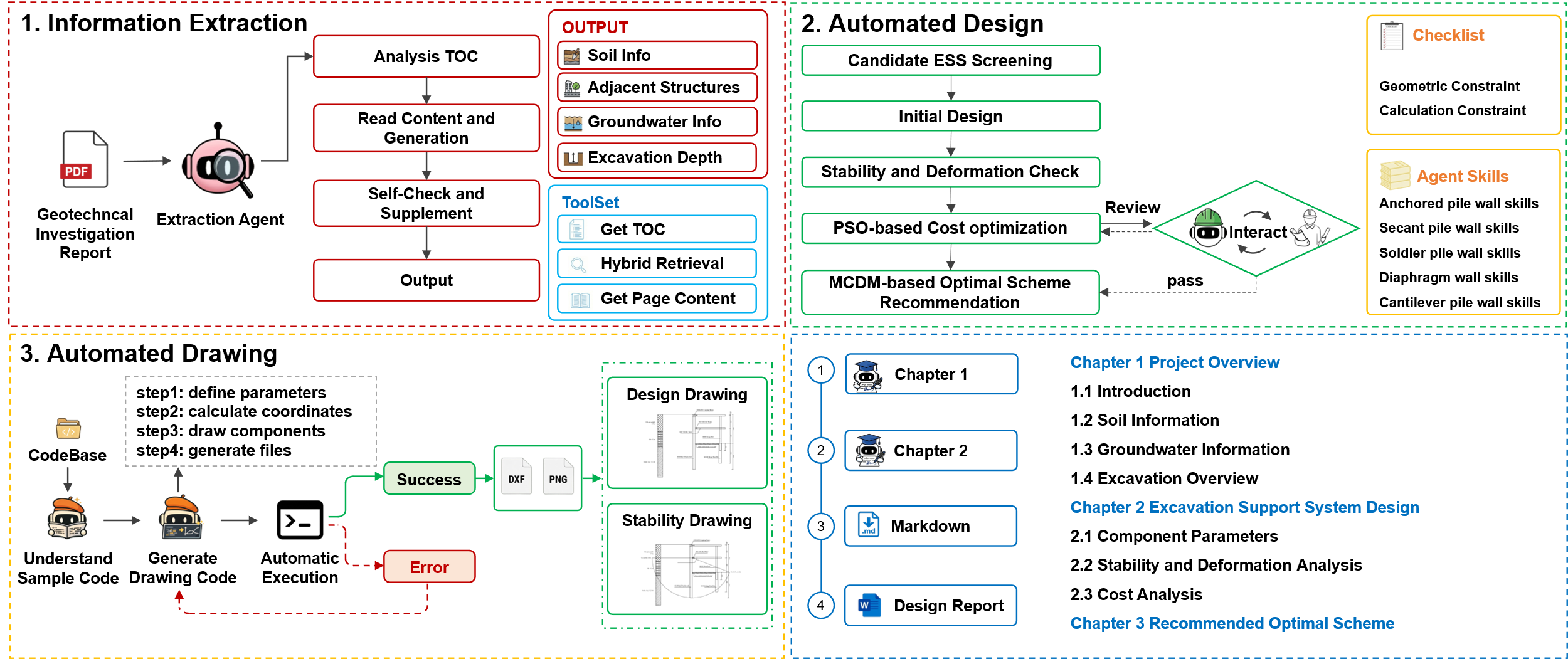}
  \caption{Pit-support Intelligent Team Framework}
  \label{fig:framework}
\end{figure}

Agent Skills organize domain knowledge into procedural guidance for the design workflow, thereby structuring the \emph{Reason} step of the ReAct loop. Each Skill specifies the sequence of design steps, the constraints and acceptance criteria that apply at each step, and the tools to be invoked, so that the agent follows an established engineering procedure rather than an unconstrained reasoning path~\cite{anthropic2025skills,xu2026agent,zhou2026comprehensive}. The Design Agent is provided with a library of Skills covering the individual stages of the design workflow and the requirements specific to each type of excavation support system (as listed in the second panel of Fig.~\ref{fig:framework}). Rather than being supplied as a single body of knowledge, Skills are read as the corresponding stage of the workflow is reached, so that the agent operates on the guidance applicable to the task at hand. Skills therefore act at a higher level than tools, determining which tools are invoked and in what order.

\subsection{Geotechnical Information Extraction}
\label{sec:geotechnical-information-extraction}

Geotechnical investigation reports are typically content-rich and in a form that is unstructured (not directly LLM-readable). Extraction Agent extracts geotechnical information required for excavation support system design from such reports. This includes excavation depth, adjacent structures, soil information, and groundwater information, and transforms it into structured JSON data. This process is accomplished through a four-stage workflow: analyzing the table of contents, reading relevant section content and generation, self-verification against a checklist, and supplementing missing items through targeted retrieval.

The workflow proceeds as follows. First, Extraction Agent identifies the organization of the report using the Get TOC tool. Second, utilizing the table of contents, the agent locates and retrieves the content of relevant sections containing engineering overview, site geology, and groundwater conditions using the Get Page Content tool. Third, the extracted outputs are verified against a checklist covering four required categories: excavation depth, adjacent structures, soil information, and groundwater information. Soil information is further verified by layer index (i.e., the assigned identifier for each soil layer) to ensure no individual stratum is omitted. Finally, where missing items are identified, the relevant contents are retrieved using the Hybrid Retrieval tool, which combines semantic and keyword search with reranking~\cite{glass2022re2g,luan2021sparse}. The third and fourth steps repeat until all checklist items are confirmed complete.

\subsection{Automated Design}
\label{sec:automated-design}

The Design Agent automates the excavation support system design based on the site information provided by the Extraction Agent. All designs are generated in compliance with \emph{JGJ~120-2012}~\cite{jgj120}---a Chinese building industry standard for support structures of building excavations. This process is accomplished through a five-stage workflow: excavation support system screening, knowledge-driven parameter generation, stability and deformation check, Particle Swarm Optimization (PSO)-based cost optimization, and post-optimization compliance checking, guided by a library of ESS-specific Agent Skills that organize domain knowledge for each stage.

\subsubsection{Excavation Support Systems Screening}
\label{sec:excavation-support-systems-screening}

The Design Agent screens five ESS types---secant pile wall, soldier pile wall, diaphragm wall, cantilever pile wall, and anchored pile wall---based on soil conditions, excavation depth, and adjacent structures. Table~\ref{tab:screening} summarizes the screening rules, including the applicability and limitations of each system. First, the agent identifies weak soil conditions that limit the applicability of low-stiffness systems. It then considers excavation depth, as deeper excavations generally require greater stiffness and deformation-control capacity. Finally, adjacent structures are considered: anchored pile walls are excluded near existing buildings, metro facilities, operating tunnels, or dense underground utilities because anchor installation may interfere with protected underground space or adjacent facilities. All systems meeting the screening criteria are retained as candidates, while those failing subsequent stability or deformation checks are removed..

\begin{table}[tbp]
  \centering
  \caption{Screening Rules for Excavation Support Systems}
  \label{tab:screening}
  \small
  \begin{tabularx}{\textwidth}{@{}L{3.2cm}Y@{}}
    \toprule
    Excavation Support Systems & Description \\
    \midrule
    cantilever pile wall & Applicable to shallow excavations ($<$ 5~m); suitable for stable soils; relatively poor stability and relatively large ground settlement and deformation~\cite{jgj120,lee2011stability} \\
    \addlinespace
    soldier pile wall & Applicable to deep excavations and all soil conditions; provides high stiffness but poor groundwater cut-off performance; additional dewatering or groundwater cut-off measures are required~\cite{choi2010decision,jgj120,yau1999inducing} \\
    \addlinespace
    diaphragm wall & Applicable to deep excavations and all soil conditions; suitable for high groundwater levels; provides high stiffness and groundwater cut-off capacity~\cite{elkelesh2023impact,wefki2025fuzzy} \\
    \addlinespace
    secant pile wall & Applicable to deep excavations and all soil conditions; suitable for high groundwater levels; provides high stiffness and groundwater cut-off capacity~\cite{elkelesh2023impact,wefki2025fuzzy} \\
    \addlinespace
    anchored pile wall & Applicable to deep excavations and stable soils; suitable where adjacent structures are limited; relatively large ground settlement and deformation may occur; poor groundwater cut-off performance, requiring additional dewatering or groundwater cut-off measures~\cite{jgj120,lee2022design} \\
    \bottomrule
  \end{tabularx}
\end{table}

\subsubsection{Knowledge-Driven Design Scheme Generation}
\label{sec:knowledge-driven-design-scheme-generation}

Design Agent generates detailed design schemes for each candidate ESS under the guidance of the corresponding Design Scheme Skill. The required design components for different ESSs are summarized in Table~\ref{tab:components}. At this stage, the purpose is to construct a code-informed initial design for subsequent calculation and optimization.

The Design Scheme Skill guides the Design Agent through a hierarchical component design sequence. The retaining wall and cut-off pile are designed first, followed by internal supports or anchors where applicable, and then auxiliary components such as the capping beam. This sequence is arranged according to the design priority among different components. For parameters that strongly depend on site conditions, such as the embedment depths of the retaining wall and cut-off pile, the Design Agent determines these parameters based on the extracted soil and groundwater information. Parameters such as pile diameter, pile spacing, internal strut or anchor cross-sections, and capping beam dimensions are selected from predefined feasible dimensions and adjusted according to the project conditions. The generated initial schemes are then passed to the subsequent stability checking, deformation checking and PSO-based cost optimization stage.

\subsubsection{Stability and Deformation Checking, Cost Optimization, and Code-Compliance Review}
\label{sec:stability-and-deformation-checking-cost-optimization-and-code-compliance-review}

This stage evaluates and optimizes the design schemes generated in the previous stage through three sequential phases: stability and deformation checking, PSO-based cost optimization, and code-compliance review.

In the first phase, the Design Agent activates stability and deformation check tools. These tools include stability checks based on limit equilibrium methods, lateral retaining wall displacement calculation based on the elastic method, and ground surface settlement calculation based on the parabolic method (Section~\ref{app:formulations} of Supplementary File~\ref{supp:1}). Stability checks cover overall, anti-uplift, embedment, and seepage stability. Each tool accepts standardized inputs, including excavation depth\footnote{If the excavation depth is reported as a range, the midpoint of the range is adopted as the default design depth; alternatively, the excavation depth can be specified through interaction.}, soil parameters\footnote{Soil parameters comprise layer thickness, unit weight ($\gamma$), friction angle ($\Phi$), cohesion ($c$), characteristic ultimate bond strength of anchor ($q_{sik}$). Layer thickness is taken as the average value reported in the geotechnical investigation report; where not provided, the midpoint of the reported thickness range is adopted. Mechanical parameters are taken directly from the geotechnical investigation report; where not provided, empirical values are adopted from the Design Scheme Skill.}, groundwater level\footnote{The groundwater level is taken as the average stable water table depth reported in the geotechnical investigation report; if the stable water table depth is reported as a range, the midpoint of the range is adopted.}, and component parameters. The tools return results such as safety factors, lateral retaining-wall displacement, ground surface settlement, critical embedment depths, and controlling construction stages. The critical embedment depth is the depth at which the corresponding stability or deformation requirement is just satisfied, while the controlling construction stage is associated with the minimum safety factor or maximum deformation.

\begin{figure}[tbp]
  \centering
  \includegraphics[width=\textwidth]{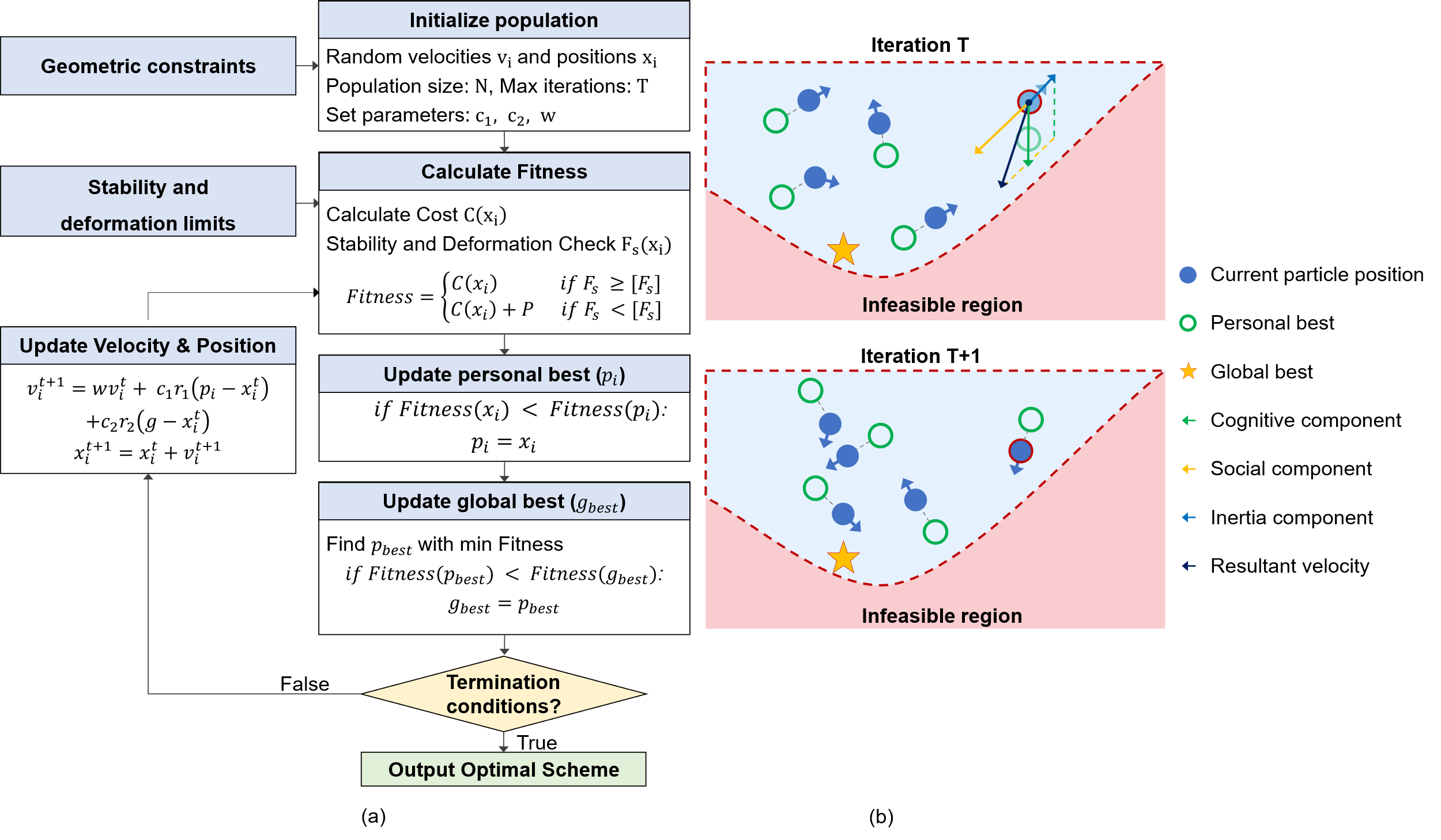}
  \caption{PSO framework for excavation support system design. (a) Algorithm flowchart with penalty-based fitness formulation. (b) Particle dynamics across successive iterations}
  \label{fig:pso}
\end{figure}

In the second phase, PSO is used to minimize construction cost subject to calculation-based constraints. PSO is a population-based metaheuristic that searches for optimal schemes through collective particle movement in the design space (Fig.~\ref{fig:pso})~\cite{kennedy1995particle,bratton2007defining,meng2024optimization,taiyari2020optimal}. The optimization problem is formulated as:
\begin{equation}
  \min_{x}\; C(x)
  \label{eq:objective}
\end{equation}
subject to
\begin{equation}
  \begin{split}
    & g_i(x) \geq g_{i,\mathrm{req}}, \\
    & i \in \{\text{overall, anti-uplift, embedment, seepage, lateral displacement, settlement}\}
  \end{split}
  \label{eq:constraints}
\end{equation}
where $C(x)$ is the construction cost, $g_i(x)$ represents the calculated performance indicators and $g_{i,\mathrm{req}}$ denotes the corresponding required values.

The fitness function adopts a penalty approach: feasible schemes are evaluated by cost, while infeasible schemes receive an additive penalty large enough to rank them worse than any feasible scheme, guiding the swarm toward the feasible region. Optimization variables vary by ESS type and are summarized in Table~\ref{tab:components}. Guided by the Design Agent Skill, the agent configures the PSO search strategy based on initial checking results. When the initial scheme is close to satisfying the requirements, the search favors local refinement; when it is under-designed or excessively conservative, broader exploration is encouraged~\cite{bratton2007defining,clerc2002particle}. PSO then returns optimized parameters, checking results, and construction cost. The detailed PSO formulation and hyperparameter configurations are provided in Section~\ref{app:pso} of Supplementary File~\ref{supp:1}.

In the third phase, the Design Agent reviews the optimized scheme for constraint violations. If stability or deformation constraints are violated, the agent adjusts PSO search bounds or hyperparameters and reruns optimization. If these constraints are satisfied but code-specified geometric requirements are violated, the agent directly revises the relevant component parameters, rechecks stability and deformation, and recalculates cost. This process continues until both calculation-based constraints and code requirements are satisfied. The resulting schemes and their costs then proceed to Engineer Review.

\begin{table}[p]
  \centering
  \caption{Design Components and PSO Optimization Variables for Different Excavation Support Systems}
  \label{tab:components}
  \footnotesize
  \begin{tabular}{@{}lll@{}}
    \toprule
    Excavation Support System & Required Design Components & Parameters Included in PSO \\
    \midrule
    Soldier pile wall & pile diameter, spacing, length & pile diameter, spacing, length \\
     & internal strut cross-section (W$\times$H), & internal strut cross-section (W$\times$H), \\
     & internal strut elevation, & internal strut elevation, \\
     & internal strut count, & internal strut count, \\
     & internal strut horizontal spacing, & internal strut horizontal spacing, \\
     & waling dimensions (W$\times$H), & waling dimensions (W$\times$H), \\
     & capping beam dimensions (W$\times$H), & capping beam dimensions (W$\times$H), \\
     & basal reinforcement depth, & basal reinforcement depth \\
     & cut-off pile diameter, spacing, length, &  \\
     & steel column diameter, &  \\
     & column pile diameter, length &  \\
    \midrule
    Secant pile wall & pile diameter, spacing, length & pile diameter, spacing, length \\
     & internal strut cross-section (W$\times$H), & internal strut cross-section (W$\times$H), \\
     & internal strut elevation, & internal strut elevation, \\
     & internal strut count, & internal strut count, \\
     & internal strut horizontal spacing, & internal strut horizontal spacing, \\
     & waling dimensions (W$\times$H), & waling dimensions (W$\times$H), \\
     & capping beam dimensions (W$\times$H), & capping beam dimensions (W$\times$H), \\
     & basal reinforcement depth, & basal reinforcement depth \\
     & steel column diameter, &  \\
     & column pile diameter, length &  \\
    \midrule
    Diaphragm wall & wall thickness, length & wall thickness, length \\
     & internal strut cross-section (W$\times$H), & internal strut cross-section (W$\times$H), \\
     & internal strut elevation, & internal strut elevation, \\
     & internal strut count, & internal strut count, \\
     & internal strut horizontal spacing, & internal strut horizontal spacing, \\
     & waling dimensions (W$\times$H), & waling dimensions (W$\times$H), \\
     & capping beam dimensions (W$\times$H), & capping beam dimensions (W$\times$H), \\
     & basal reinforcement depth, & basal reinforcement depth \\
     & steel column diameter, &  \\
     & column pile diameter, length &  \\
    \midrule
    Anchored pile wall & pile diameter, spacing, length & pile diameter, spacing, length \\
     & basal reinforcement depth, & basal reinforcement depth, \\
     & anchor elevation, & anchor elevation, \\
     & anchor count, & anchor count \\
     & number of strands per anchor, & number of strands per anchor, \\
     & anchor inclination, & anchor inclination, \\
     & anchor bond length, & anchor bond length, \\
     & anchor length, & anchor length, \\
     & anchor horizontal spacing, & anchor horizontal spacing, \\
     & capping beam dimensions (W$\times$H), & capping beam dimensions (W$\times$H), \\
     & basal reinforcement depth, & basal reinforcement depth \\
     & cut-off pile diameter, spacing, length, &  \\
     & steel column diameter, &  \\
     & column pile diameter, length &  \\
    \midrule
    Cantilever pile wall & pile diameter, spacing, length, & pile diameter, spacing, length \\
     & capping beam dimensions (W$\times$H), & capping beam dimensions (W$\times$H), \\
     & basal reinforcement depth, & basal reinforcement depth \\
     & cut-off pile diameter, spacing, length &  \\
    \bottomrule
  \end{tabular}
  \tablenote{W $\times$ H: width and height.}
\end{table}

\subsubsection{Engineer Review}
\label{sec:engineer-review}

The Engineer Review stage enables engineers to inspect and revise optimized design schemes through the GUI (Section~\ref{sec:graphical-user-interface}), which displays component specifications, stability and deformation checking results, and construction costs. Engineers can query the Design Agent in natural language about specific design decisions, with explanations based on extracted site conditions, code requirements, calculation results, and optimization constraints. If issues are identified, engineers can provide feedback, prompting the agent to adjust design parameters, PSO search bounds, or hyperparameters and re-execute optimization as necessary. Engineer Review serves as a mandatory quality gate: only schemes that have passed stability and deformation checks, code-compliance checks, and human review can proceed to drawing and report compilation.

\subsubsection{Optimal Scheme Recommendation Using MCDM}
\label{sec:optimal-scheme-recommendation-using-mcdm}

Selecting an ESS requires balancing safety, cost, construction schedule, adjacent structures, and environmental impact~\cite{wefki2025fuzzy,issa2022hybrid,jin2024integrating}. The Design Agent therefore applies multi-criteria decision-making (MCDM) to rank candidate schemes and recommend an optimal scheme. The criterion hierarchy draws on previous ESS selection studies. Issa et al.~\cite{issa2022hybrid} considered site characteristics, safety, cost, and environmental impact, with sub-criteria including soil conditions, groundwater level, excavation depth, construction cost, air pollution, noise, and vibration. Wefki et al.~\cite{wefki2025fuzzy} grouped soil and groundwater conditions, excavation depth, and adjacent buildings under safety, and construction cost and progress rate under cost.

Following these studies, this work defines three primary criteria: safety, cost, and environmental impact. Safety encompasses soil conditions, adjacent structures, groundwater level, excavation depth adaptability, stability, and deformation; cost includes construction cost and schedule; and environmental impact covers air pollution, noise, and vibration. The default primary weights are 0.60 for safety, 0.30 for cost, and 0.10 for environmental impact, reflecting the priority of safety while considering economic efficiency and construction disturbance (Table~\ref{tab:mcdm}). For each candidate scheme, the Design Agent scores each sub-criterion from 1 (poor) to 5 (excellent) based on ESS characteristics and component parameters, stability and deformation checking results, and construction cost. These scores are aggregated hierarchically using the specified weights, and the scheme with the highest overall score is recommended under the default weighting structure. An example of the MCDM scoring and scheme recommendation process is provided in \ref{app:report-ch3} of the exemplary excavation support system design report (Supplementary File~\ref{supp:2}), while the detailed scoring instructions are included in the corresponding Agent Skill (Supplementary File~\ref{supp:3}).

\begin{table}[tbp]
  \centering
  \caption{Default MCDM weights for optimal scheme recommendation}
  \label{tab:mcdm}
  \small
  \begin{tabular}{@{}llll@{}}
    \toprule
    Criteria & Weight & Sub-criteria & Weight \\
    \midrule
    Safety & 0.6 & Soil Conditions & 0.15 \\
     & & Adjacent Structures & 0.15 \\
     & & Groundwater Level & 0.15 \\
     & & Excavation Depth Adaptability & 0.15 \\
     & & Deformation & 0.20 \\
     & & Stability & 0.20 \\
    \midrule
    Cost & 0.3 & Construction Cost & 0.6 \\
     & & Construction Schedule & 0.4 \\
    \midrule
    Environmental Impact & 0.1 & Air Pollution & 0.3 \\
     & & Noise & 0.3 \\
     & & Vibration & 0.4 \\
    \bottomrule
  \end{tabular}
\end{table}

\subsection{Automated Drawing}
\label{sec:automated-drawing}

The Drawing Agent converts reviewed design schemes into ESS drawings by generating and executing Python scripts, producing editable DXF files and PNG images. The workflow comprises three stages: retrieving and understanding reference scripts from CodeBase, generating a drawing script adapted to the current design, and executing it through an iterative error-correction loop until successful completion.

In the first stage, the Drawing Agent retrieves a reference script from CodeBase, which organizes complete scripts by ESS type. Each script follows a standardized structure comprising parameter definition, coordinate calculation, component rendering, and file generation.

In the second stage, the Drawing Agent generates a new script following the reference structure. During parameter definition, design values from the reviewed scheme, including excavation depth, pile wall dimensions, internal strut or anchor configurations, and soil layer properties, are organized into a structured configuration class. During coordinate calculation, these parameters are converted into planar coordinates for structural components, soil layer interfaces, annotations, and critical slip surfaces derived from stability checking results. During component rendering, the Drawing Agent invokes component-library functions to render structural elements, critical slip surfaces, and dimension annotations at the calculated coordinates. The component library, manually developed by the authors following standard ESS drawing conventions, provides reusable, parameterized templates for pile walls, anchors, internal struts, and other components. Each template accepts geometric parameters and coordinates to generate the corresponding component. Drafting settings, including line weights, text heights, and annotation styles, follow engineering drawing conventions. Finally, the drawing is exported as an editable DXF vector file and a high-resolution PNG image for visual inspection and report compilation.

\begin{figure}[tbp]
  \centering
  \includegraphics[width=0.95\textwidth]{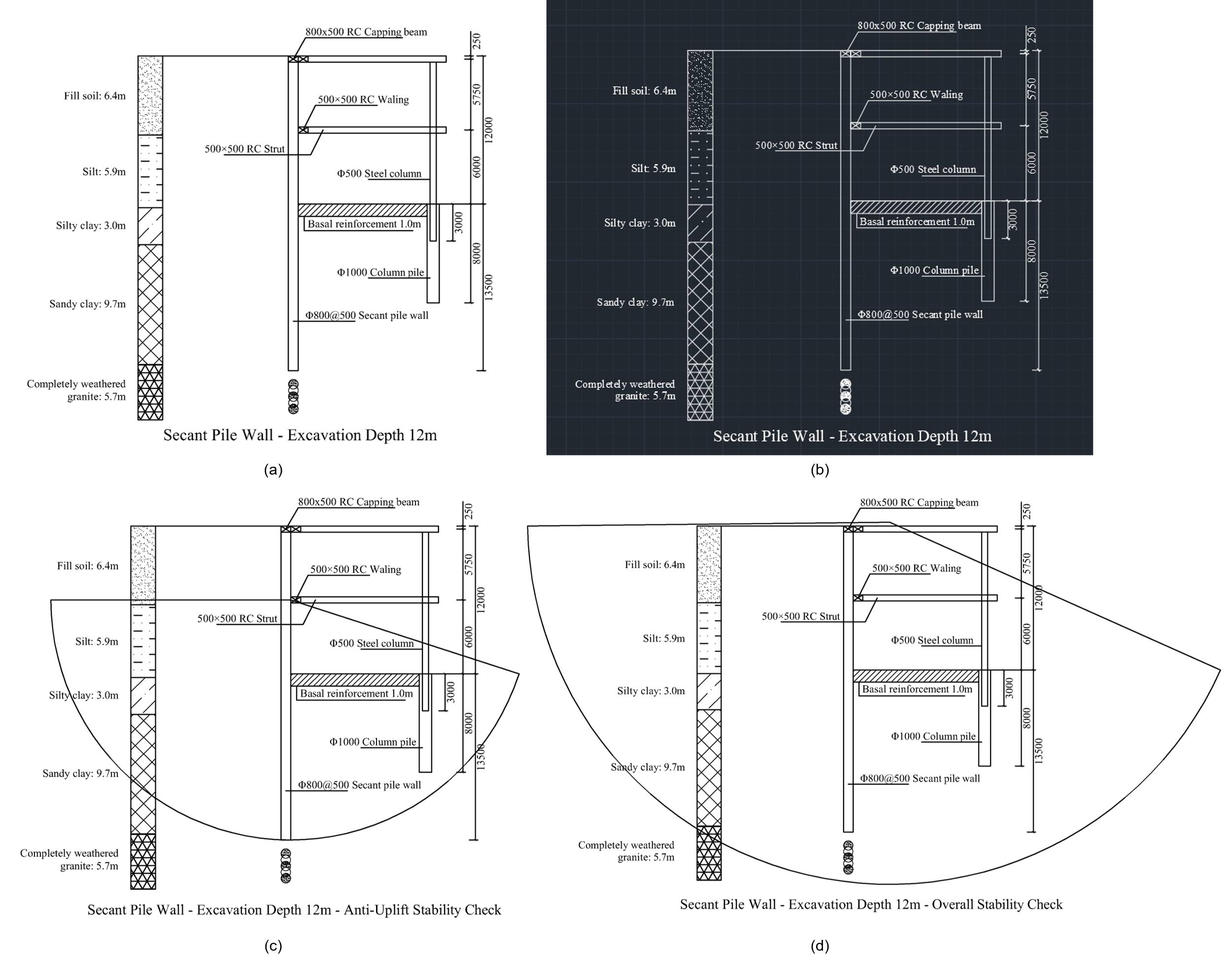}
  \caption{Representative excavation support design drawing generated by the Drawing Agent. (a) Design drawing (PNG); (b) design drawing (DXF); (c) anti-uplift stability check drawing; (d) overall stability check drawing.}
  \label{fig:drawing}
\end{figure}

In the third stage, the generated script is automatically executed in an isolated Python environment. If a syntax or runtime error occurs, the Python interpreter returns an error message specifying its type and code location. The Drawing Agent uses this feedback to locate and correct the problematic code before re-executing the script. This error-correction loop continues until execution succeeds. The resulting drawing is exported for visual inspection and report compilation. A representative excavation support design drawing generated by the Drawing Agent is shown in Fig.~\ref{fig:drawing}.

\subsection{Report Compilation}
\label{sec:report-compilation}

The Reporting Agent compiles outputs from preceding stages, including extracted site information, optimized design schemes, stability and deformation checking results, cost analysis, and design drawings, into a preliminary ESS design report. The report follows a standardized three-chapter template. Chapter 1 presents the project overview, including site conditions, groundwater conditions, and excavation information. Chapter 2 details the ESS design schemes, including component parameters, stability and deformation checking results, cost analysis, and design drawings. Chapter 3 presents the recommended optimal scheme. The Reporting Agent generates the report in Markdown format with embedded drawings and converts it into an editable Word file (.docx), preserving its structure for engineering review and modification.

\subsection{Graphical User Interface}
\label{sec:graphical-user-interface}

\begin{figure}[tbp]
  \centering
  \includegraphics[width=\textwidth]{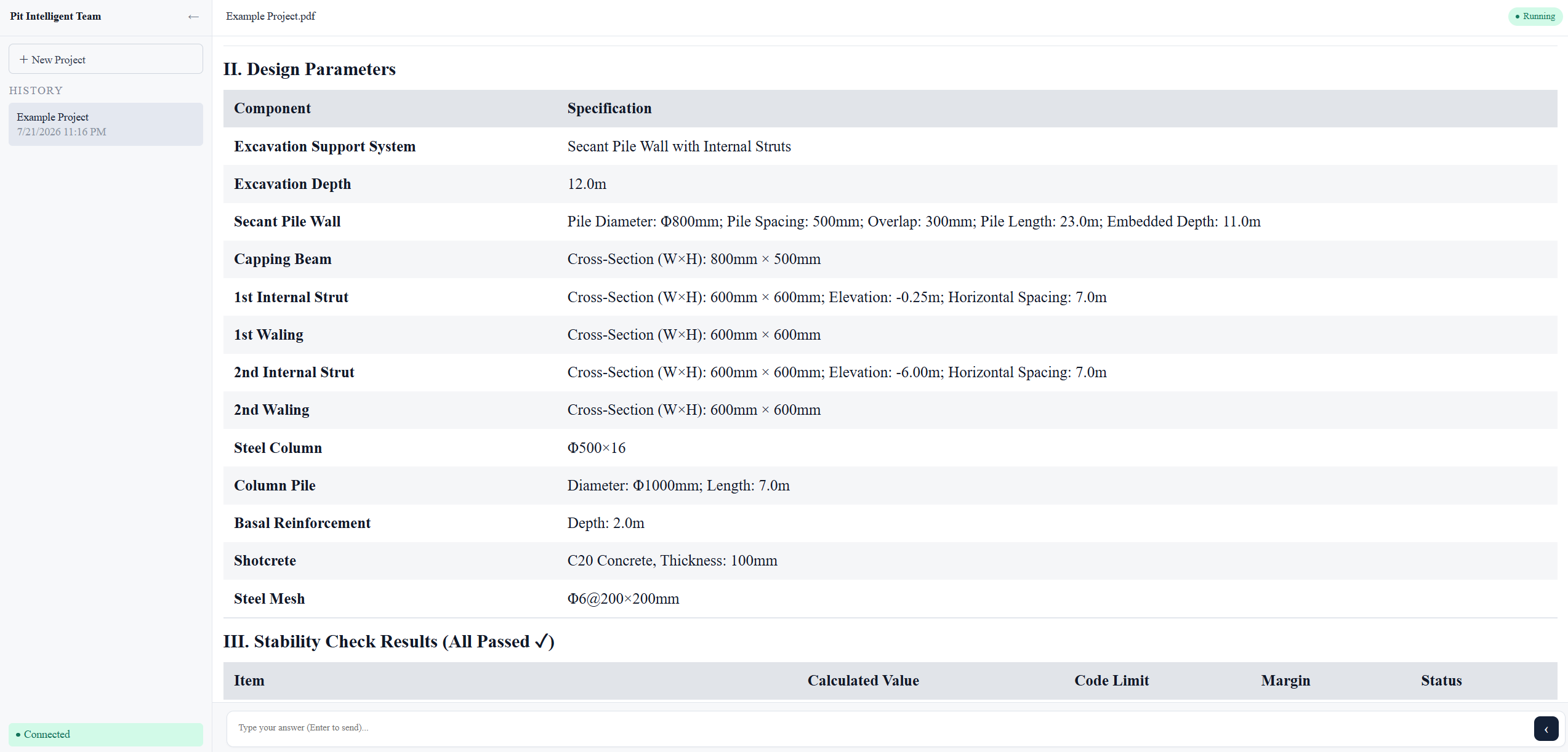}
  \caption{Graphical user interface of the proposed PIT system}
  \label{fig:gui}
\end{figure}

PIT incorporates a graphical user interface (GUI) that displays intermediate outputs throughout the workflow (Fig.~\ref{fig:gui}), supporting transparency and interpretability by allowing engineers to inspect results at each stage. During the design stage, engineers can interact directly with the Design Agent in natural language to query the rationale behind design decisions or provide correction instructions for re-optimization under revised constraints..

\section{Results}
\label{sec:results}

\subsection{System Performance}
\label{sec:system-performance}

PIT was evaluated on 20 geotechnical investigation reports covering excavation depths of 3--20~m and both soft-soil and non-soft-soil sites. To assess whether system performance depends on its architecture rather than a particular language model, the same agent system was tested with two independently developed LLMs, Claude Sonnet 4.5 (hereafter, Claude) and GLM-5 (hereafter, GLM)~\cite{zai2026glm5,anthropic2025sonnet}. For each report and LLM, the system was executed three times independently to assess output consistency under LLM stochasticity, yielding 120 runs in total (20 reports $\times$ 2 LLMs $\times$ 3 repetitions). Each run used only the original PDF report as input and autonomously generated a preliminary ESS design without Engineer Review.

\subsubsection{Information Extraction}
\label{sec:information-extraction}

\begin{figure}[tbp]
  \centering
  \includegraphics[width=0.85\textwidth]{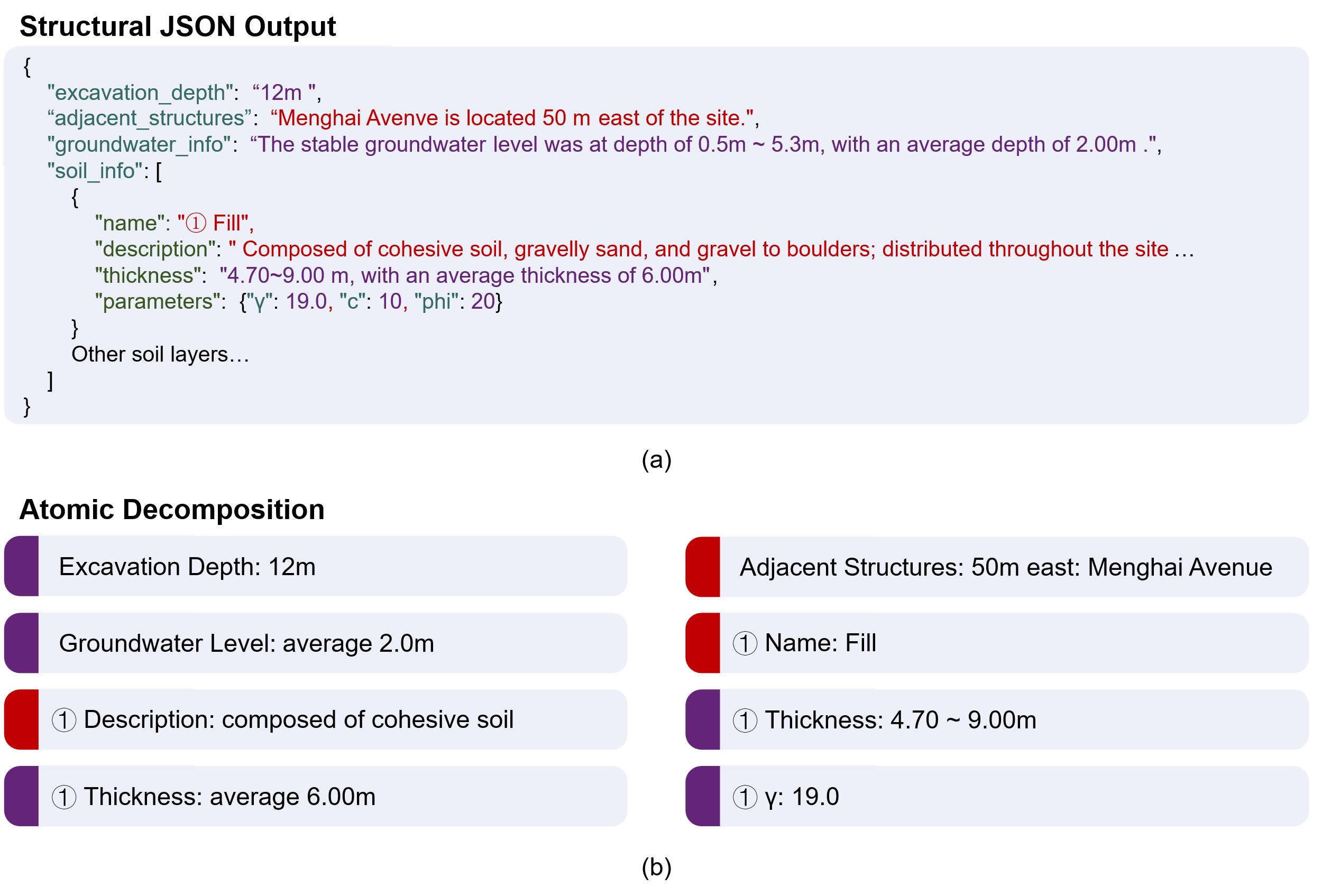}
  \caption{Representative information extraction output. (a) Structured JSON output; (b) atomic decomposition of the extracted information.}
  \label{fig:extraction}
\end{figure}

Extraction accuracy was evaluated using precision (P), recall (R), and F1 score~\cite{dagdelen2024structured}. Each extracted item was decomposed into independent atomic units, each containing a single piece of verifiable information~\cite{min2023factscore}. For example, a single soil layer's name, thickness, and each mechanical parameter were treated as separate units (Fig.~\ref{fig:extraction}). Each unit was verified against the original geotechnical investigation report by domain experts and labeled as true positive (TP, extracted and matching ground truth), false positive (FP, extracted but absent from or inconsistent with ground truth), or false negative (FN, present in ground truth but not extracted). Precision (P), recall (R), and F1 score were computed as follows:
\begin{equation}
  P = \frac{TP}{TP + FP}
  \label{eq:precision}
\end{equation}
\begin{equation}
  R = \frac{TP}{TP + FN}
  \label{eq:recall}
\end{equation}
\begin{equation}
  F1 = \frac{2PR}{P + R}
  \label{eq:f1}
\end{equation}
where precision is the proportion of extracted items that are correct, recall is the proportion of ground-truth items that are successfully extracted, and the F1 score is the harmonic mean of precision and recall, providing an overall measure of extraction correctness and completeness.

Precision, recall, and F1 scores were calculated for each geotechnical investigation report and averaged across all reports. Overall performance was evaluated by aggregating all extracted information units within each report, while category-specific performance was assessed for excavation depth, adjacent structures, soil information, and groundwater information. As shown in Table~\ref{tab:extraction}, both LLMs achieved high extraction accuracy, with overall F1 scores of 0.996 for Claude and 0.988 for GLM. This difference was mainly attributable to recall, as precision approached 1.000 for both models, indicating that omissions rather than incorrect extractions were the primary challenge, particularly in lengthy or information-dense reports~\cite{li2025level,ding2024improving}.

Extraction performance varied by category. Both models achieved F1 scores of 1.000 for excavation depth and groundwater information, which are typically reported as explicit numerical values in dedicated sections. False negatives were the predominant error type in adjacent-structure and soil-information extraction. The lower recall for adjacent structures can be attributed to relevant information being distributed across multiple report sections, including project overviews, site environment, surrounding facilities, and construction conditions. For soil information, omissions of physical and mechanical parameters and textual descriptions (e.g., appearance, composition, state, and classification) occurred at comparable levels. Thus, the Extraction Agent generally identified relevant soil and rock layers but did not always capture all information needed to describe them fully.

\begin{table}[tbp]
  \centering
  \caption{Information Extraction Performance Evaluation}
  \label{tab:extraction}
  \small
  \begin{tabular}{@{}lcccccc@{}}
    \toprule
    & \multicolumn{3}{c}{Claude} & \multicolumn{3}{c}{GLM} \\
    \cmidrule(lr){2-4}\cmidrule(l){5-7}
    Information Category & Precision & Recall & F1 Score & Precision & Recall & F1 Score \\
    \midrule
    Overall & 0.998 & 0.993 & 0.996 & 0.999 & 0.977 & 0.988 \\
    Excavation Depth & 1.000 & 1.000 & 1.000 & 1.000 & 1.000 & 1.000 \\
    Adjacent Structures & 1.000 & 0.977 & 0.985 & 0.983 & 0.948 & 0.962 \\
    Soil Info & 0.998 & 0.993 & 0.996 & 0.999 & 0.980 & 0.989 \\
    Groundwater Info & 1.000 & 1.000 & 1.000 & 1.000 & 1.000 & 1.000 \\
    \bottomrule
  \end{tabular}
\end{table}

\subsubsection{Computational Consistency Verification}
\label{sec:computational-consistency-verification}

To assess computational reliability, PIT's stability and deformation checking tools were compared with Qmstar, commercial excavation support analysis software, under identical inputs. Both adopt the analytical formulations specified in \emph{JGJ~120-2012}, with Qmstar serving as the reference. The comparison covered 156 cases and six calculations: anti-uplift, overall, embedment, and seepage stability; lateral retaining wall displacement; and ground surface settlement. Agreement was evaluated using signed-bias, absolute-error, and relative-error metrics (Section~\ref{app:metrics} of Supplementary File~\ref{supp:1}). As shown in Table~\ref{tab:qmstar}, only small discrepancies were observed across all six calculations. This computational fidelity ensures that downstream design decisions rely on accurate engineering calculations rather than LLM-generated approximations.

\begin{table}[tbp]
  \centering
  \caption{Computational consistency between PIT and Qmstar}
  \label{tab:qmstar}
  \small
  \begin{tabular}{@{}lrrrrrr@{}}
    \toprule
    & Anti-uplift & Overall & Embedment & Seepage & Lateral Displacement & Settlement \\
    \midrule
    MBE & 0.017 & $-$0.014 & $-$0.001 & 0.000 & $-$0.004~mm & $-$0.156~mm \\
    MAE & 0.034 & 0.032 & 0.002 & 0.001 & 0.033~mm & 0.166~mm \\
    RMSE & 0.047 & 0.049 & 0.008 & 0.003 & 0.070~mm & 0.204~mm \\
    MaxAE & 0.270 & 0.200 & 0.040 & 0.010 & 0.400~mm & 0.500~mm \\
    MedAE & 0.030 & 0.020 & 0.000 & 0.000 & 0.000~mm & 0.100~mm \\
    MRE (\%) & 1.315 & 1.428 & 0.086 & 0.029 & 0.828 & 0.996 \\
    MdRE (\%) & 1.061 & 0.959 & 0.000 & 0.000 & 0.000 & 0.924 \\
    RMSRE (\%) & 1.676 & 2.256 & 0.294 & 0.111 & 1.992 & 1.204 \\
    sMAPE (\%) & 1.306 & 1.446 & 0.087 & 0.029 & 0.819 & 1.002 \\
    \bottomrule
  \end{tabular}
\end{table}

\subsubsection{Automated Design Performance}
\label{sec:automated-design-performance}

Automated design performance was evaluated using stability, deformation, and geometric compliance checks. Stability and deformation checks assessed safety factors, lateral retaining-wall displacement, and ground surface settlement against their respective requirements. Geometric checks assessed code-specified component dimensions, spacing, and arrangement (Section~\ref{app:checklist} of Supplementary File~\ref{supp:1}). A scheme was classified as correct only if all requirements were satisfied. Automated design performance was quantified before Engineer Review using the design pass rate:
\begin{equation}
  PR_{\mathrm{design}} = \frac{N_{\mathrm{pass}}}{N_{\mathrm{total}}}
  \label{eq:pass-rate}
\end{equation}
where $N_{\mathrm{pass}}$ represents the number of generated designs satisfying all stability, deformation, and geometric constraint requirements, and $N_{\mathrm{total}}$ represents the total number of generated designs.

As shown in Table~\ref{tab:design}, PIT achieved high automated design pass rates with both LLMs, reaching 94.23\% with GLM and 97.62\% with Claude. The relatively low pass rate standard deviations, 6.88\% and 3.22\%, respectively, indicate that the automated design process remained stable across repeated runs. Analysis of the failed schemes showed that most failures were caused by geometric constraint violations rather than calculation violations.

This failure pattern reflects the different enforcement of calculation-based and geometric constraints. Dedicated tools evaluate stability and deformation against explicit numerical thresholds, enabling the Design Agent to retain compliant schemes and revise failures. Geometric requirements, however, are expressed as natural-language rules that the agent must interpret during design and revision. They often couple multiple parameters~\cite{roh2026hybrid}, for a secant pile wall, changing pile diameter requires adjusting pile spacing to preserve overlap and may also affect capping beam dimensions~\cite{zhang2025divide}. Such dependencies are difficult to maintain during iterative revisions. PSO reduces geometric violations by enforcing constraints on optimized variables, but relationships involving non-optimized parameters, such as cut-off pile diameter--spacing overlap, still depend on the agent's interpretation. Integrating deterministic geometric-checking tools could address these remaining inconsistencies.

\begin{table}[tbp]
  \centering
  \caption{Automated design performance}
  \label{tab:design}
  \small
  \begin{tabular}{@{}lcc@{}}
    \toprule
    & GLM & Claude \\
    \midrule
    Number of design schemes & 156 & 168 \\
    Number of passed design schemes & 147 & 164 \\
    Pass rate (\%) & 94.23 & 97.62 \\
    Standard deviation of pass rate (\%) & 6.88 & 3.22 \\
    Proportion of geometric violations (\%) & 88.89 & 100 \\
    Proportion of calculation violations (\%) & 11.11 & 0 \\
    Runtime per scheme (s) & 626.26 & 604.64 \\
    \bottomrule
  \end{tabular}
  \tablenote{Each LLM completed 60 independent runs, with each run producing multiple candidate ESS design schemes; consequently, 156 and 168 completed design schemes were obtained for GLM and Claude, respectively.}
\end{table}

\subsubsection{Automated Drawing Performance}
\label{sec:automated-drawing-performance}

Automated drawing accuracy was assessed visually by domain experts among the authors using two criteria: completeness and geometric accuracy. Completeness required all structural components, soil layers, critical slip surfaces, and annotations to be present. Geometric accuracy required component positions, soil layer boundaries, and dimensions to match the corresponding design scheme. Only drawings satisfying both criteria were classified as correct. Accuracy was calculated as follows:
\begin{equation}
  \mathrm{Acc}_{\mathrm{drawing}} = \frac{N_{\mathrm{drawing}}^{\mathrm{correct}}}{N_{\mathrm{drawing}}^{\mathrm{total}}}
  \label{eq:drawing-accuracy}
\end{equation}
where $N_{\mathrm{drawing}}^{\mathrm{correct}}$ is the number of drawings passing both check criteria and $N_{\mathrm{drawing}}^{\mathrm{total}}$ is the total number of generated drawings.

As shown in Table~\ref{tab:drawing}, PIT achieved high automated drawing accuracy, with Claude producing correct drawings for all completed schemes and GLM reaching an accuracy of 97.44\%. The four incorrect drawings generated by GLM were associated with parameter mapping or component completeness issues (column pile omission, inconsistent column pile length, incorrect pile spacing, and incorrect cut-off pile diameter). No script execution failure was observed. These results indicate that the Drawing Agent can generate executable drawings with high accuracy in the tested cases.

\begin{table}[tbp]
  \centering
  \caption{Automated drawing performance}
  \label{tab:drawing}
  \small
  \begin{tabular}{@{}lcccc@{}}
    \toprule
    & Number of drawings & Number of correct drawings & accuracy (\%) & Time/drawing (s) \\
    \midrule
    GLM & 156 & 152 & 97.44 & 175.24 \\
    Claude & 168 & 168 & 100 & 122.37 \\
    \bottomrule
  \end{tabular}
\end{table}

\subsection{Comparative and Ablation Analysis}
\label{sec:comparative-and-ablation-analysis}

\subsubsection{Extraction strategy comparison}
\label{sec:extraction-strategy-comparison}

To compare extraction strategies, three experimental settings were evaluated using Claude Sonnet 4.5 and GLM-5. The first two employed one-shot extraction with different PDF parsing methods: (1) programmatically extracting text from the original PDFs and providing it to the LLM, and (2) converting PDFs into Markdown before performing the same extraction procedure. The third used the proposed PIT framework, which identified relevant pages through the table of contents before processing them using the Extraction Agent workflow. The evaluation covered 20 geotechnical investigation reports, each processed three times under each setting with both LLMs..

\begin{figure}[tbp]
  \centering
  \includegraphics[width=\textwidth]{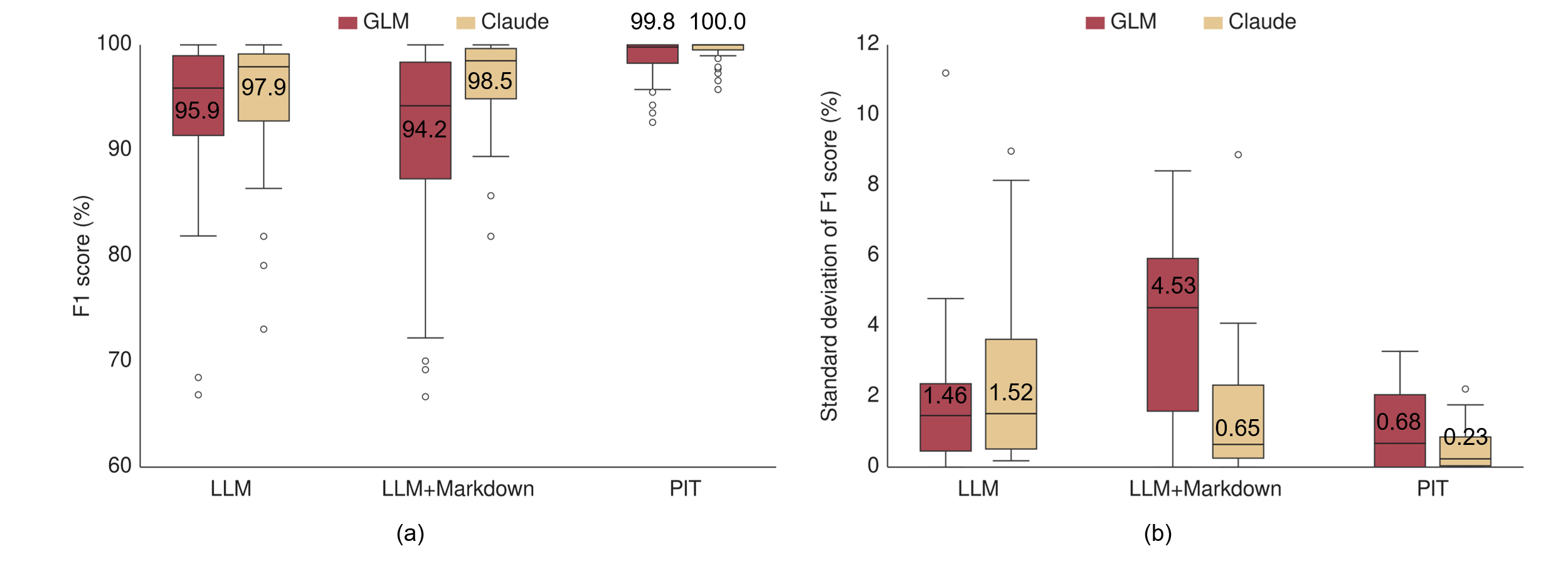}
  \caption{Information extraction performance under different experimental settings. (a) Distribution of F1 scores across projects and repeated runs. (b) Standard deviation of F1 scores across repeated runs.}
  \label{fig:f1}
\end{figure}

The comparative results are shown in Table~\ref{tab:strategy} and Fig.~\ref{fig:f1}. Both one-shot settings achieved high precision but lower recall, indicating that omissions dominated errors. Markdown conversion improved precision for both LLMs, suggesting that preserving tabular structure helped reduce extraction errors. However, its effect on recall was inconsistent: recall decreased markedly for GLM but changed little for Claude. This indicates that format conversion alone cannot reliably prevent missing required information. By contrast, PIT increased both precision and recall and achieved the highest F1 scores. Compared with plain-text one-shot extraction, recall rose from 0.920 to 0.977 for GLM and from 0.944 to 0.993 for Claude, indicating fewer omissions. The boxplots show higher median F1 scores (0.998 for GLM; 1.000 for Claude) and smaller interquartile ranges (0.017 and 0.005), indicating more consistent performance across reports. Repeated-run variability also declined: the median standard deviation of F1 decreased from 1.46\% to 0.68\% for GLM and from 1.52\% to 0.23\% for Claude. Overall, PIT improved extraction accuracy, completeness, and reproducibility under LLM stochasticity.

\begin{table}[tbp]
  \centering
  \caption{Information extraction performance under different experimental settings}
  \label{tab:strategy}
  \small
  \begin{tabular}{@{}lcccccc@{}}
    \toprule
    & \multicolumn{2}{c}{LLM} & \multicolumn{2}{c}{LLM+Markdown} & \multicolumn{2}{c}{PIT} \\
    \cmidrule(lr){2-3}\cmidrule(lr){4-5}\cmidrule(l){6-7}
    & GLM & Claude & GLM & Claude & GLM & Claude \\
    \midrule
    time (s) & 42.23 & 72.68 & 47.02 & 75.15 & 591.45 & 590.95 \\
    input tokens (k) & 23.8 & 35.0 & 37.2 & 42.2 & 226.4 & 323.3 \\
    output tokens (k) & 3.3 & 5.0 & 1.9 & 5.1 & 7.7 & 11.6 \\
    Precision & 0.971 & 0.976 & 0.985 & 0.991 & 0.999 & 0.998 \\
    Recall & 0.920 & 0.944 & 0.870 & 0.947 & 0.977 & 0.993 \\
    F1 score & 0.941 & 0.958 & 0.919 & 0.967 & 0.988 & 0.996 \\
    \bottomrule
  \end{tabular}
\end{table}

In one case, a 103-page report containing 84,900 Chinese characters expanded to 528,756 plain-text characters after Markdown conversion, because table structures and layout information were represented explicitly in plain text. This exceeded the maximum input length of both LLMs evaluated in this study, causing the LLM+Markdown setting to fail. PIT mitigates this failure mode by first locating relevant sections through the table of contents and then processing only the selected pages, making the workflow more suitable for lengthy geotechnical investigation reports.

The improved extraction performance came at increased computational cost due to additional page localization, targeted retrieval, and self-checking. Compared with one-shot extraction, PIT required approximately an order of magnitude longer runtime and greater token consumption, with runtime increasing from 42.23 to 591.45 s for GLM and from 72.68 to 590.95 s for Claude. Nevertheless, table-of-contents-based localization mitigated context-length failures by focusing on relevant sections, while checklist-based verification and targeted retrieval reduced omissions. These mechanisms improved extraction accuracy and run-to-run stability despite the higher computational cost. Given that incomplete or incorrect site information can propagate into downstream design and safety checks, this trade-off is considered acceptable for safety-critical ESS design.

\subsubsection{Design component ablation}
\label{sec:design-component-ablation}

An ablation study used a 2 $\times$ 2 factorial design to evaluate Agent Skills and PSO-based cost optimization independently (Table~\ref{tab:ablation-config}): Four configurations were tested: PIT (both), w/o Agent Skills (PSO only), w/o PSO (Agent Skills only), and baseline ReAct (neither). Under identical inputs and design tasks, configurations were compared using pass rate, pass-rate standard deviation, violation type, and relative cost. PIT versus w/o Agent Skills assessed progressive, task-specific knowledge delivery; PIT versus w/o PSO assessed PSO-based constrained optimization. In baseline ReAct, domain knowledge was supplied as a static system prompt, and design parameters were adjusted iteratively based on feedback.

\begin{table}[tbp]
  \centering
  \caption{Component configurations for the automated design ablation study}
  \label{tab:ablation-config}
  \small
  \begin{tabularx}{\textwidth}{@{}L{2.6cm}L{1.3cm}L{0.9cm}Y@{}}
    \toprule
    Configuration & Agent Skills & PSO & Description \\
    \midrule
    baseline ReAct agent & No & No & Domain knowledge was provided in the system prompt, and cost optimization was performed through iterative parameter adjustment based on checking and cost feedback. \\
    \addlinespace
    w/o Agent Skills & No & Yes & Domain knowledge was provided in the system prompt, while cost optimization was performed using PSO. \\
    \addlinespace
    w/o PSO & Yes & No & Domain knowledge was progressively provided through task-specific Agent Skills, and cost optimization was performed through iterative parameter adjustment based on checking and cost feedback. \\
    \addlinespace
    PIT & Yes & Yes & Domain knowledge was progressively provided through task-specific Agent Skills, while cost optimization was performed using PSO. \\
    \bottomrule
  \end{tabularx}
\end{table}

As shown in Table~\ref{tab:ablation}, PIT improved design feasibility, run-to-run stability, and cost efficiency over baseline ReAct despite access to the same domain knowledge and deterministic tools. Pass rates rose from 56.05\% to 94.23\% for GLM and from 86.44\% to 97.62\% for Claude, while pass-rate standard deviations fell from 31.32\% to 6.88\% and from 18.88\% to 3.22\%, respectively. Relative costs declined by 40\% and 37\%, respectively. These results indicate that PIT more reliably converts available knowledge into compliant, economical schemes.

The comparison between PIT and w/o Agent Skill isolates the effect of domain knowledge organization. While both settings used the same knowledge, w/o Agent Skill provided it as a single system prompt, whereas PIT delivered it progressively through ESS- and stage-specific Agent Skills~\cite{xu2026agent}. PIT increased pass rates from 79.19\% to 94.23\% for GLM and from 90.48\% to 97.62\% for Claude, while reducing pass-rate standard deviations from 21.43\% to 6.88\% and from 14.80\% to 3.22\%, respectively. These results indicate that progressive, task-specific knowledge delivery improved design reliability and run-to-run stability.

Comparing PIT with w/o PSO demonstrates the importance of deterministic optimization for design reliability and cost efficiency. PIT reduced relative costs by 43.9\% for GLM and 36.4\% for Claude, while increasing pass rates from 63.46\% to 94.23\% and from 88.33\% to 97.62\%, respectively. Pass-rate standard deviations also decreased from 29.51\% to 6.88\% for GLM and from 19.25\% to 3.22\% for Claude. Without PSO, all failed schemes involved geometric violations, indicating that iterative agent-driven parameter adjustments could introduce conflicts among coupled constraints. By incorporating these constraints into optimization, PSO restricted the search toward feasible designs and reduced geometric violations.

\begin{table}[tbp]
  \centering
  \caption{Ablation results for automated design}
  \label{tab:ablation}
  \small
  \begin{tabularx}{\textwidth}{@{}ll*{5}{>{\centering\arraybackslash}X}@{}}
    \toprule
    & & Pass Rate (\%) & Pass Rate SD (\%) & geometric violations (\%) & calculation violations (\%) & Relative Cost \\
    \midrule
    baseline ReAct & GLM & 56.05 & 31.32 & 98.55 & 2.90 & 1.00 \\
     & Claude & 86.44 & 18.88 & 100.00 & 0.00 & 1.00 \\
    \addlinespace
    w/o AgentSkill & GLM & 79.19 & 21.43 & 90.32 & 9.68 & 0.71 \\
     & Claude & 90.48 & 14.80 & 100.00 & 0.00 & 0.60 \\
    \addlinespace
    w/o PSO & GLM & 63.46 & 29.51 & 100.00 & 0.00 & 1.07 \\
     & Claude & 88.33 & 19.25 & 100.00 & 0.00 & 0.99 \\
    \addlinespace
    PIT & GLM & 94.23 & 6.88 & 88.89 & 11.11 & 0.60 \\
     & Claude & 97.62 & 3.22 & 100.00 & 0.00 & 0.63 \\
    \bottomrule
  \end{tabularx}
  \tablenote{Note: Multiple violation categories can occur in a single failed scheme; therefore, the reported proportions are not mutually exclusive.}
\end{table}

Overall, the ablation results demonstrate that LLM-based agents can effectively serve as knowledge interpreters and workflow coordinators in engineering design tasks, while deterministic algorithms provide essential support for precise optimization and constraint handling. The combination of structured knowledge delivery and deterministic optimization contributes to more reliable LLM-agent-based engineering design workflows. Additional analyses of input parameter sensitivity and error propagation due to missing information are provided in Section~\ref{app:sensitivity} of Supplementary File~\ref{supp:1}.

\section{Conclusions}
\label{sec:conclusions}

Excavation support system (ESS) design is technically demanding and labor-intensive. Its workflow spans several interdependent stages; each requires extensive engineering judgment. This paper presented PIT (Pit-support Intelligent Team), an LLM-agent-based workflow for automated preliminary ESS design. From a raw geotechnical investigation report, PIT extracts site information, generates code-checked and cost-optimized design schemes, ranks them through multi-criteria decision making, produces design drawings, and compiles a design report. Evaluated on 20 reports with two independently developed backbones, GLM-5 and Claude Sonnet 4.5, PIT achieved extraction F1 scores above 0.98, design pass rates above 94\%, and drawing accuracies above 97\%. The full process took approximately 1 h, against 2--3 working days manually.

These results demonstrate the effectiveness of progressively delivered Agent Skills and deterministic tools for stability and deformation checking and cost optimization. In the ablation study, baseline ReAct, which received domain knowledge as a single static prompt and adjusted design parameters iteratively, achieved pass rates of 56.05\% for GLM and 86.44\% for Claude, with considerable run-to-run variation. PIT increased these rates to 94.23\% and 97.62\%, respectively, reduced variation, and narrowed the inter-model gap from 30.4 to 3.4 percentage points. Delegating optimization to PSO further reduced construction costs and geometric constraint violations associated with agent-driven parameter adjustment. Design reliability therefore depends primarily on how engineering knowledge and computation are organized around the model, and only secondarily on the model itself.

PIT is intended to reduce repetitive effort in preliminary design, not to replace professional judgment. Final decisions, safety evaluation, approval, and responsibility remain with qualified engineers and their organizations, particularly where formal review or a professional stamp is required. Because intermediate outputs are retained at every stage, engineers can inspect extracted information, examine calculation results, query design rationale, and request re-optimization. PIT should therefore be regarded as a decision-support framework operating under human oversight.

Several limitations should be acknowledged. First, PIT addresses preliminary design only; detailed design tasks such as reinforcement detailing, construction sequencing, and monitoring design are outside its scope. Second, the generated schemes were evaluated against code compliance rather than against engineer-produced designs or field performance, so the practical adequacy of the output remains to be established. Third, the implementation is based on JGJ~120-2012 and supports five common ESS types; other code systems or support types require corresponding additions to domain knowledge, calculation tools, optimization variables, and drawing templates. Future work should therefore benchmark PIT against engineer-produced designs, strengthen input verification, and extend the framework to additional design stages, code systems, and support types.

\section*{Data availability}
Additional methodological details and analyses, an exemplary excavation support system design report, and the prompts and Agent Skills used in this study are provided in Supplementary Files~\ref{supp:1}--\ref{supp:3}, respectively.

\section*{Declaration of competing interest}
The authors declare the following financial interests/personal relationships which may be considered as potential competing interests: Wenbo Chen reports financial support was provided by National Natural Science Foundation of China. Wenbo Chen reports financial support was provided by Department of Science and Technology of Guangdong Province. Wenbo Chen reports financial support was provided by Science, Technology and Innovation Bureau of Shenzhen Municipality. If there are other authors, they declare that they have no known competing financial interests or personal relationships that could have appeared to influence the work reported in this paper.

\section*{Acknowledgements}
This research was supported by a grant (52578418) from National Natural Science Foundation of China. The authors also acknowledge the financial support from the Guangdong Basic and Applied Basic Research Fund (2025A1515011924, 2026A1515010812), Shenzhen Science and Technology Program (JCYJ20250604181637050).

\bibliographystyle{unsrtnat}
\bibliography{refs}

\clearpage
\newlist{checklist}{enumerate}{1}
\setlist[checklist]{label=(\arabic*),leftmargin=2.6em,itemsep=0pt,parsep=0pt,topsep=2pt}
\newlist{where}{itemize}{1}
\setlist[where]{label={},leftmargin=1.2em,itemsep=1pt,parsep=0pt,topsep=3pt}

\suppfile{Methodology}{S}{S}
\label{supp:1}

\subsection{Automation Design Checklist}
\label{app:checklist}

\paragraph*{Secant Pile Wall}
\begin{checklist}
  \item Pile diameter $\leq$ 1500~mm.
  \item Pile diameter $\geq$ 800~mm.
  \item Secant overlap $\geq$ 200~mm.
  \item Embedment depth $\geq$ 0.7$H$, where $H$ is the excavation depth.
  \item Capping beam width = the pile wall diameter.
  \item Capping beam height $\geq$ 0.6 $\times$ capping beam width.
  \item The vertical spacing between adjacent internal struts must be between 4.0~m and 6.0~m.
  \item The distance from the lowest internal strut to the pit bottom must be between 4.0~m and 6.0~m.
  \item The horizontal spacing of internal struts must be between 4.0~m and 8.0~m.
  \item The section height of internal struts $\geq$ 500~mm.
  \item Column pile embedment depth $\geq$ 5~m.
  \item Lengths must be in 0.5~m increments and member dimensions in 100~mm increments.
\end{checklist}

\paragraph*{Diaphragm Wall}
\begin{checklist}
  \item Wall thickness is restricted to four specifications only: 600~mm, 800~mm, 1000~mm, and 1200~mm.
  \item Embedment depth $\geq$ 0.7$H$, where $H$ is the excavation depth.
  \item Capping beam width = the wall thickness.
  \item Capping beam height $\geq$ 0.6 $\times$ capping beam width.
  \item Capping beam height shall be set in 100~mm increments.
  \item The vertical spacing between adjacent internal struts must be between 4.0~m and 6.0~m.
  \item The distance from the lowest internal strut to the pit bottom must be between 4.0~m and 6.0~m.
  \item The horizontal spacing of internal struts must be between 4.0~m and 8.0~m.
  \item The section height of internal struts $\geq$ 500~mm.
  \item Column pile embedded depth $\geq$ 5~m.
  \item Lengths shall be in 0.5~m increments and member dimensions in 100~mm increments.
\end{checklist}

\paragraph*{Soldier Pile Wall}
\begin{checklist}
  \item Pile diameter $\geq$ 400~mm.
  \item Pile diameter $\leq$ 1500~mm.
  \item Pile spacing $\leq$ 2.0 $\times$ pile diameter.
  \item Embedment depth $\geq$ 0.7$H$, where $H$ is the excavation depth.
  \item Capping beam width = the pile wall diameter.
  \item Capping beam height $\geq$ 0.6 $\times$ capping beam width.
  \item The vertical spacing between adjacent internal struts must be between 4.0~m and 6.0~m.
  \item The distance from the lowest internal strut to the pit bottom must be between 4.0~m and 6.0~m.
  \item The horizontal spacing of internal struts must be between 4.0~m and 8.0~m.
  \item The section height of internal struts $\geq$ 500~mm.
  \item For excavation depth $\leq$ 10~m, the overlap width of the cut-off pile must be $\geq$ 150~mm.
  \item For excavation depth between 10~m and 15~m, the overlap width of the cut-off pile must be $\geq$ 200~mm.
  \item For excavation depth $>$ 15~m, the overlap width of the cut-off pile must be $\geq$ 250~mm.
  \item Lengths shall be in 0.5~m increments and member dimensions in 100~mm increments.
  \item Column pile embedment depth $\geq$ 5~m.
  \item Lengths shall be in 0.5~m increments and member dimensions in 100~mm increments.
\end{checklist}

\paragraph*{Anchored Pile Wall}
\begin{checklist}
  \item Pile diameter $\geq$ 400~mm.
  \item Pile diameter $\leq$ 1500~mm.
  \item Pile spacing $\leq$ 2.0 $\times$ pile diameter.
  \item Embedment depth $\geq$ 0.7$H$, where $H$ is the excavation depth.
  \item Capping beam width = the pile wall diameter.
  \item Capping beam height $\geq$ 0.6 $\times$ cap beam width.
  \item The vertical spacing of anchors $\geq$ 2.0~m.
  \item The recommended vertical spacing of ground anchors is 2.0~m to 3.5~m.
  \item The horizontal spacing of ground anchors must be $\geq$ 1.5~m.
  \item The recommended horizontal spacing of ground anchors is 1.5~m to 2.5~m.
  \item The anchor inclination angle shall be set in 5$^\circ$ increments.
  \item The anchor inclination angle $\geq$ 10$^\circ$.
  \item The anchor inclination angle $\leq$ 45$^\circ$.
  \item The distance from the lowest ground anchor to the pit bottom $\geq$ 2.0~m.
  \item The distance from the lowest ground anchor to the pit bottom $\leq$ 3.5~m.
  \item The bonded length of each anchor must penetrate into a stable soil layer.
  \item For excavation depth $\leq$ 10~m, the overlap width of the cut-off pile must be $\geq$ 150~mm.
  \item For excavation depth between 10~m and 15~m, the overlap width of the cut-off pile $\geq$ 200~mm.
  \item For excavation depth $>$ 15~m, the overlap width of the cut-off $\geq$ 250~mm.
  \item Lengths shall be in 0.5~m increments and member dimensions in 100~mm increments.
\end{checklist}

\paragraph*{Cantilever Pile Wall}
\begin{checklist}
  \item Pile wall diameter $\geq$ 600~mm.
  \item Pile spacing $\leq$ 2.0 $\times$ pile diameter.
  \item Embedment depth $\geq$ 0.7$H$, where $H$ is the excavation depth.
  \item Capping beam width = the pile wall diameter.
  \item Capping beam height $\geq$ 0.6 $\times$ cap beam width.
  \item For excavation depth $\leq$ 10~m, the overlap width of the cut-off pile must be $\geq$ 150~mm.
  \item For excavation depth between 10~m and 15~m, the overlap width of the cut-off pile $\geq$ 200~mm.
  \item For excavation depth $>$ 15~m, the overlap width of the cut-off $\geq$ 250~mm.
  \item Lengths shall be in 0.5~m increments and member dimensions in 100~mm increments.
\end{checklist}

\subsection{Formulations for Stability and Deformation Checks}
\label{app:formulations}

This appendix presents the formulations implemented in the stability and deformation check tools invoked by the Design Agent, including overall stability, anti-uplift stability, embedment stability, seepage stability, horizontal displacement of the retaining structure, and ground surface settlement. ESSs are classified into three safety grades. Grade~I corresponds to cases where failure of the retaining structure or excessive deformation may cause severe impacts on adjacent structures or the safety of main structures. Grade~II corresponds to cases where such failure or deformation may cause serious impacts, whereas Grade~III corresponds to cases where the impacts are relatively minor.

\begin{figure}[tbp]
  \centering
  \includegraphics[width=0.85\textwidth]{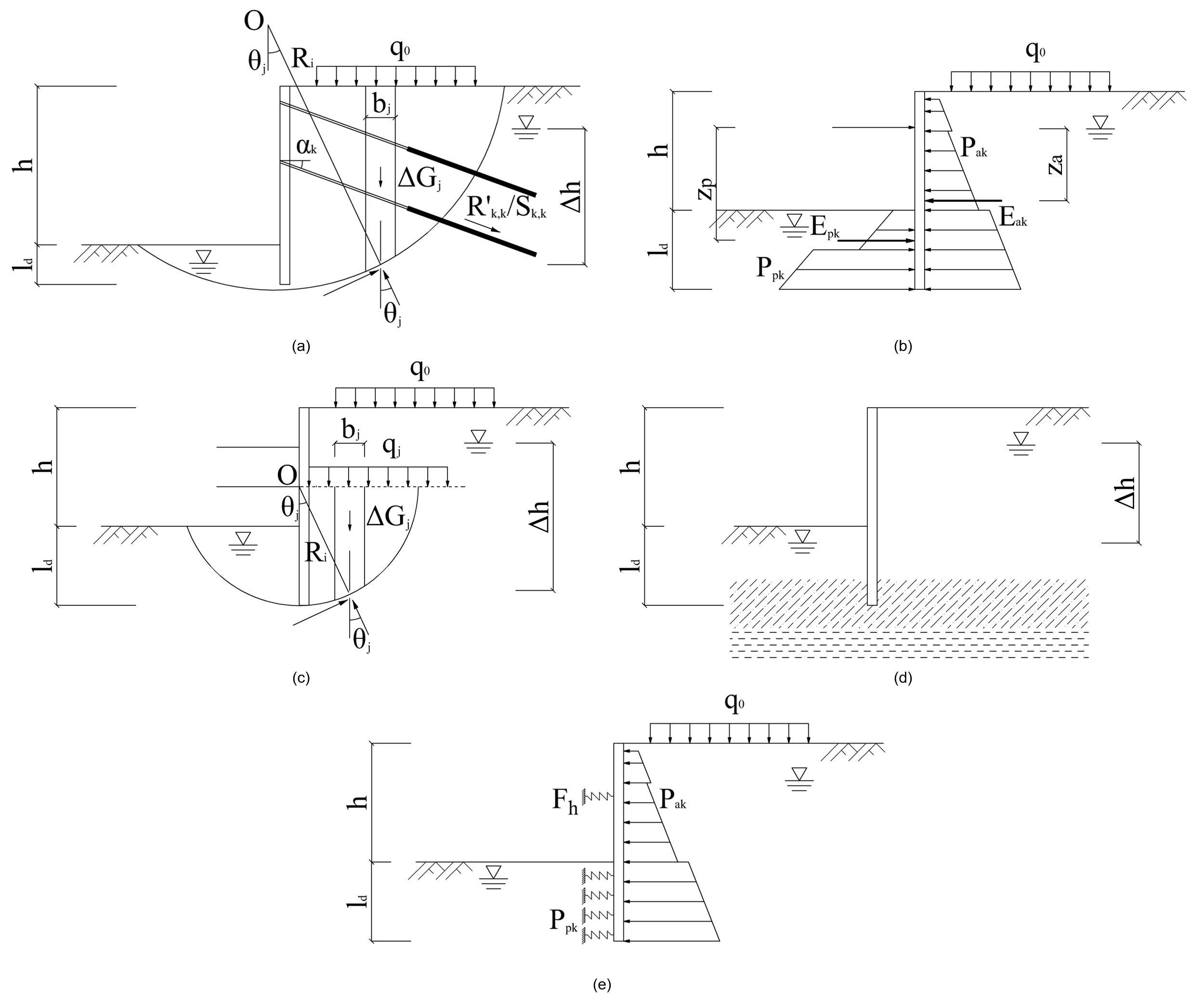}
  \caption{Schematic diagrams of stability checks for excavation support systems. (a) Overall stability check; (b) embedment stability check; (c) anti-uplift stability check; (d) seepage stability check; (e) Horizontal displacement calculation of the retaining wall}
  \label{fig:schematics}
\end{figure}

\paragraph*{Overall Stability.} The overall stability of retaining structures is evaluated using the Swedish slice method applied to circular failure surfaces (Fig.~\ref{fig:schematics}a). The safety factor $K_{s,i}$ for the $i$-th candidate slip circle is:
\begin{equation}
  K_{s,i} = \frac{\sum \bigl\{ c_j l_j + \bigl[ (q_j b_j + \Delta G_j) \cos\theta_j - u_j l_j \bigr] \tan\varphi_j \bigr\} + \sum R'_{k,k} \bigl[ \cos(\theta_j + \alpha_k) + \psi_v \bigr] / s_{x,k}}{\sum (q_j b_j + \Delta G_j) \sin\theta_j}
  \label{eq:overall}
\end{equation}
The governing safety factor satisfies:
\begin{equation}
  \min\{ K_{s,1}, K_{s,2}, \cdots, K_{s,i}, \cdots \} \geq K_s
  \label{eq:overall-min}
\end{equation}
where
\begin{where}
  \item $c_j$ and $\varphi_j$ are the cohesion (kPa) and friction angle ($^\circ$) of the $j$-th soil slice at the slip surface;
  \item $l_j$ is the arc length of the slice base (m), taken as $l_j = b_j / \cos\theta_j$;
  \item $b_j$ is the slice width (m);
  \item $q_j$ is the characteristic value of the additional distributed load on the $j$-th slice (kPa);
  \item $\Delta G_j$ is the self-weight of the $j$-th slice (kN), computed using natural unit weight;
  \item $\theta_j$ is the angle between the normal to the slice base midpoint and the vertical ($^\circ$);
  \item $u_j$ is the pore water pressure at the slice base (kPa);
  \item $R'_{k,k}$ is the characteristic value of the $k$-th anchor force (kN/m);
  \item $\alpha_k$ is the inclination angle of the $k$-th anchor ($^\circ$);
  \item $\psi_v$ is the reduction factor for anchor contribution, calculated as $\psi_v = 0.5 \sin(\theta_k + \alpha_k) \tan\varphi$ where $\theta_k$ is the angle between the normal to the slip surface at the intersection with the $k$-th anchor and the vertical direction; and $\varphi$ is the friction angle of the soil at the intersection between the $k$-th anchor and the slip surface;
  \item $s_{x,k}$ is the horizontal spacing of the $k$-th anchor (m);
  \item $K_s$ is the code-required minimum safety factor, which equals 1.30, 1.25, and 1.20 for retaining structures of safety grades I, II, and III, respectively.
\end{where}

\paragraph*{Embedment Stability.} Embedment Stability is verified using the following expression (Fig.~\ref{fig:schematics}b):
\begin{equation}
  \frac{E_{pk} z_p}{E_{ak} z_a} \geq K_{em}
  \label{eq:embedment}
\end{equation}
where
\begin{where}
  \item $E_{pk}$ and $E_{ak}$ are the standard values of the resultant active earth pressure outside the excavation and the resultant passive earth pressure inside the excavation, respectively (kN);
  \item $z_a$ and $z_p$ are the distances from the points of application of the resultant active earth pressure outside the excavation and the resultant passive earth pressure inside the excavation, respectively, to the support point (m).
  \item $K_{em}$ is the code-required minimum safety factor, equal to 1.25, 1.20, and 1.15 for safety grades I, II, and III, respectively.
\end{where}

\paragraph*{Anti-uplift Stability.} The anti-uplift stability is calculated using the Swedish slice method (Fig.~\ref{fig:schematics}c), as follows:.
\begin{equation}
  \frac{\sum \bigl[ c_j l_j + \bigl[ (q_j b_j + \Delta G_j) \cos\theta_j - u_j l_j \bigr] \tan\varphi_j \bigr]}{\sum (q_j b_j + \Delta G_j) \sin\theta_j} \geq K_{RL}
  \label{eq:uplift}
\end{equation}
where
\begin{where}
  \item $c_j$ and $\varphi_j$ are the cohesion (kPa) and friction angle ($^\circ$) of the $j$-th soil slice at the slip surface;
  \item $l_j$ is the arc length of the slice base (m), taken as $l_j = b_j / \cos\theta_j$;
  \item $b_j$ is the slice width (m);
  \item $q_j$ is the characteristic value of the additional distributed load on the $j$-th slice (kPa);
  \item $\Delta G_j$ is the self-weight of the $j$-th slice (kN), computed using natural unit weight;
  \item $\theta_j$ is the angle between the normal to the slice base midpoint and the vertical ($^\circ$);
  \item $u_j$ is the pore water pressure at the slice base (kPa);
  \item $K_{RL}$ is the required minimum safety factor, equal to 2.2, 1.9, and 1.7 for safety grades I, II, and III, respectively.
\end{where}

\paragraph*{Seepage Stability.} Seepage Stability is verified using the following expression (Fig.~\ref{fig:schematics}d):
\begin{equation}
  \frac{(2D + 0.8 D_1) \, \gamma'}{\Delta h \, \gamma_w} \geq K_{se}
  \label{eq:seepage}
\end{equation}
where
\begin{where}
  \item $D_1$ is the distance from the groundwater level to the excavation base (m);
  \item $D$ is the embedment depth of the groundwater cut-off pile (m);
  \item $\gamma'$ is the buoyant unit weight of soil (kN/m\textsuperscript{3});
  \item $\gamma_w$ is the unit weight of water (kN/m\textsuperscript{3});
  \item $\Delta h$ is hydraulic head difference between the inside and outside of the excavation (m);
  \item $K_{se}$ is the required minimum safety factor, equal to 1.6, 1.5, and 1.4 for safety grades I, II, and III, respectively.
\end{where}

\paragraph*{Horizontal Displacement of the Retaining Structure.} The horizontal displacement of the retaining wall is calculated using the elastic method (Fig.~\ref{fig:schematics}e), as follows:
\begin{gather}
  EI \frac{d^4 y}{dz^4} - p_{pk} b = 0 \quad (0 \leq z \leq h) \label{eq:elastic-above} \\
  EI \frac{d^4 y}{dz^4} + m b_0 (z - h_n) y - p_{pk} b = 0 \quad (z \geq h) \label{eq:elastic-below}
\end{gather}
\begin{where}
  \item $EI$ is the flexural rigidity of the retaining structure over the calculation width;
  \item $m$ is the proportional coefficient of the horizontal subgrade reaction coefficient;
  \item $b_0$ is the calculation width for subgrade resistance;
  \item $z$ is the distance from the top of the retaining structure to the calculation point;
  \item $h$ is the excavation depth at the $n$-th construction stage;
  \item $y$ the horizontal deflection at the calculation point, the allowable horizontal displacement limit of the retaining wall top is 20--30~mm (0.2\%--0.3\%$H$) for Grade~I, 30--40~mm (0.3\%--0.5\%$H$) for Grade~II, and 40--60~mm (0.6\%--0.8\%$H$) for Grade~III, where $H$ is the excavation depth. The smaller value between the absolute displacement limit and the relative displacement limit shall be adopted as the allowable limit;
  \item $p_{pk}$ is the soil reaction intensity in the passive zone at the calculation point.
\end{where}

\paragraph*{Ground Surface Settlement.} The settlement at each point is calculated as follows:
\begin{gather}
  \delta(x) = \delta_m \frac{x (x_0 - x)}{x_0^2} + \Delta\delta \frac{x_0 - x}{x_0} \label{eq:settlement} \\
  \Delta\delta = \frac{1}{2} (\delta_{w1} + \delta_{w2}) \label{eq:end-displacement} \\
  \delta_m = \frac{1.6 S_w}{x_0} - 0.3 \Delta\delta \label{eq:parabolic}
\end{gather}
\begin{where}
  \item $x$ is the horizontal distance from the retaining wall;
  \item $\delta(x)$ is the ground surface settlement at a distance $x$ from the retaining structure;
  \item $x_0$ is the distribution range of ground surface settlement;
  \item $\delta_m$ is the maximum settlement value of the parabolic component. the allowable cumulative ground settlement limits are 25--35~mm for Grade~I, 35--45~mm for Grade~II, and 45--55~mm for Grade~III;
  \item $\Delta\delta$ is the average end displacement of the retaining wall;
  \item $\delta_{w1}$ is the horizontal displacement at the top of the retaining wall;
  \item $\delta_{w2}$ is the horizontal displacement at the bottom of the retaining wall;
  \item $S_w$ is the lateral displacement area of the retaining wall.
\end{where}

\subsection{PSO Formulation}
\label{app:pso}

\begin{table}[tbp]
  \centering
  \caption{PSO hyperparameter configurations by design status}
  \label{tab:pso}
  \small
  \begin{tabular}{@{}lcccc@{}}
    \toprule
    Initial Design Status & $FS / FS_{\mathrm{req}}$ & Population Size & Max Iterations & Inertia Weight \\
    \midrule
    Severely under-designed & $<$ 0.8 & 200 & 200 & 0.9 \\
    Marginally under-designed & 0.8--1.0 & 150 & 150 & 0.6 \\
    Marginally over-designed & 1.0--1.2 & 150 & 150 & 0.6 \\
    Excessively over-designed & $>$ 1.2 & 200 & 200 & 0.9 \\
    \bottomrule
  \end{tabular}
\end{table}

PSO searches the design space by maintaining a swarm of particles, each representing a candidate scheme. Each particle $i$ updates its velocity $v_i$ and position $x_i$ according to
\begin{gather}
  v_i^{t+1} = w v_i^t + c_1 r_1 (p_i - x_i^t) + c_2 r_2 (g - x_i^t) \label{eq:pso-velocity} \\
  x_i^{t+1} = x_i^t + v_i^{t+1} \label{eq:pso-position}
\end{gather}
where $w$ is inertia weight, $c_1$ is the cognitive acceleration coefficient, $c_2$ is the social acceleration coefficient, $r_1$ and $r_2$ are random numbers in $[0,1]$, $p_i$ is the particle's personal best position, and $g$ is the global best position. The PSO hyperparameter configurations for each design status category are summarized in Table~\ref{tab:pso}.

\subsection{Computational Consistency Metrics}
\label{app:metrics}

Computational consistency was quantified using complementary absolute and relative error metrics.

Mean bias error (MBE) measures the signed average difference between computed and reference values and was used to assess systematic deviation:
\begin{equation}
  \mathrm{MBE} = \frac{1}{n} \sum_{i=1}^{n} (\hat{y}_i - y_i)
\end{equation}
Mean absolute error (MAE) measures the average magnitude of the absolute discrepancy:
\begin{equation}
  \mathrm{MAE} = \frac{1}{n} \sum_{i=1}^{n} \left| \hat{y}_i - y_i \right|
\end{equation}
Root-mean-square error (RMSE) measures the quadratic mean of the discrepancy and is more sensitive to large errors:
\begin{equation}
  \mathrm{RMSE} = \sqrt{\frac{1}{n} \sum_{i=1}^{n} (\hat{y}_i - y_i)^2}
\end{equation}
Maximum absolute error (MaxAE) and median absolute error (MedAE) characterize the largest and typical absolute discrepancies, respectively:
\begin{gather}
  \mathrm{MaxAE} = \max_{1 \leq i \leq n} \left| \hat{y}_i - y_i \right| \\
  \mathrm{MedAE} = \operatorname*{median}_{1 \leq i \leq n} \left| \hat{y}_i - y_i \right|
\end{gather}
Relative error metrics were used to account for differences in numerical scale among calculation items. Mean relative error (MRE) measures the average percentage discrepancy relative to the reference value:
\begin{equation}
  \mathrm{MRE} = \frac{100\%}{n} \sum_{i=1}^{n} \left| \frac{\hat{y}_i - y_i}{y_i} \right|
\end{equation}
Median relative error (MdRE) measures the typical percentage discrepancy:
\begin{equation}
  \mathrm{MdRE} = \operatorname{median}_i \left( 100\% \left| \frac{\hat{y}_i - y_i}{y_i} \right| \right)
\end{equation}
Root-mean-square relative error (RMSRE) measures the quadratic mean of the percentage discrepancy and is more sensitive to large relative errors:
\begin{equation}
  \mathrm{RMSRE} = 100\% \sqrt{\frac{1}{n} \sum_{i=1}^{n} \left( \frac{\hat{y}_i - y_i}{y_i} \right)^2}
\end{equation}
Symmetric mean absolute percentage error (sMAPE) provides an additional scale-normalized percentage discrepancy:
\begin{equation}
  \mathrm{sMAPE} = \frac{100\%}{n} \sum_{i=1}^{n} \frac{2 \left| \hat{y}_i - y_i \right|}{\left| \hat{y}_i \right| + \left| y_i \right|}
\end{equation}

\subsection{Input Sensitivity and Error Tolerance}
\label{app:sensitivity}

\subsubsection{Parameter sensitivity}

Sensitivity analysis was conducted to investigate the influence of input parameters on stability and deformation performance. The investigated parameters include excavation depth, groundwater level, and five soil parameters: soil layer thickness, unit weight ($\gamma$), cohesion ($c$), friction angle ($\Phi$) and characteristic ultimate bond strength of anchor ($q_{sik}$). For soil parameters, each parameter was iteratively perturbed in different soil layers, and the layer producing the maximum response variation was identified as the most sensitive layer. All parameters were perturbed by $\pm$10\%, and the resulting changes in design responses are summarized in Table~\ref{tab:sensitivity}.

Excavation depth showed the highest sensitivity, causing significant variations in both stability and deformation responses. A $\pm$10\% perturbation in excavation depth resulted in substantial changes in lateral displacement and settlement, with variations of 19.62--29.67\% and 24.93--37.52\%, respectively. The corresponding changes in the four stability indices ranged from 8.49\% to 22.20\%, with seepage stability showing the highest sensitivity. Groundwater level showed limited influence on most deformation and stability indicators. Its effect was more pronounced for seepage stability, with changes of $-$2.98\% and 4.21\%. Cohesion and friction angle mainly affected deformation and shear-strength-related stability indicators, while their effects on seepage stability were exactly zero because they are not included in the seepage stability formulation. Similarly, $q_{sik}$ had no influence on the deformation responses or most stability indicators, and only a negligible effect on overall stability. This result is consistent with the calculation formulations. Among the evaluated stability checks, $q_{sik}$ is included only in the overall stability calculation for anchored pile wall, where it contributes to the available anchor pullout resistance. Therefore, the other stability indicators remained unchanged. Lateral retaining wall displacement is governed primarily by soil pressure and the prescribed anchor prestress. Because $q_{sik}$ is not included in the soil pressure calculation and the anchor prestress was held constant, the lateral retaining wall displacement remained unchanged. Consequently, the calculated surface settlement, which is derived from the wall displacement, also showed no change. Overall, these findings imply that quality assurance efforts in the PIT workflow should prioritize the verification of extracted excavation depth, as even small errors in this parameter can be amplified several fold in deformation calculations.

\begin{table}[tbp]
  \centering
  \caption{Sensitivity of Deformation and Stability Responses to $\pm$10\% Parameter Perturbations}
  \label{tab:sensitivity}
  \footnotesize
  \setlength{\tabcolsep}{4pt}
  \begin{tabular}{@{}lrrrrrrr@{}}
    \toprule
    Perturbed Parameter & \makecell[r]{Perturbation\\Level} & \makecell[r]{Lateral\\Displacement} & Settlement & Embedment & Anti-uplift & Overall & Seepage \\
    \midrule
    Excavation Depth (m) & $-$10 & $-$19.62 & $-$24.93 & 9.55 & 10.68 & 10.83 & 22.20 \\
     & +10 & 29.67 & 37.52 & $-$8.49 & $-$9.22 & $-$8.92 & $-$14.42 \\
    Groundwater Level (m) & $-$10 & 0.99 & 1.25 & $-$0.54 & $-$0.39 & $-$0.43 & $-$2.98 \\
     & +10 & $-$0.91 & $-$1.15 & 0.54 & 0.39 & 0.42 & 4.21 \\
    Thickness (m) & $-$10 & $-$1.02 & $-$1.92 & 7.38 & 5.15 & 4.71 & $-$1.32 \\
     & +10 & 1.03 & 1.6 & $-$5.91 & $-$5.57 & $-$5.19 & $-$0.04 \\
    $\gamma$ (kN/m\textsuperscript{3}) & $-$10 & $-$7.36 & $-$8.79 & 2.15 & 2.54 & 2.35 & $-$22.12 \\
     & +10 & 7.77 & 9.8 & $-$1.88 & $-$2.08 & $-$1.9 & 22.13 \\
    $c$ (kpa) & $-$10 & 2.56 & 2.55 & $-$2.47 & $-$2.4 & $-$2.41 & 0 \\
     & +10 & $-$2.35 & $-$2.68 & 2.51 & 2.4 & 2.36 & 0 \\
    $\Phi$ ($^\circ$) & $-$10 & 5.06 & 4.47 & $-$7.61 & $-$5.22 & $-$5.01 & 0 \\
     & +10 & $-$4.35 & $-$3.94 & 8.72 & 5.56 & 5.07 & 0 \\
    $q_{sik}$ (kpa) & $-$10 & 0 & 0 & 0 & 0 & $-$0.008 & 0 \\
     & +10 & 0 & 0 & 0 & 0 & 0.004 & 0 \\
    \bottomrule
  \end{tabular}
\end{table}

\subsubsection{Error propagation from information omission}

Section~\ref{sec:automated-drawing-performance} demonstrated that the Drawing Agent can accurately generate design drawings from design parameters with negligible additional distortion. Therefore, errors introduced in upstream design parameters are assumed to be preserved during the drawing generation process, and this section focuses on error propagation from the Extraction Agent to the Design Agent.

According to the failure analysis in Section~\ref{sec:information-extraction}, information omission is the primary failure mode of the Extraction Agent. Therefore, this analysis investigates the influence of missing soil parameters on subsequent design performance. Six excavation projects were selected, including shallow excavations (excavation depth $\leq$ 10~m, 2 cases), medium excavations (10--15~m, 2 cases), and deep excavations (15--20~m, 2 cases), with three soft soil sites and three non-soft soil sites. The missing parameter analysis was conducted on the weakest soil layer, defined as the layer with the lowest friction angle among all soil layers, as it represents the most critical soil condition affecting both stability and deformation performance. Four soil parameters, including unit weight, cohesion, friction angle, and $q_{sik}$, were individually removed to simulate missing-information scenarios. For each case, the Design Agent supplemented the missing parameters using predefined empirical values according to soil type and generated the design schemes. Each experiment was repeated three times. The resulting design schemes were subsequently re-evaluated using the original reported parameters to quantify the design deviation caused solely by information omission, and the corresponding MAEs of the design performance indicators are summarized in Table~\ref{tab:propagation}.

The results show that the discrepancies between empirical and reported values varied among soil parameters. Unit weight shows the smallest deviation, with a parameter MAE of 4.35\%, while cohesion, friction angle, and $q_{sik}$ showed higher deviations, with MAEs of 32.76\%, 70.45\%, and 58.89\%, respectively. However, these parameter deviations did not directly translate into large errors in the final design performance indicators. The MAEs of stability and deformation indicators remained relatively small for all missing parameters. Even for friction angle, which produced the largest parameter deviation, the resulting MAEs were only 3.74\% for lateral deformation and 2.60\% for settlement. Nevertheless, missing friction angle information resulted in the lowest pass rate (76.85\%), indicating a higher risk of design acceptance failure. This can be attributed to the limited safety margins of the PSO-optimized designs, where small variations in calculated responses may cause the solutions to exceed allowable limits. The influence of missing $q_{sik}$ information was zero, with all evaluated performance indicators showing no deviation. This result is related to the selection of the weakest soil layer in this analysis. Since the weakest layer was generally located at a relatively shallow depth, whereas $q_{sik}$ mainly contributes to the pull-out resistance of anchor grouting sections embedded in deeper and more competent soil layers. Therefore, the missing $q_{sik}$ information in the selected weakest layer did not affect the calculated anchor resistance or the resulting design performance.

The Extraction Agent reduces the manual effort required for processing complex geotechnical investigation reports by automatically extracting site information. However, the error propagation analysis indicates that missing extracted soil parameters may still affect the reliability of the designs generated. Moreover, incorrectly extracted parameters that appear reasonable but deviate from the reported values may also be directly transferred to the subsequent design process, as the current PIT framework does not include an inherent error detection or correction mechanism. Therefore, engineer review remains essential for safety-critical applications, especially for verifying key soil parameters before automated design execution.

\begin{table}[tbp]
  \centering
  \caption{Error Propagation Effects of Missing Soil Parameter (\%)}
  \label{tab:propagation}
  \small
  \begin{tabular}{@{}lrrrr@{}}
    \toprule
    & $\gamma$ (kN/m\textsuperscript{3}) & $c$ (kpa) & $\Phi$ ($^\circ$) & $q_{sik}$ (kpa) \\
    \midrule
    Parameter MAE & 4.35 & 32.76 & 70.45 & 58.89 \\
    Pass Rate & 86.57 & 95.83 & 76.85 & 100.00 \\
    Embedment Stability MAE & 0.34 & 0.37 & 0.29 & 0.00 \\
    Anti-uplift Stability MAE & 0.45 & 0.09 & 0.01 & 0.00 \\
    Overall Stability MAE & 0.74 & 3.19 & 0.03 & 0.00 \\
    Seepage Stability MAE & 0.00 & 0.00 & 0.00 & 0.00 \\
    Lateral Deformation MAE & 0.41 & 5.41 & 3.74 & 0.00 \\
    Settlement MAE & 0.39 & 3.57 & 2.60 & 0.00 \\
    \bottomrule
  \end{tabular}
\end{table}

\clearpage
\newlist{results}{itemize}{1}
\setlist[results]{label=\textbullet,leftmargin=2em,itemsep=0pt,parsep=0pt,topsep=2pt}

\suppfile{Exemplary Report}{Chapter }{R}
\label{supp:2}
\renewcommand{\thesubsubsection}{\arabic{subsection}.\arabic{subsubsection}}

\noindent Prepared by: PIT

\noindent Date: July 1, 2026

\subsection{Project Overview}
\label{app:report-ch1}

\subsubsection{Introduction}

The project is located in a coastal development area of a southern Chinese city. East Avenue is currently under construction to the east of the site, with the Commercial Center Project occupying the adjacent plot. South Avenue is planned along the southern boundary, beneath which Metro Line 1 passes in close proximity to the site. The Office Complex Project is under construction to the west, while a municipal road and a mixed-use development are under construction to the north. The proposed excavation is therefore surrounded by roads, buildings, structures, and an underground metro line, resulting in relatively complex surrounding conditions. To ensure the safety and serviceability of the adjacent infrastructure and nearby structures during excavation, stringent control of excavation-induced deformation is required.

\paragraph{Detailed Soil Information}\mbox{}

The original landform was a coastal tidal flat that was subsequently reclaimed to form the present land area. The site is currently grass-covered and generally level. The engineering characteristics of the strata are summarized below.

\layer{1}-1 Fill soil: brownish yellow, brownish red, grayish black, and grayish white; loose to slightly dense; slightly moist to saturated. It mainly consists of cohesive soil, gravelly sand, crushed stone, and rock blocks. Most crushed stones are 5--10~cm in size, while most rock blocks are 20--60~cm. Their sizes and burial depths are irregular, and their content varies significantly from approximately 20\% to 80\%.

Layer thickness: 4.70--9.00~m. Average: 6.43~m. Layer-top elevation: +4.41 to +6.13~m. Average elevation: +5.38~m.

Parameters: Unit weight: 19.0~kN/m\textsuperscript{3}. Cohesion: 10~kPa. Friction angle: 20$^\circ$. Compression modulus: 3.5~MPa. Deformation modulus: 8--10~MPa. $q_{sik}$: 15.0~kPa. Permeability coefficient: 5.0--20.0~m/d.

\layer{2} Silt: gray to grayish black, flow-plastic, saturated, rich in organic matter, locally containing shell fragments and occasional 2--5~cm-thick silty or fine-sand interbeds.

Layer thickness: 2.40--9.70~m. Average: 5.93~m. Layer-top depth: 4.70--9.00~m. Layer-top elevation: $-$3.45 to +0.96~m. Average elevation: $-$1.21~m.

Parameters: Unit weight: 16.6~kN/m\textsuperscript{3}. Cohesion: 10~kPa. Friction angle: 4$^\circ$. Compression modulus: 2.5~MPa. Deformation modulus: 2.5~MPa. $q_{sik}$: 6.0~kPa. Permeability coefficient: 0.002--0.005~m/d. Undisturbed Cu: average 21.92~kPa, standard value 20.98~kPa. Remolded Cu$'$: average 6.06~kPa, standard value 5.78~kPa. Sensitivity: average 3.64, standard value 3.75.

\layer{3}-1 Silty clay: light yellow, yellow, brownish red, and grayish white; plastic to hard-plastic, locally soft-plastic near the top; moist and nonuniform, locally containing approximately 20\% medium-fine or medium-coarse sand.

Layer thickness: 0.90--6.50~m. Average: 2.98~m. Layer-top depth: 9.10--14.80~m. Layer-top elevation: $-$9.28 to $-$3.71~m. Average elevation: $-$6.27~m.

Parameters: Unit weight: 19.0~kN/m\textsuperscript{3}. Cohesion: 22~kPa. Friction angle: 15$^\circ$. Compression modulus: 4.8~MPa. Deformation modulus: 12.0~MPa. $q_{sik}$: 25.0~kPa. Permeability coefficient: 0.005--0.01~m/d. SPT N: 9--19 blows. Average: 13.9 blows.

\layer{4} Sandy clay: light yellow, brownish yellow, brownish red, and grayish white; plastic to hard-plastic; slightly moist to moist. It is residual soil derived from weathered migmatitic granite. The original rock fabric has been completely destroyed, and all minerals other than quartz have weathered to soil. The core is sandy and columnar, is easily drilled when dry, softens readily when soaked, and contains approximately 2\%--15\% quartz gravel.

Layer thickness: 4.80--19.40~m. Average: 9.67~m. Layer-top depth: 11.10--18.50~m. Layer-top elevation: $-$13.18 to $-$6.32~m. Average elevation: $-$9.47~m.

Parameters: Unit weight: 18.5~kN/m\textsuperscript{3}. Cohesion: 22~kPa. Friction angle: 24$^\circ$. Compression modulus: 5.0~MPa. Deformation modulus: 22.0~MPa. $q_{sik}$: 35.0~kPa. Permeability coefficient: 0.2--0.5~m/d. SPT N: 12--29 blows. Average: 23.2 blows.

\layer{5}-1 Completely weathered granite: brownish red, brownish yellow, and grayish white. The original rock fabric is largely destroyed but remains recognizable. It can be dry-drilled; minerals other than quartz have weathered into clay minerals. The core is hard to relatively hard, sandy, and columnar, contains abundant silt, disintegrates readily by hand, and softens and collapses in water. It is very soft rock of rock-mass quality grade V, with occasional strongly weathered blocks.

Layer thickness: 0.50--14.30~m. Average: 5.69~m. Layer-top depth: 18.00--32.50~m. Layer-top elevation: $-$27.23 to $-$12.32~m. Average elevation: $-$19.14~m.

Parameters: Unit weight: 19.5~kN/m\textsuperscript{3}. Cohesion: 30~kPa. Friction angle: 25$^\circ$. Compression modulus: 7.0~MPa. Deformation modulus: 55.0~MPa. $q_{sik}$: 45.0~kPa. Permeability coefficient: 0.5--1.0~m/d.

\layer{5}-2 Strongly weathered granite: brownish yellow, earthy yellow, grayish white, and brownish gray. The original fabric is distinct but mostly destroyed; minerals other than quartz and some feldspar are significantly weathered. The core is semi-rock and semi-soil, readily crumbles into sandy soil, and softens in water. It is soft, extremely fragmented rock of rock-mass quality grade V and has a gradational contact with the overlying completely weathered zone.

Layer thickness: 0.50--14.40~m. Average: 6.17~m. Layer-top depth: 22.80--37.50~m. Layer-top elevation: $-$32.49 to $-$17.12~m. Average elevation: $-$24.80~m.

Parameters: Unit weight: 20.5~kN/m\textsuperscript{3}. Cohesion: 40~kPa. Friction angle: 30$^\circ$. Compression modulus: 12.0~MPa. Deformation modulus: 130.0~MPa. $q_{sik}$: 80.0~kPa. Permeability coefficient: 1.0--1.5~m/d.

\layer{5}-3 Blocky strongly weathered granite: brownish yellow, earthy yellow, and grayish white. The original rock fabric remains distinct, weathering joints are fully developed, and the core is mainly blocky with a few columns. Pieces can be broken by hand, soften in water, and are difficult to dry-drill. It is soft, fragmented rock of rock-mass quality grade V.

Layer thickness: 0.30--5.80~m. Average: 2.56~m. Layer-top depth: 28.70--49.20~m. Layer-top elevation: $-$44.19 to $-$22.65~m. Average elevation: $-$31.13~m.

Parameters: Unit weight: 21.5~kN/m\textsuperscript{3}. Cohesion: 50~kPa. Friction angle: 32$^\circ$. Compression modulus: 20.0~MPa. Deformation modulus: 180.0~MPa. $q_{sik}$: 120.0~kPa. Permeability coefficient: 1.0--3.0~m/d.

\layer{5}-4 Moderately weathered granite: brownish yellow, flesh red, brownish gray, and grayish white; medium-fine grained metamorphic texture and massive structure. The fabric is partly destroyed, weathering joints are developed, fracture surfaces are relatively rough, and the core is mainly blocky or short-columnar with a few long columns. It is relatively soft to relatively hard, fragmented to moderately fragmented rock of quality grade IV--V, with RQD values of 0\%--55\%.

Layer thickness: 0.50--7.20~m. Average: 2.79~m. Layer-top depth: 26.30--51.30~m. Layer-top elevation: $-$46.29 to $-$20.62~m. Average elevation: $-$33.09~m.

Parameters: Unit weight: 24.0~kN/m\textsuperscript{3}. $q_{sik}$: 300.0~kPa. Permeability coefficient: 0.5--2.0~m/d. Saturated uniaxial compressive strength: 18~MPa.

\layer{5}-5 Slightly weathered granite: flesh red, bluish gray, grayish white, and grayish black; medium-fine grained metamorphic texture and massive structure. The fabric is substantially intact, weathering joints are only slightly developed, and the fresh core is mostly short- to long-columnar with local blocks. It is relatively hard to hard rock, moderately fragmented to relatively intact, mainly of quality grade III and locally grade IV, with RQD values of 30\%--67\%.

Layer thickness: 3.00--7.70~m. Average: 3.97~m. Layer-top depth: 28.50--54.50~m. Layer-top elevation: $-$49.49 to $-$22.82~m. Average elevation: $-$35.88~m.

Parameters: Unit weight: 26.0~kN/m\textsuperscript{3}. $q_{sik}$: 700.0~kPa. Permeability coefficient: 0.4~m/d. Saturated uniaxial compressive strength: 45~MPa.

\paragraph{Analysis and Evaluation of Site Conditions}\mbox{}

\textbf{Geotechnical characteristics:} The upper fill soil is thick and highly nonuniform, with large variations in the size and content of rock fragments, large voids, and occasional bridging. The thick silt is flow-plastic and saturated, with high compressibility, low strength, and relatively high sensitivity to disturbance. Unloading during excavation may induce significant lateral deformation and ground settlement, making it a principal adverse stratum for deformation control. The excavation support system should provide sufficient flexural stiffness, and internal struts should be appropriately arranged to control wall displacement. The underlying sandy clay and completely to strongly weathered granite have relatively high bearing capacity and can provide the principal embedment bearing strata.

\textbf{Adverse geological processes}: The investigation identified no active faults, karst, mined-out areas, landslides, collapses, or other adverse geological processes affecting construction. The generally level terrain is not conducive to natural landslides or collapses. The principal excavation risks are deformation of thick soft soil, high groundwater, and stringent deformation limits associated with nearby roads, structures, and the underlying metro.

\subsubsection{Groundwater Information}

During the investigation, stabilized mixed groundwater depths in the boreholes ranged from 0.50 to 5.30~m, averaging 2.85~m. Groundwater elevations ranged from 0 to +5.63~m, averaging +2.53~m, and the anticipated seasonal fluctuation is approximately 2.0--3.0~m. Groundwater is significantly affected by tides, wet-season precipitation, infiltration from surface-water systems, and lateral runoff recharge.

By occurrence and recharge source, groundwater comprises Quaternary pore phreatic water and bedrock fissure water. Pore water occurs mainly in fill soil, is recharged by precipitation and nearby surface water, and is discharged by seepage and evaporation; its quantity is relatively abundant. Fissure water occurs in pores and fracture networks within the weathered migmatitic granite. Its occurrence depends strongly on fracture development, terrain, and geomorphology. It is generally limited, is recharged by downward leakage or lateral runoff from the upper aquifer, and may be slightly confined at greater depths.

\subsubsection{Excavation Project Overview}

The excavation depth is 12.0~m, and three candidate retaining schemes are considered: diaphragm wall, secant pile wall, and soldier pile wall. Each scheme incorporates internal struts and is checked for overall stability, embedment stability, anti-uplift stability, seepage stability, lateral retaining wall displacement, and ground surface settlement. Component parameters, stability and deformation checks, and cost analyses are presented in \ref{app:report-ch2}, while the multi-objective decision-making process and the recommended optimal scheme are presented in \ref{app:report-ch3}.

\Needspace{24\baselineskip}

\subsection{Excavation Support System Design}
\label{app:report-ch2}

\Needspace{20\baselineskip}

\subsubsection{Diaphragm Wall}

\paragraph{Component Parameters}\mbox{}

\begin{table}[H]
  \centering
  \caption{Component Parameters for the Diaphragm Wall}
  \label{tab:r-comp-diaphragm}
  \small
  \begin{tabular}{@{}lL{0.68\textwidth}@{}}
    \toprule
    Component & Parameter \\
    \midrule
    Excavation Support system & Diaphragm wall \\
    Excavation depth & 12.0~m \\
    Diaphragm wall & wall thickness 600~mm, wall length 24.5~m, embedment depth 12.5~m \\
    RC Capping beam & 600~mm$\times$400~mm \\
    First RC waling & 700~mm$\times$700~mm, elevation $-$0.2~m \\
    First RC strut & 700~mm$\times$700~mm, elevation $-$0.2~m, horizontal spacing 7.0~m \\
    Second RC waling & 700~mm$\times$700~mm, elevation $-$6.0~m \\
    Second RC strut & 700~mm$\times$700~mm, elevation $-$6.0~m, horizontal spacing 7.0~m \\
    Steel column & $\Phi$500$\times$16, spacing 7.0~m \\
    Column pile & $\Phi$800~mm bored pile, embedment depth 8.0~m, spacing 7.0~m \\
    Basal reinforcement & Depth 1.5~m \\
    Shotcrete layer & C20 shotcrete, 100~mm thick \\
    Steel mesh & $\Phi$6@200$\times$200~mm \\
    \bottomrule
  \end{tabular}
\end{table}

\paragraph{Design Drawing}\mbox{}

\begin{figure}[H]
  \centering
  \includegraphics[width=0.62\textwidth]{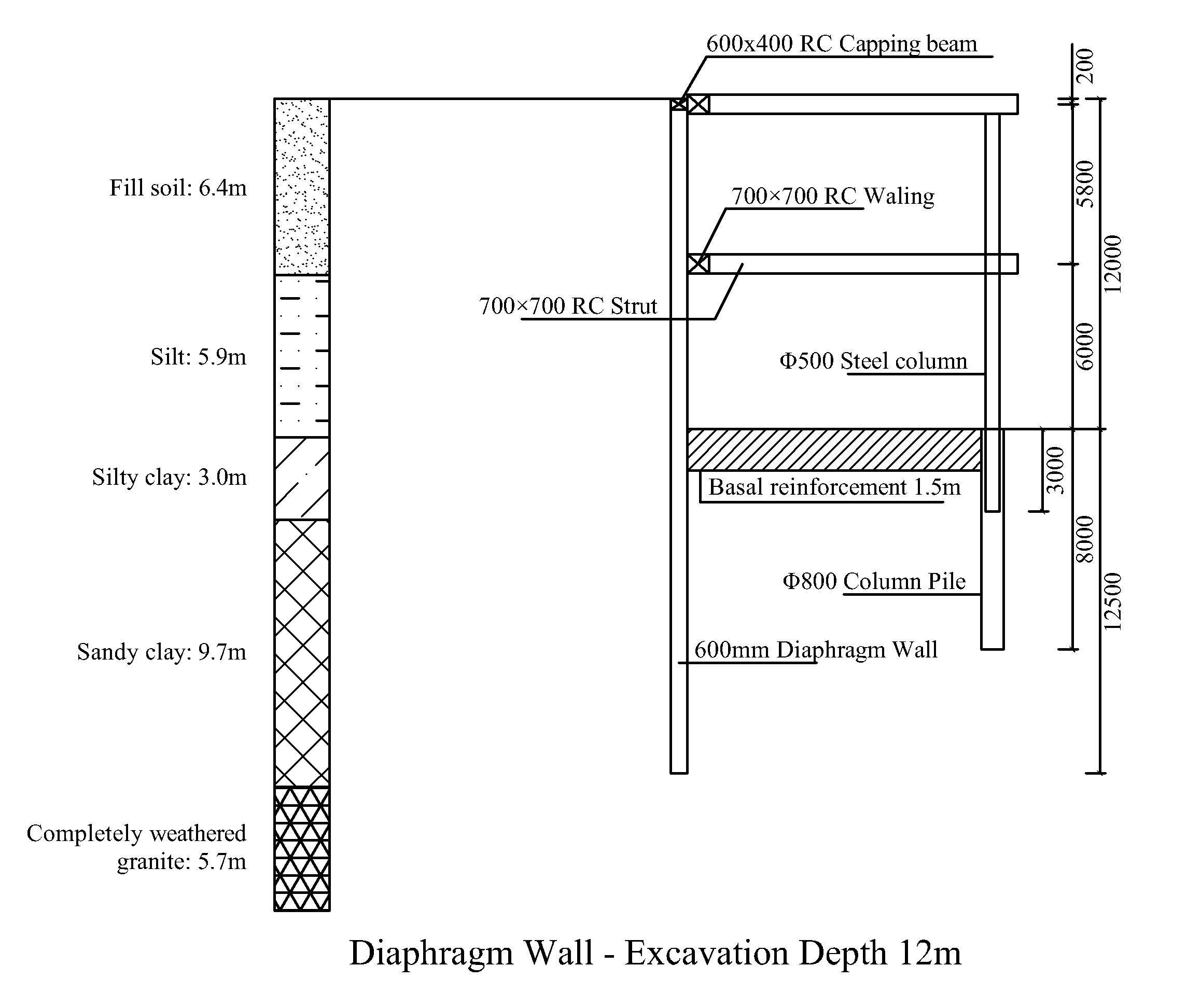}
  \caption{Design Drawing of the Diaphragm Wall}
  \label{fig:r-diaphragm-drawing}
\end{figure}

\paragraph{Stability and Deformation Checks}\mbox{}

\medskip\noindent\textbf{(1) Anti-uplift Stability Check}\nopagebreak

Anti-uplift stability is verified using the circular slip-surface method, as follows:
\begin{equation}
  \frac{\sum \bigl[ c_j l_j + \bigl[ (q_j b_j + \Delta G_j) \cos\theta_j - u_j l_j \bigr] \tan\varphi_j \bigr]}{\sum (q_j b_j + \Delta G_j) \sin\theta_j} \geq K_{RL}
  \label{eq:r-uplift}
\end{equation}
\begin{where}
  \item $c_j$ and $\varphi_j$ are the cohesion (kPa) and friction angle ($^\circ$) of the $j$-th soil slice at the slip surface;
  \item $l_j$ is the arc length of the slice base (m), taken as $l_j = b_j / \cos\theta_j$;
  \item $b_j$ is the slice width (m);
  \item $q_j$ is the characteristic value of the additional distributed load on the $j$-th slice (kPa);
  \item $\Delta G_j$ is the self-weight of the $j$-th slice (kN), computed using natural unit weight;
  \item $\theta_j$ is the angle between the normal to the slice base midpoint and the vertical ($^\circ$);
  \item $u_j$ is the pore water pressure at the slice base (kPa);
  \item $K_{RL}$ is the required minimum safety factor, equal to 2.2, 1.9, and 1.7 for safety grades I, II, and III, respectively. All other variables are as defined above.
\end{where}

Anti-uplift Stability Check Result:

\begin{results}
  \item Center coordinates: (0.000, 6.000)
  \item Slip radius: 18.500~m
  \item Start coordinates: ($-$18.500, 6.000)
  \item Exit coordinates: (17.500, 12.000)
  \item Resisting force: 5,073.673~kN
  \item Driving force: 2,028.618~kN
  \item Safety factor: 2.501
  \item Limit: 2.200
  \item Result: Satisfactory
\end{results}

\begin{figure}[H]
  \centering
  \includegraphics[width=0.62\textwidth]{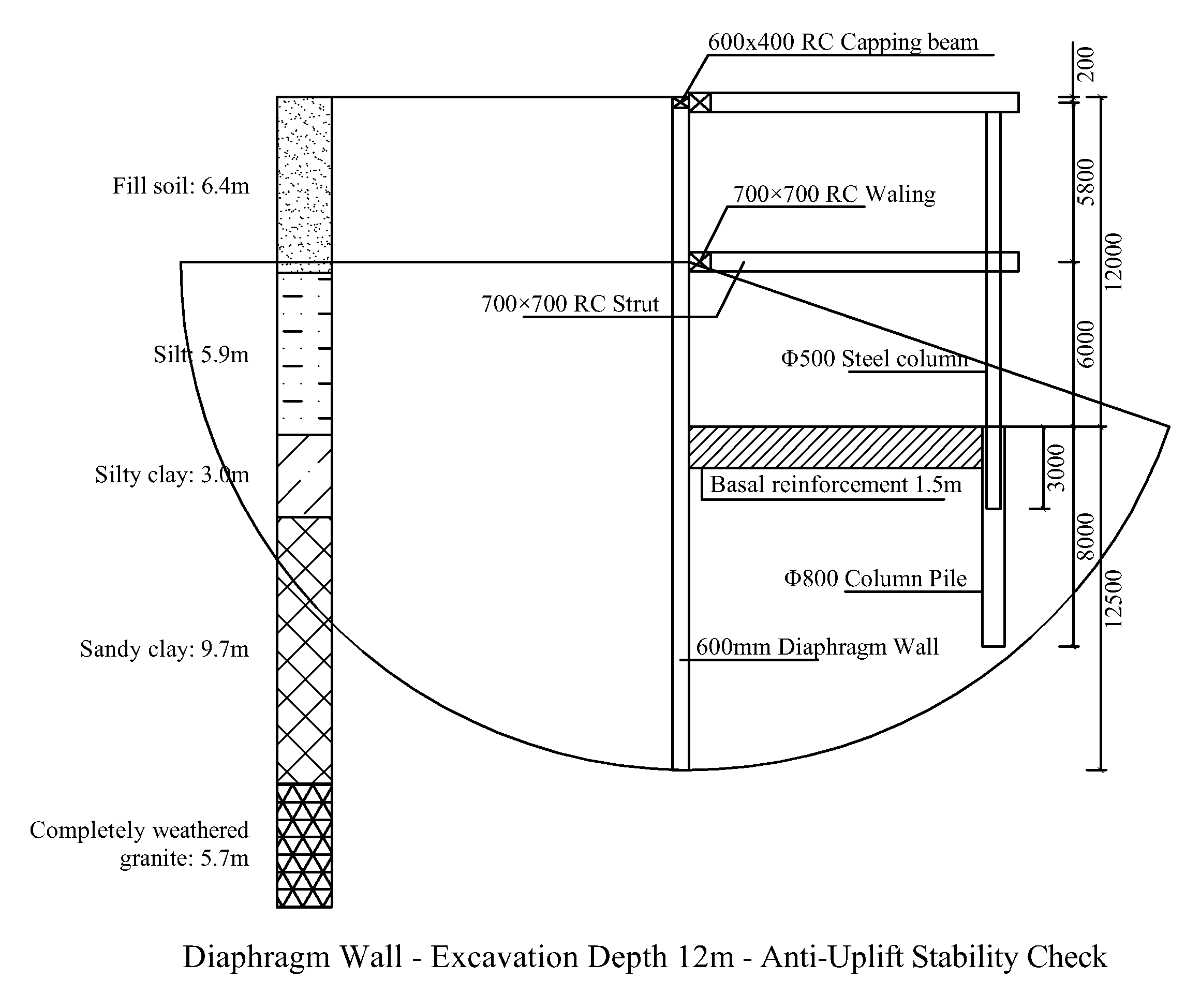}
  \caption{Anti-Uplift Stability Check Drawing for Diaphragm Wall}
  \label{fig:r-diaphragm-uplift}
\end{figure}

\medskip\noindent\textbf{(2) Overall Stability Check}\nopagebreak

Overall stability is verified using the circular slip-surface method, as follows:
\begin{equation}
  K_{s,i} = \frac{\sum \bigl\{ c_j l_j + \bigl[ (q_j b_j + \Delta G_j) \cos\theta_j - u_j l_j \bigr] \tan\varphi_j \bigr\} + \sum R'_{k,k} \bigl[ \cos(\theta_j + \alpha_k) + \psi_v \bigr] / s_{x,k}}{\sum (q_j b_j + \Delta G_j) \sin\theta_j}
  \label{eq:r-overall}
\end{equation}

The governing safety factor satisfies:
\begin{equation}
  \min\{ K_{s,1}, K_{s,2}, \cdots, K_{s,i}, \cdots \} \geq K_s
  \label{eq:r-overall-min}
\end{equation}
\begin{where}
  \item $c_j$ and $\varphi_j$ are the cohesion (kPa) and friction angle ($^\circ$) of the $j$-th soil slice at the slip surface;
  \item $l_j$ is the arc length of the slice base (m), taken as $l_j = b_j / \cos\theta_j$;
  \item $b_j$ is the slice width (m);
  \item $q_j$ is the characteristic value of the additional distributed load on the $j$-th slice (kPa);
  \item $\Delta G_j$ is the self-weight of the $j$-th slice (kN), computed using natural unit weight;
  \item $\theta_j$ is the angle between the normal to the slice base midpoint and the vertical ($^\circ$);
  \item $u_j$ is the pore water pressure at the slice base (kPa);
  \item $R'_{k,k}$ is the characteristic value of the $k$-th anchor force (kN/m);
  \item $\alpha_k$ is the inclination angle of the $k$-th anchor ($^\circ$);
  \item $\psi_v$ is the reduction factor for anchor contribution, calculated as $\psi_v = 0.5 \sin(\theta_k + \alpha_k) \tan\varphi$ where $\theta_k$ is the angle between the normal to the slip surface at the intersection with the $k$-th anchor and the vertical direction; and $\varphi$ is the friction angle of the soil at the intersection between the $k$-th anchor and the slip surface;
  \item $s_{x,k}$ is the horizontal spacing of the $k$-th anchor (m);
  \item $K_s$ is the code-required minimum safety factor, which equals 1.30, 1.25, and 1.20 for retaining structures of safety grades I, II, and III, respectively.
\end{where}

Overall Stability Check Result:

\begin{results}
  \item Center coordinates: (4.285, $-$0.367)
  \item Slip radius: 30.205~m
  \item Start coordinates: ($-$25.918, 0.000)
  \item Exit coordinates: (31.842, 12.000)
  \item Resisting force: 6,380.16~kN
  \item Driving force: 3,126.34~kN
  \item Safety factor: 2.041
  \item Limit: 1.350
  \item Result: Satisfactory
\end{results}

\begin{figure}[H]
  \centering
  \includegraphics[width=0.82\textwidth]{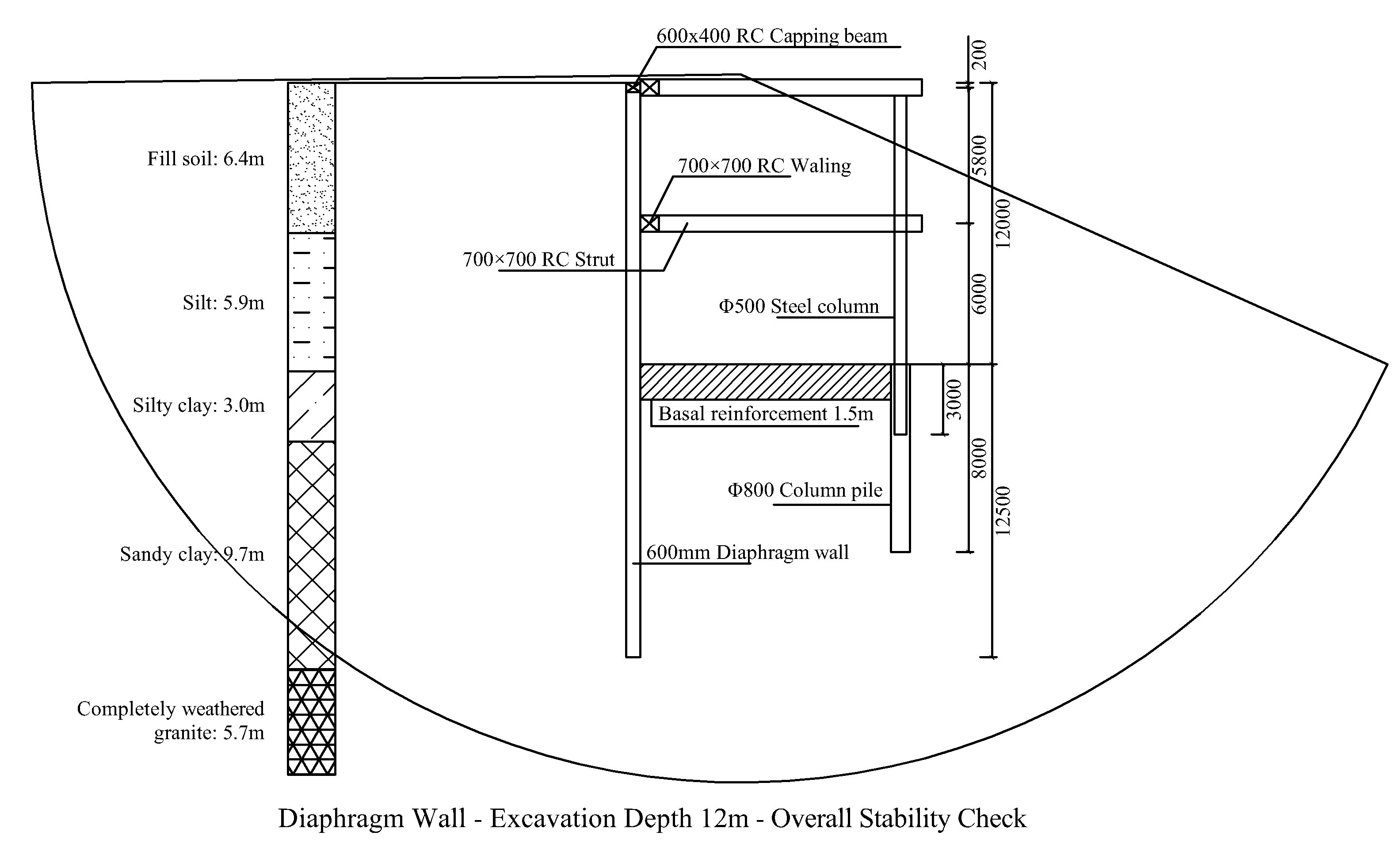}
  \caption{Overall Stability Check Drawing for Diaphragm Wall}
  \label{fig:r-diaphragm-overall}
\end{figure}

\medskip\noindent\textbf{(3) Embedment Stability Check}\nopagebreak

Embedment stability is checked by taking moments about the support point at the lowest strut, as follows:
\begin{equation}
  \frac{E_{pk} z_p}{E_{ak} z_a} \geq K_{em}
  \label{eq:r-embedment}
\end{equation}
\begin{where}
  \item $E_{pk}$ and $E_{ak}$ are the standard values of the resultant active earth pressure outside the excavation and the resultant passive earth pressure inside the excavation, respectively (kN);
  \item $z_a$ and $z_p$ are the distances from the points of application of the resultant active earth pressure outside the excavation and the resultant passive earth pressure inside the excavation, respectively, to the support point (m).
\end{where}

Embedment Stability Check Result:

Limit: 1.25

Stage 1: Excavation to 1.2~m (before installation of the first strut)
\[
  M_{\text{active}} = 22{,}937.82~\text{kN$\cdot$m/m}, \qquad M_{\text{passive}} = 92{,}634.44~\text{kN$\cdot$m/m}
\]
$K = 4.039$, result: satisfactory

Stage 2: After installation of the first strut (depth 0.2~m)
\[
  M_{\text{active}} = -36{,}743.75~\text{kN$\cdot$m/m}, \qquad M_{\text{passive}} = -210{,}295.23~\text{kN$\cdot$m/m}
\]
$K = 5.723$, result: satisfactory

Stage 3: Excavation to 7.0~m (before installation of the second strut)
\[
  M_{\text{active}} = -37{,}059.86~\text{kN$\cdot$m/m}, \qquad M_{\text{passive}} = -144{,}096.21~\text{kN$\cdot$m/m}
\]
$K = 3.888$, result: satisfactory

Stage 4: After installation of the second strut (depth 6.0~m)
\[
  M_{\text{active}} = -22{,}449.41~\text{kN$\cdot$m/m}, \qquad M_{\text{passive}} = -97{,}591.99~\text{kN$\cdot$m/m}
\]
$K = 4.347$, result: satisfactory.

Stage 5: Final excavation to 12.0~m
\[
  M_{\text{active}} = -22{,}449.41~\text{kN$\cdot$m/m}, \qquad M_{\text{passive}} = -66{,}362.25~\text{kN$\cdot$m/m}
\]
$K = 2.956$, result: satisfactory.

The minimum safety factor throughout construction is $K_{\min} = 2.956$, controlled by final excavation to 12.0~m. The requirement is satisfied.

\medskip\noindent\textbf{(4) Seepage Stability Check}\nopagebreak

Seepage stability is verified as follows:
\begin{equation}
  \frac{(2D + 0.8 D_1) \, \gamma'}{\Delta h \, \gamma_w} \geq K_{se}
  \label{eq:r-seepage}
\end{equation}
\begin{where}
  \item $D_1$ is the distance from the groundwater level to the excavation base (m);
  \item $D$ is the embedment depth of the groundwater cut-off pile (m);
  \item $\gamma'$ is the buoyant unit weight of soil (kN/m\textsuperscript{3});
  \item $\gamma_w$ is the unit weight of water (kN/m\textsuperscript{3});
  \item $\Delta h$ is hydraulic head difference between the inside and outside of the excavation (m);
  \item $K_{se}$ is the required minimum safety factor, equal to 1.6, 1.5, and 1.4 for safety grades I, II, and III, respectively.
\end{where}

Seepage Stability Check Result:

\begin{results}
  \item Seepage resistance: 213.312~kN
  \item Seepage driving force: 91.5~kN
  \item Safety factor: 2.331
  \item Limit: 1.600
  \item Result: Satisfactory
\end{results}

\medskip\noindent\textbf{(5) Horizontal Wall Displacement Check}\nopagebreak

The horizontal displacement of the retaining wall is calculated using the elastic method, as follows
\begin{gather}
  EI \frac{d^4 y}{dz^4} - p_{pk} b = 0 \quad (0 \leq z \leq h) \label{eq:r-elastic-above} \\
  EI \frac{d^4 y}{dz^4} + m b_0 (z - h_n) y - p_{pk} b = 0 \quad (z \geq h) \label{eq:r-elastic-below}
\end{gather}
\begin{where}
  \item $EI$ is the flexural rigidity of the retaining structure over the calculation width;
  \item $m$ is the proportional coefficient of the horizontal subgrade reaction coefficient;
  \item $b_0$ is the calculation width for subgrade resistance;
  \item $z$ is the distance from the top of the retaining structure to the calculation point;
  \item $h$ is the excavation depth at the $n$-th construction stage;
  \item $y$ the horizontal deflection at the calculation point, the allowable horizontal displacement limit of the retaining wall top is 20--30~mm (0.2\%--0.3\%$H$) for Grade I, 30--40~mm (0.3\%--0.5\%$H$) for Grade II, and 40--60~mm (0.6\%--0.8\%$H$) for Grade III, where H is the excavation depth. The smaller value between the absolute displacement limit and the relative displacement limit shall be adopted as the allowable limit;
  \item $p_{pk}$ is the soil reaction intensity in the passive zone at the calculation point.
\end{where}

Horizontal Wall Displacement Result:

\noindent\textit{[Excavation to 1.2~m (before first strut installation)]}\nopagebreak
\begin{results}
  \item Wall-top displacement: 0.06~mm \textbar{} absolute value 0.06~mm
  \item Maximum inward displacement: 0.44~mm @ $z$ = 8.00~m \textbar{} maximum outward displacement: $-$0.02~mm @ $z$ = 15.20~m
\end{results}

\noindent\textit{[Excavation to 1.2~m (after first strut installation)]}\nopagebreak
\begin{results}
  \item Wall-top displacement: 0.06~mm \textbar{} absolute value 0.06~mm
  \item Maximum inward displacement: 0.44~mm @ $z$ = 8.00~m \textbar{} maximum outward displacement: $-$0.02~mm @ $z$ = 15.20~m
\end{results}

\noindent\textit{[Excavation to 7.0~m (before second strut installation)]}\nopagebreak
\begin{results}
  \item Wall-top displacement: 0.67~mm \textbar{} absolute value 0.67~mm
  \item Maximum inward displacement: 21.41~mm @ $z$ = 6.20~m \textbar{} maximum outward displacement: $-$0.34~mm @ $z$ = 15.70~m
\end{results}

\noindent\textit{[Excavation to 7.0~m (after second strut installation)]}\nopagebreak
\begin{results}
  \item Wall-top displacement: 0.67~mm \textbar{} absolute value 0.67~mm
  \item Maximum inward displacement: 21.41~mm @ $z$ = 6.20~m \textbar{} maximum outward displacement: $-$0.34~mm @ $z$ = 15.70~m
\end{results}

\noindent\textit{[Final excavation to 12.0~m]}\nopagebreak
\begin{results}
  \item Wall-top displacement: $-$0.04~mm \textbar{} absolute value 0.04~mm
  \item Maximum inward displacement: 28.33~mm @ $z$ = 8.30~m \textbar{} maximum outward displacement: $-$0.04~mm @ $z$ = 0.00~m
\end{results}

The controlling wall-top displacement is 0.67~mm, not greater than the 30.00~mm limit; therefore, the requirement is satisfied.

\begin{figure}[H]
  \centering
  \includegraphics[width=0.62\textwidth]{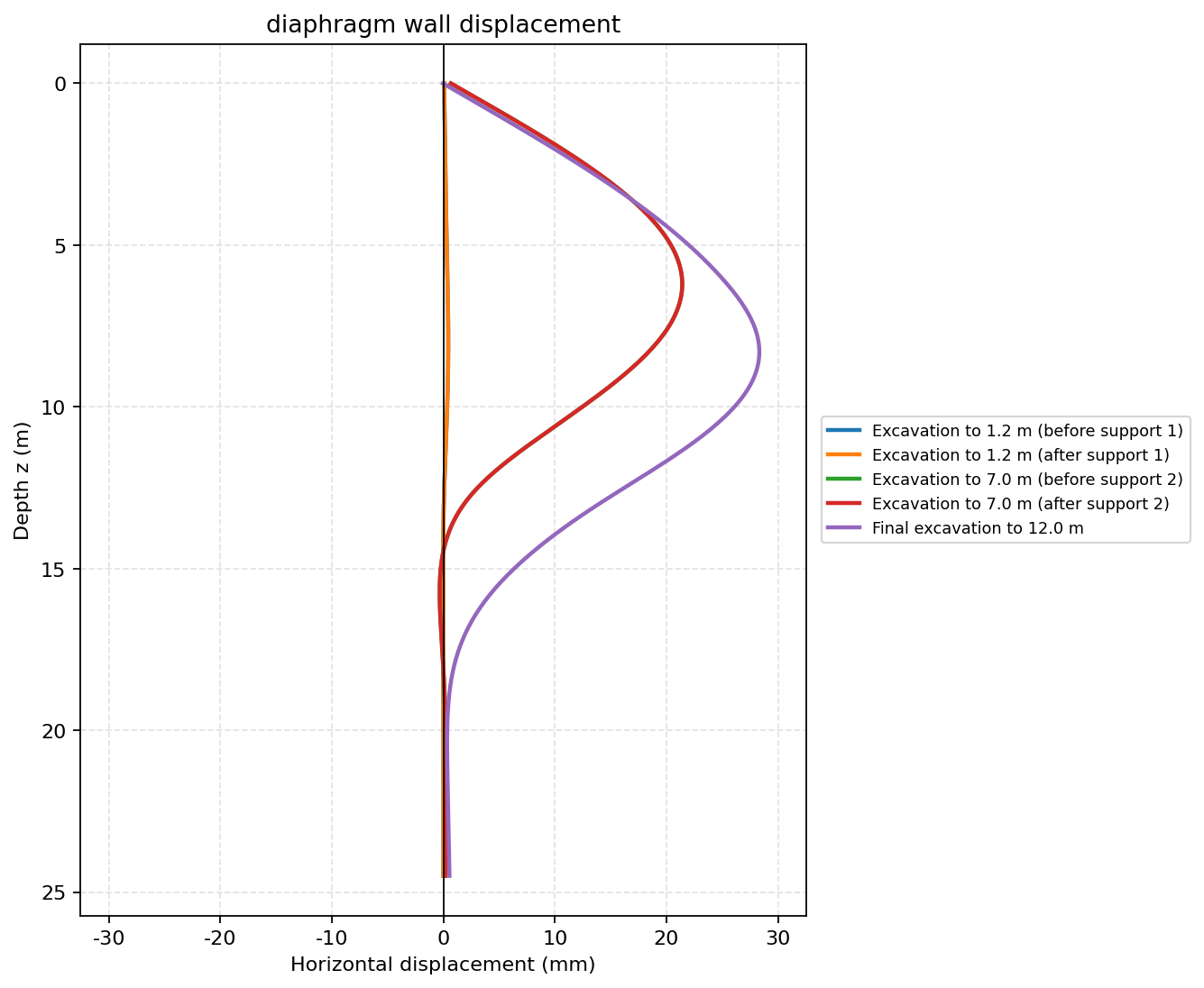}
  \caption{Horizontal Displacement Curve for Diaphragm Wall}
  \label{fig:r-diaphragm-displacement}
\end{figure}

\medskip\noindent\textbf{(6) Ground Surface Settlement Check}\nopagebreak

Ground surface settlement is calculated using the parabolic method:
\begin{gather}
  \delta(x) = \delta_m \frac{x (x_0 - x)}{x_0^2} + \Delta\delta \frac{x_0 - x}{x_0} \label{eq:r-settlement} \\
  \Delta\delta = \frac{1}{2} (\delta_{w1} + \delta_{w2}) \label{eq:r-end-displacement} \\
  \delta_m = \frac{1.6 S_w}{x_0} - 0.3 \Delta\delta \label{eq:r-parabolic}
\end{gather}
\begin{where}
  \item $x$ is the horizontal distance from the retaining wall;
  \item $\delta(x)$ is the ground surface settlement at a distance $x$ from the retaining wall;
  \item $x_0$ is the distribution range of ground surface settlement;
  \item $\delta_m$ is the maximum settlement value of the parabolic component. the allowable cumulative ground settlement limits are 25--35~mm for Grade I, 35--45~mm for Grade II, and 45--55~mm for Grade III;
  \item $\Delta\delta$ is the average end displacement of the retaining wall;
  \item $\delta_{w1}$ is the horizontal displacement at the top of the retaining wall;
  \item $\delta_{w2}$ is the horizontal displacement at the bottom of the retaining wall;
  \item $S_w$ is the lateral displacement area of the retaining wall.
\end{where}

\noindent\textit{[Excavation to 1.2~m, before/after first strut installation]}\nopagebreak
\begin{results}
  \item Maximum settlement: 0.28~mm @ $x$ = 8.79~m \textbar{} influence width 18.12~m
\end{results}

\noindent\textit{[Excavation to 7.0~m, before/after second strut installation]}\nopagebreak
\begin{results}
  \item Maximum settlement: 15.42~mm @ $x$ = 9.00~m \textbar{} influence width 18.12~m
\end{results}

\noindent\textit{[Final excavation to 12.0~m]}\nopagebreak
\begin{results}
  \item Maximum settlement: 25.10~mm @ $x$ = 9.04~m \textbar{} influence width 18.12~m
\end{results}

The final excavation stage controls. The maximum settlement of 25.10~mm is not greater than the 35.00~mm limit; therefore, the requirement is satisfied.

\begin{figure}[H]
  \centering
  \includegraphics[width=0.68\textwidth]{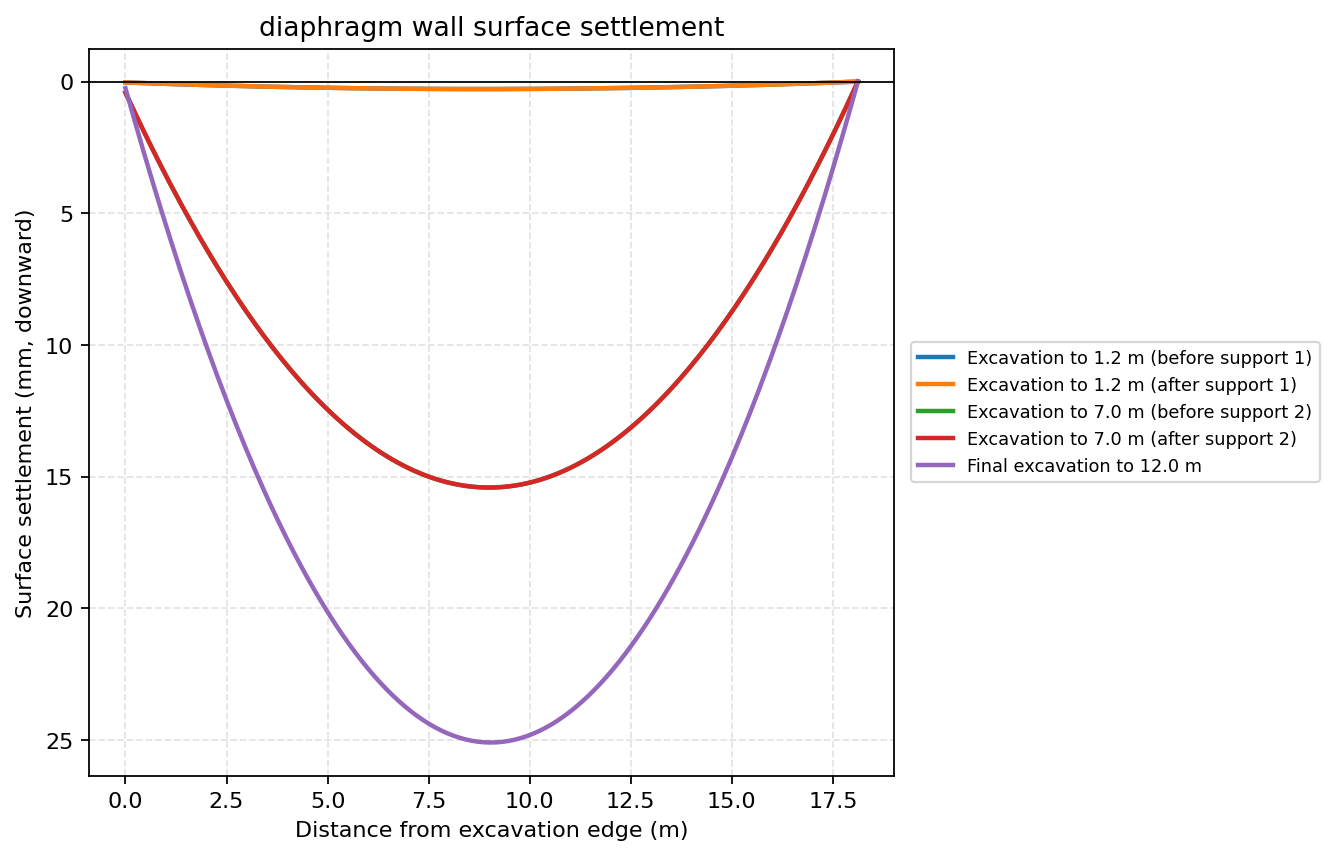}
  \caption{Surface Settlement Curve for Diaphragm Wall}
  \label{fig:r-diaphragm-settlement}
\end{figure}

\paragraph{Cost Analysis}\mbox{}

\begin{table}[H]
  \centering
  \caption{Cost Analysis of the Diaphragm Wall}
  \label{tab:r-cost-diaphragm}
  \small
  \begin{tabular}{@{}lllrr@{}}
    \toprule
    Item & Specification & Unit & \makecell[r]{Unit Price\\(CNY)} & \makecell[r]{Total\\(CNY/m)} \\
    \midrule
    Diaphragm wall & 600~mm thick, 24.5~m long & m\textsuperscript{3} & 2,200 & 32,340.00 \\
    RC struts & 700~mm$\times$700~mm$\times$2 levels & m\textsuperscript{3} & 2,200 & 2,464.00 \\
    RC Waling & 700~mm$\times$700~mm$\times$2 levels & m\textsuperscript{3} & 1,200 & 1,176.00 \\
    Steel column & $\Phi$500~mm$\times$16~mm & m & 1,000 & 1,635.71 \\
    Column pile & $\Phi$800~mm, 8.0~m long & m\textsuperscript{3} & 1,500 & 861.69 \\
    RC Capping beam & 600~mm$\times$400~mm & m\textsuperscript{3} & 1,200 & 288.00 \\
    Shotcrete & 100~mm thick & m\textsuperscript{2} & 88 & 1,056.00 \\
    Steel mesh & $\Phi$6@200$\times$200 & m\textsuperscript{2} & 20 & 240.00 \\
    Basal reinforcement & Depth 1.5~m & m & 3,000 & 4,500.00 \\
    \midrule
    Total &  &  &  & 44,561.41 \\
    \bottomrule
  \end{tabular}
\end{table}

\Needspace{20\baselineskip}

\subsubsection{Secant Pile Wall}

\paragraph{Component Parameters}\mbox{}

\begin{table}[H]
  \centering
  \caption{Component Parameters for the Secant Pile Wall}
  \label{tab:r-comp-secant}
  \small
  \begin{tabular}{@{}lL{0.68\textwidth}@{}}
    \toprule
    Component & Parameter \\
    \midrule
    Excavation Support system & Secant piles \\
    Excavation depth & 12.0~m \\
    Secant pile wall & $\Phi$800@500~mm, pile length 25.5~m, embedment depth 13.5~m, overlap 300~mm \\
    RC Capping beam & 800~mm$\times$500~mm \\
    First RC waling & 500~mm$\times$500~mm, elevation $-$0.25~m \\
    First RC strut & 500~mm$\times$500~mm, elevation $-$0.25~m, horizontal spacing 4.5~m \\
    Second RC waling & 500~mm$\times$500~mm, elevation $-$6.0~m \\
    Second RC strut & 500~mm$\times$500~mm, elevation $-$6.0~m, horizontal spacing 4.5~m \\
    Steel column & $\Phi$500$\times$16, horizontal spacing 4.5~m \\
    Column pile & $\Phi$1000~mm bored pile, embedment depth 8.0~m, horizontal spacing 4.5~m \\
    Basal reinforcement & Depth 1.0~m \\
    Shotcrete layer & C20 shotcrete, 100~mm thick \\
    Steel mesh & $\Phi$6@200$\times$200~mm \\
    \bottomrule
  \end{tabular}
\end{table}

\paragraph{Design Drawing}\mbox{}

\begin{figure}[H]
  \centering
  \includegraphics[width=0.62\textwidth]{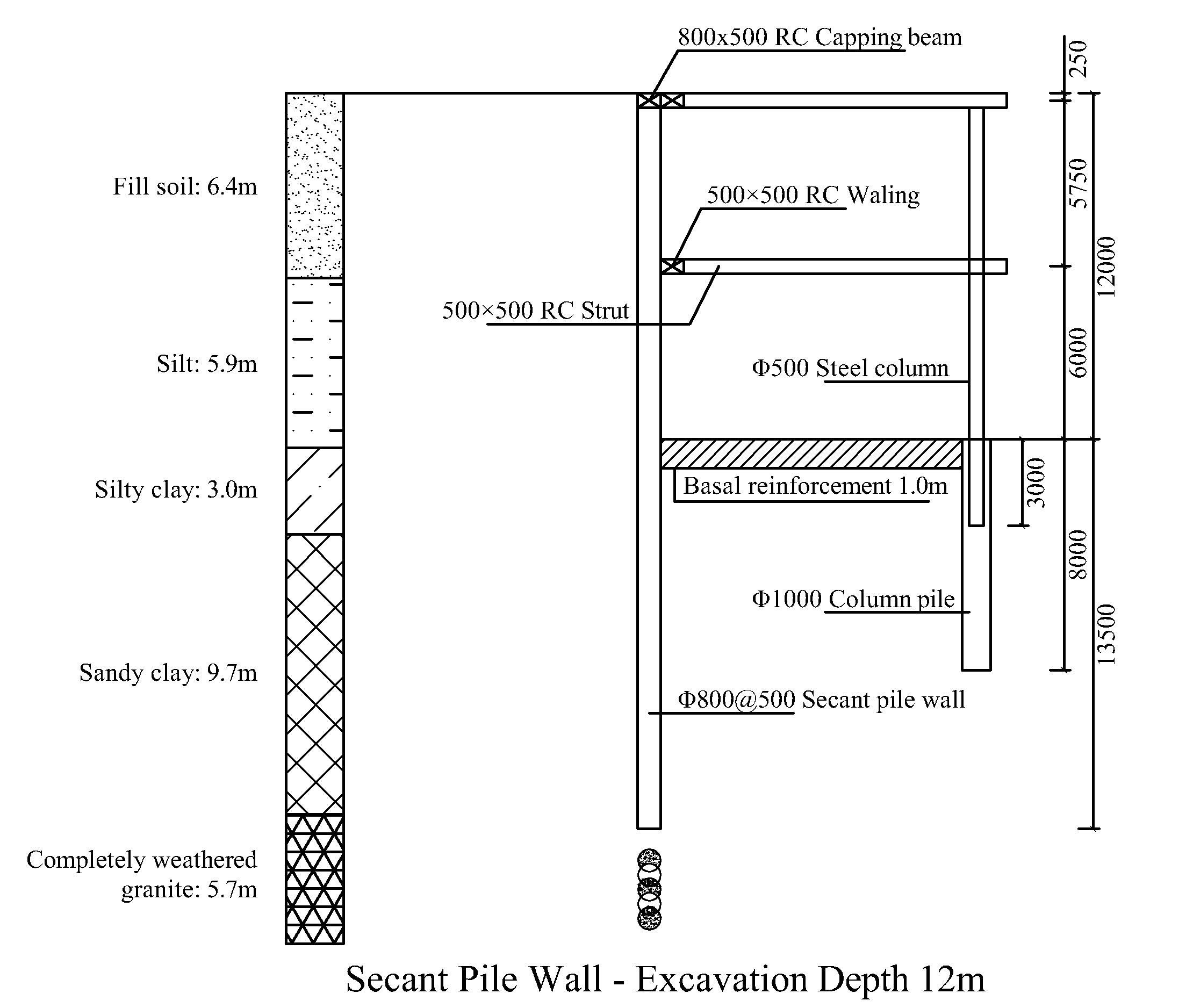}
  \caption{Design Drawing of the Secant Pile Wall}
  \label{fig:r-secant-drawing}
\end{figure}

\paragraph{Stability and Deformation Checks}\mbox{}

\medskip\noindent\textbf{(1) Anti-uplift Stability Check}\nopagebreak

The calculation formula is given in the diaphragm wall scheme.

Anti-uplift Stability Check Result:

\begin{results}
  \item Center coordinates: (0.000, 6.000)
  \item Slip radius: 19.500~m
  \item Start coordinates: ($-$19.500, 6.000)
  \item Exit coordinates: (18.554, 12.000)
  \item Resisting force: 4,999.73~kN
  \item Driving force: 2,145.544~kN
  \item Safety factor: 2.330
  \item Limit: 2.200
  \item Result: Satisfactory
\end{results}

\begin{figure}[H]
  \centering
  \includegraphics[width=0.62\textwidth]{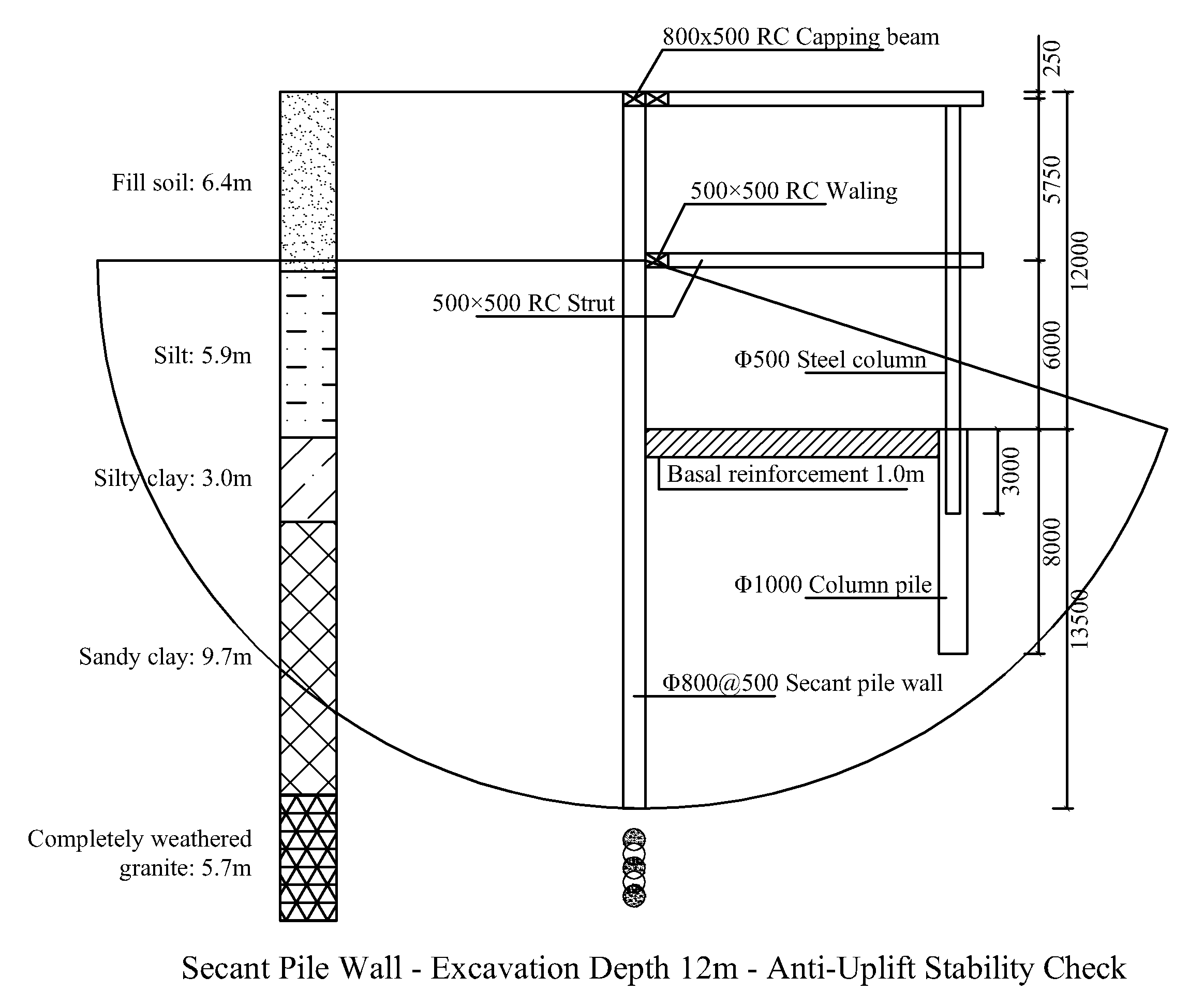}
  \caption{Anti-Uplift Stability Check Drawing for Secant Pile Wall}
  \label{fig:r-secant-uplift}
\end{figure}

\medskip\noindent\textbf{(2) Overall Stability Check}\nopagebreak

The calculation formula is given in the diaphragm wall scheme.

Overall Stability Check Result:

\begin{results}
  \item Center coordinates: (3.055, $-$0.315)
  \item Slip radius: 30.168~m
  \item Start coordinates: ($-$27.111, 0.000)
  \item Exit coordinates: (30.595, 12.000)
  \item Resisting force: 6,427.41~kN
  \item Driving force: 3,157.25~kN
  \item Safety factor: 2.036
  \item Limit: 1.350
  \item Result: Satisfactory
\end{results}

\begin{figure}[H]
  \centering
  \includegraphics[width=0.82\textwidth]{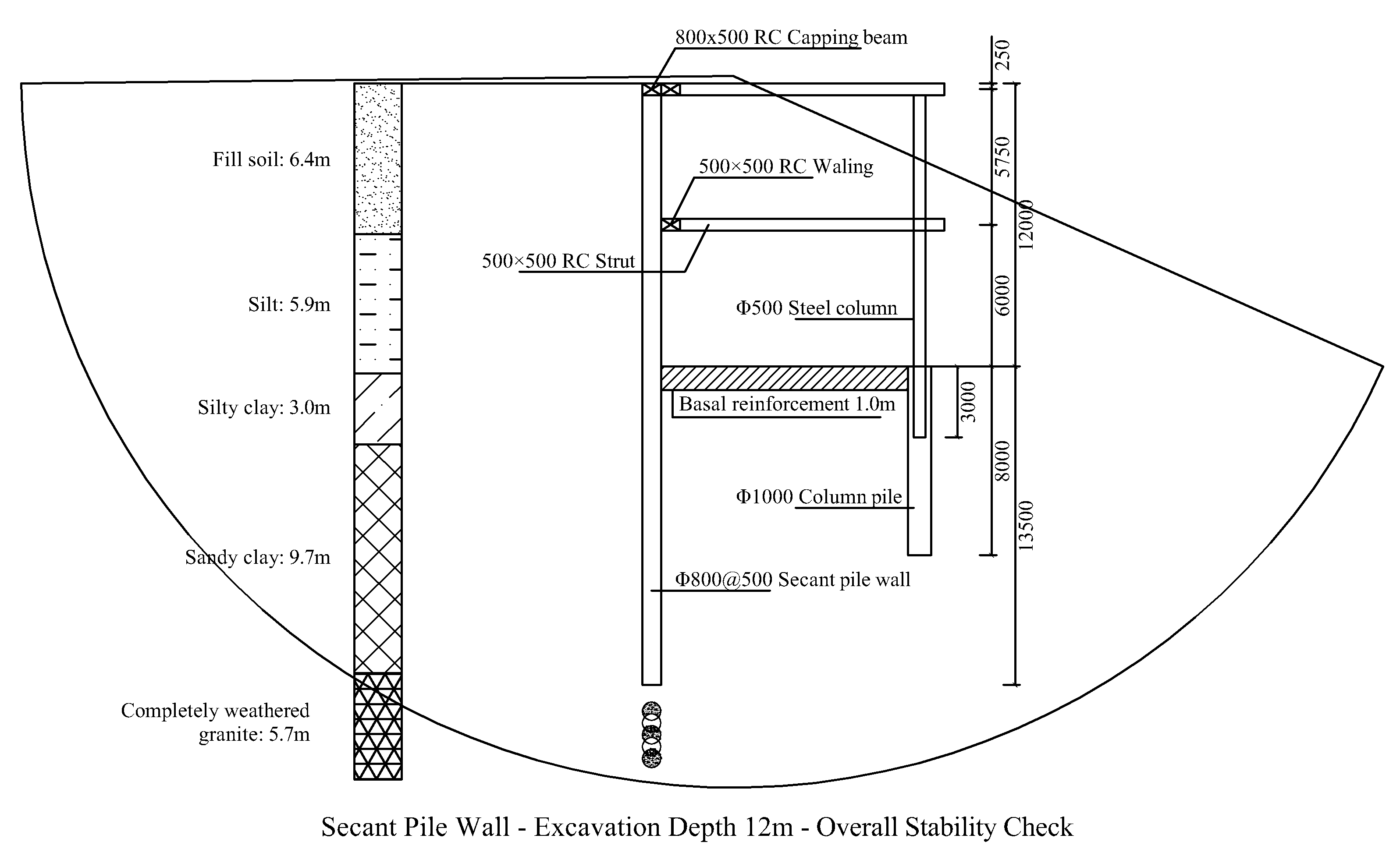}
  \caption{Overall Stability Check Drawing for Secant Pile Wall}
  \label{fig:r-secant-overall}
\end{figure}

\medskip\noindent\textbf{(3) Embedment Stability Check}\nopagebreak

The calculation formula is given in the diaphragm wall scheme.

Embedment Stability Check Result:

Limit: 1.25

Stage 1: Excavation to 1.2~m (before first strut installation)
\[
  M_{\text{active}} = 25{,}463.73~\text{kN$\cdot$m/m}, \qquad M_{\text{passive}} = 99{,}337.27~\text{kN$\cdot$m/m}
\]
$K = 3.901$, result: satisfactory

Stage 2: After first strut installation (depth 0.2~m)
\[
  M_{\text{active}} = -39{,}429.14~\text{kN$\cdot$m/m}, \qquad M_{\text{passive}} = -223{,}978.36~\text{kN$\cdot$m/m}
\]
$K = 5.681$, result: satisfactory

Stage 3: Excavation to 7.0~m (before second strut installation)
\[
  M_{\text{active}} = -40{,}385.85~\text{kN$\cdot$m/m}, \qquad M_{\text{passive}} = -154{,}641.66~\text{kN$\cdot$m/m}
\]
$K = 3.829$, result: satisfactory

Stage 4: After second strut installation (depth 6.0~m)
\[
  M_{\text{active}} = -25{,}097.88~\text{kN$\cdot$m/m}, \qquad M_{\text{passive}} = -107{,}061.81~\text{kN$\cdot$m/m}
\]
$K = 4.266$, result: satisfactory

Stage 5: Final excavation to 12.0~m
\[
  M_{\text{active}} = -25{,}579.13~\text{kN$\cdot$m/m}, \qquad M_{\text{passive}} = -73{,}596.01~\text{kN$\cdot$m/m}
\]
$K = 2.877$, result: satisfactory

The minimum safety factor is $K_{\min} = 2.877$, controlled by final excavation to 12.0~m. The requirement is satisfied.

\medskip\noindent\textbf{(4) Seepage Stability Check}\nopagebreak

The calculation formula is given in the diaphragm wall scheme.

Seepage Stability Check Result:

\begin{results}
  \item Seepage resistance: 226.512~kN
  \item Seepage driving force: 91.5~kN
  \item Safety factor: 2.476
  \item Limit: 1.600
  \item Result: Satisfactory
\end{results}

\medskip\noindent\textbf{(5) Horizontal Pile Displacement Check}\nopagebreak

The calculation formula is given in the diaphragm wall scheme.

Horizontal pile displacement result:

\noindent\textit{[Excavation to 1.2~m, before/after first strut installation]}\nopagebreak
\begin{results}
  \item Pile-top displacement: 0.25~mm \textbar{} absolute value 0.25~mm
  \item Maximum inward displacement: 0.38~mm @ $z$ = 7.30~m \textbar{} maximum outward displacement: $-$0.01~mm @ $z$ = 16.50~m
\end{results}

\noindent\textit{[Excavation to 7.0~m, before/after second strut installation]}\nopagebreak
\begin{results}
  \item Pile-top displacement: 1.95~mm \textbar{} absolute value 1.95~mm
  \item Maximum inward displacement: 12.63~mm @ $z$ = 6.30~m \textbar{} maximum outward displacement: 0.00~mm @ $z$ = 17.90~m
\end{results}

\noindent\textit{[Final excavation to 12.0~m]}\nopagebreak
\begin{results}
  \item Pile-top displacement: 0.94~mm \textbar{} absolute value 0.94~mm
  \item Maximum inward displacement: 20.36~mm @ $z$ = 8.80~m \textbar{} maximum outward displacement: 0.26~mm @ $z$ = 21.90~m
\end{results}

The controlling pile-top displacement is 1.95~mm, not greater than the 30.00~mm limit; therefore, the requirement is satisfied.

\begin{figure}[H]
  \centering
  \includegraphics[width=0.62\textwidth]{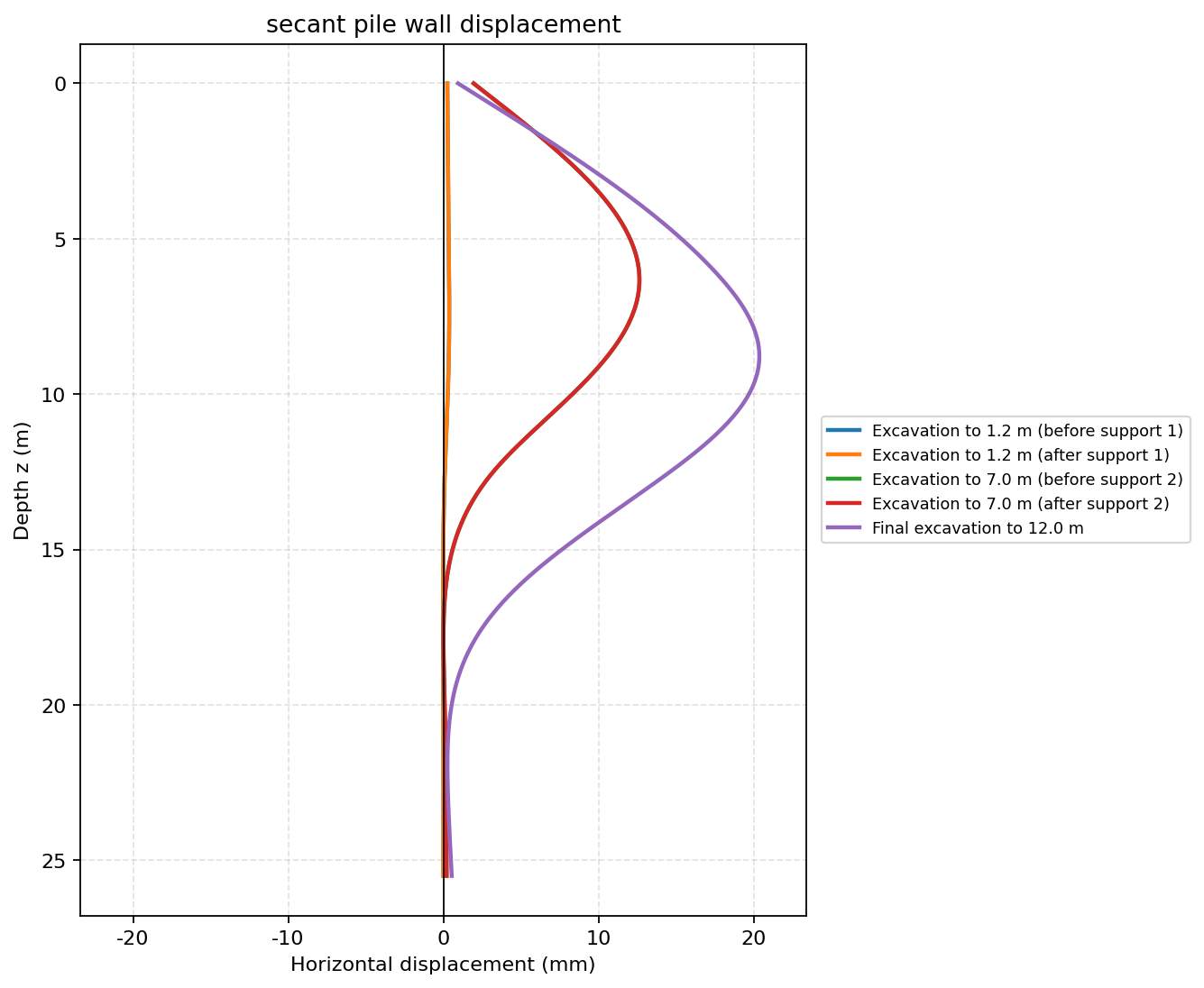}
  \caption{Horizontal Pile Displacement Curve for Secant Pile Support}
  \label{fig:r-secant-displacement}
\end{figure}

\medskip\noindent\textbf{(6) Ground Surface Settlement Check}\nopagebreak

The calculation formula is given in the diaphragm wall scheme.

\noindent\textit{[Excavation to 1.2~m, before/after first strut installation]}\nopagebreak
\begin{results}
  \item Maximum settlement: 0.28~mm @ $x$ = 8.02~m \textbar{} influence width 18.76~m
\end{results}

\noindent\textit{[Excavation to 7.0~m, before/after second strut installation]}\nopagebreak
\begin{results}
  \item Maximum settlement: 9.55~mm @ $x$ = 9.10~m \textbar{} influence width 18.76~m
\end{results}

\noindent\textit{[Final excavation to 12.0~m]}\nopagebreak
\begin{results}
  \item Maximum settlement: 19.08~mm @ $x$ = 9.29~m \textbar{} influence width 18.76~m
\end{results}

Final excavation controls. The maximum settlement of 19.08~mm is not greater than the 35.00~mm limit; therefore, the requirement is satisfied.

\begin{figure}[H]
  \centering
  \includegraphics[width=0.68\textwidth]{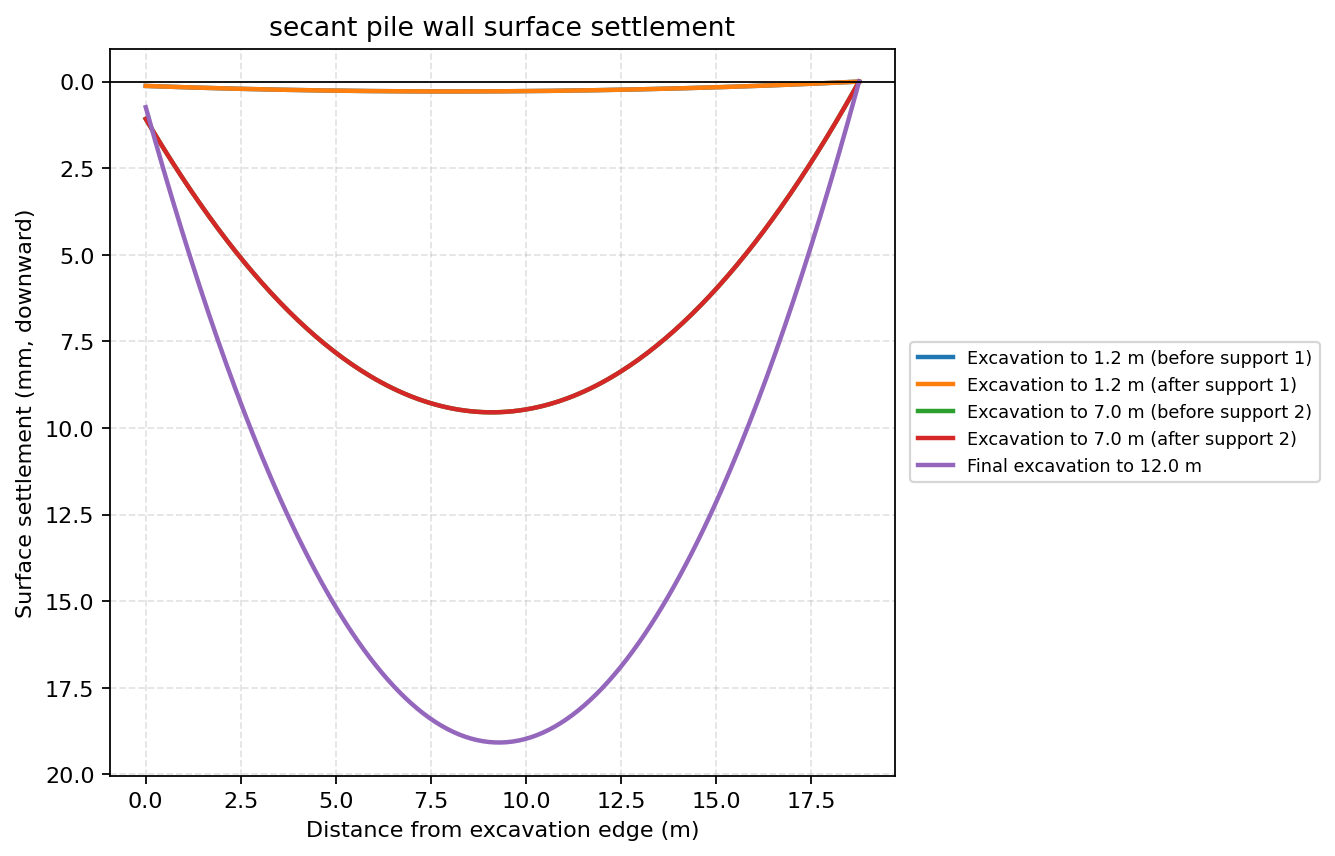}
  \caption{Surface Settlement Curve for Secant Pile Support}
  \label{fig:r-secant-settlement}
\end{figure}

\paragraph{Cost Analysis}\mbox{}

\begin{table}[H]
  \centering
  \caption{Cost Analysis of the Secant Pile Wall}
  \label{tab:r-cost-secant}
  \small
  \begin{tabular}{@{}lllrr@{}}
    \toprule
    Item & Specification & Unit & \makecell[r]{Unit Price\\(CNY)} & \makecell[r]{Total\\(CNY/m)} \\
    \midrule
    Secant pile wall & $\Phi$800@500~mm, 25.5~m long & m\textsuperscript{3} & 1,400 & 26,572.73 \\
    RC struts & 500~mm$\times$500~mm$\times$2 levels & m\textsuperscript{3} & 2,200 & 1,955.56 \\
    RC Waling & 500~mm$\times$500~mm$\times$2 levels & m\textsuperscript{3} & 1,200 & 600.00 \\
    Steel column & $\Phi$500$\times$16 & m & 1,000 & 2,555.56 \\
    Column pile & $\Phi$1000~mm, 8.0~m long & m\textsuperscript{3} & 1,500 & 2,094.40 \\
    RC Capping beam & 800~mm$\times$500~mm & m\textsuperscript{3} & 1,200 & 480.00 \\
    Shotcrete & 100~mm thick & m\textsuperscript{2} & 88 & 1,056.00 \\
    Steel mesh & $\Phi$6@200$\times$200 & m\textsuperscript{2} & 20 & 240.00 \\
    Basal reinforcement & Depth 1.0~m & CNY/m & 3,000 & 3,000.00 \\
    \midrule
    Total &  &  &  & 38,554.25 \\
    \bottomrule
  \end{tabular}
\end{table}

\Needspace{20\baselineskip}

\subsubsection{Soldier Pile Wall}

\paragraph{Component Parameters}\mbox{}

\begin{table}[H]
  \centering
  \caption{Component Parameters for the Soldier Pile Wall}
  \label{tab:r-comp-soldier}
  \small
  \begin{tabular}{@{}lL{0.68\textwidth}@{}}
    \toprule
    Component & Parameter \\
    \midrule
    Excavation support system & Soldier pile wall \\
    Excavation depth & 12.0~m \\
    Soldier piles & $\Phi$700@1400~mm, pile length 26.5~m, embedment depth 14.5~m \\
    Cut-off pile & $\Phi$600@400~mm, length 20.0~m \\
    Capping beam & 700~mm$\times$500~mm reinforced-concrete capping beam \\
    First RC waling & 500~mm$\times$500~mm, elevation $-$0.25~m \\
    First RC strut & 500~mm$\times$500~mm, elevation $-$0.25~m, horizontal spacing 5.0~m \\
    Second RC waling & 500~mm$\times$500~mm, elevation $-$5.0~m \\
    Second RC strut & 500~mm$\times$500~mm, elevation $-$5.0~m, horizontal spacing 5.0~m \\
    Steel column & $\Phi$500$\times$16, spacing 5.0~m \\
    Column pile & $\Phi$1000~mm bored pile, embedment depth 8.0~m, horizontal spacing 5.0~m \\
    Basal reinforcement & Depth 1.5~m \\
    Shotcrete layer & C20 shotcrete, 100~mm thick \\
    Steel mesh & $\Phi$6@200$\times$200~mm \\
    \bottomrule
  \end{tabular}
\end{table}

\paragraph{Design Drawing}\mbox{}

\begin{figure}[H]
  \centering
  \includegraphics[width=0.62\textwidth]{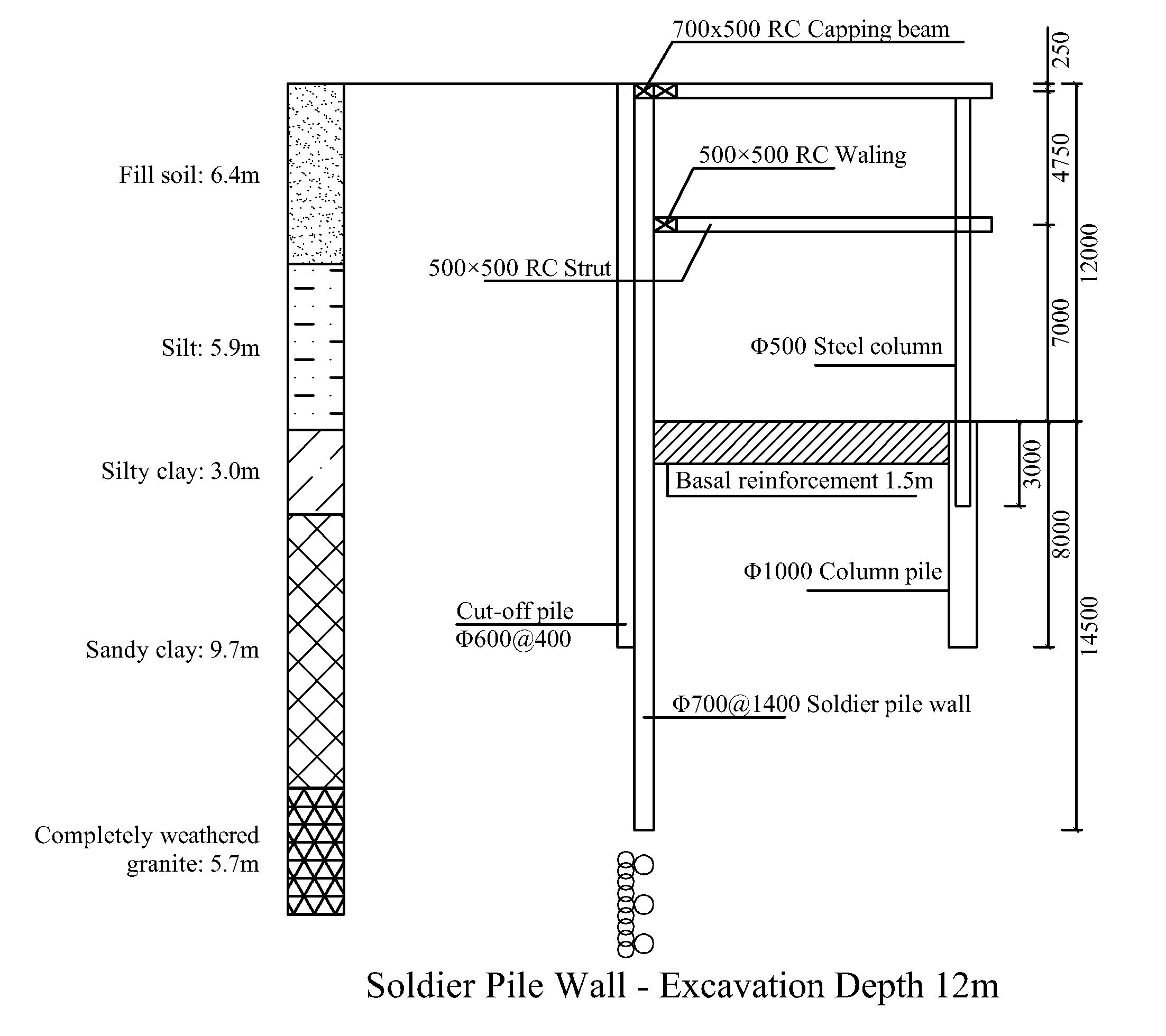}
  \caption{Design Drawing of the Soldier Pile Wall}
  \label{fig:r-soldier-drawing}
\end{figure}

\paragraph{Stability and Deformation Checks}\mbox{}

\medskip\noindent\textbf{(1) Anti-uplift Stability Check}\nopagebreak

The calculation formula is given in the diaphragm wall scheme.

Anti-uplift Stability Check Result:

\begin{results}
  \item Center coordinates: (0.000, 5.000)
  \item Slip radius: 21.500~m
  \item Start coordinates: ($-$21.500, 5.000)
  \item Exit coordinates: (20.329, 12.000)
  \item Resisting force: 5,310.076~kN
  \item Driving force: 2,350.7~kN
  \item Safety factor: 2.259
  \item Limit: 2.200
  \item Result: Satisfactory
\end{results}

\begin{figure}[H]
  \centering
  \includegraphics[width=0.62\textwidth]{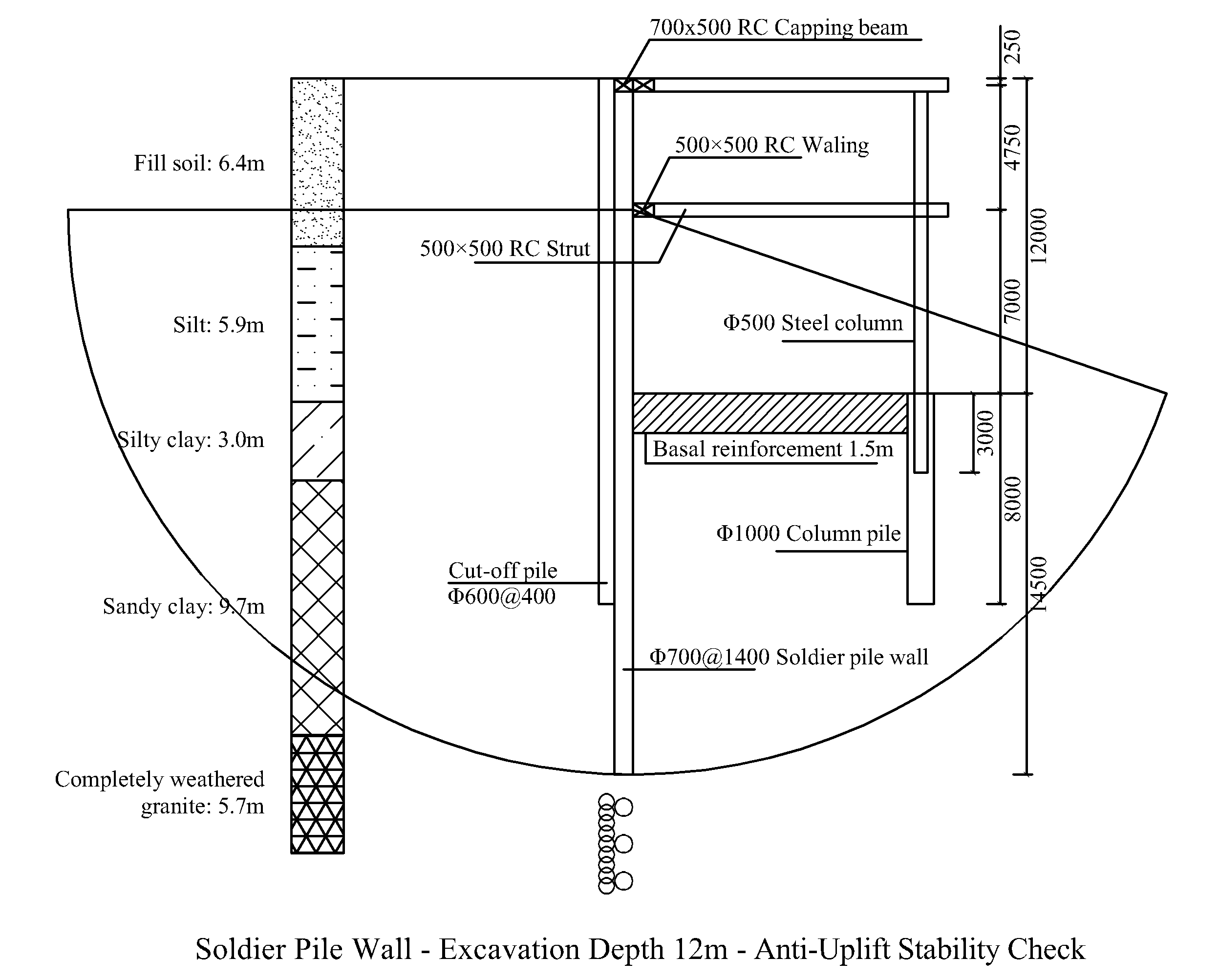}
  \caption{Anti-Uplift Stability Check Drawing for Soldier Pile Wall}
  \label{fig:r-soldier-uplift}
\end{figure}

\medskip\noindent\textbf{(2) Overall Stability Check}\nopagebreak

The calculation formula is given in the diaphragm wall scheme.

Overall Stability Check Result

\begin{results}
  \item Center coordinates: (4.260, $-$0.342)
  \item Slip radius: 30.227~m
  \item Start coordinates: ($-$25.965, 0.000)
  \item Exit coordinates: (31.852, 12.000)
  \item Resisting force: 6,396.01~kN
  \item Driving force: 3,130.18~kN
  \item Safety factor: 2.043
  \item Limit: 1.350
  \item Result: Satisfactory
\end{results}

\begin{figure}[H]
  \centering
  \includegraphics[width=0.82\textwidth]{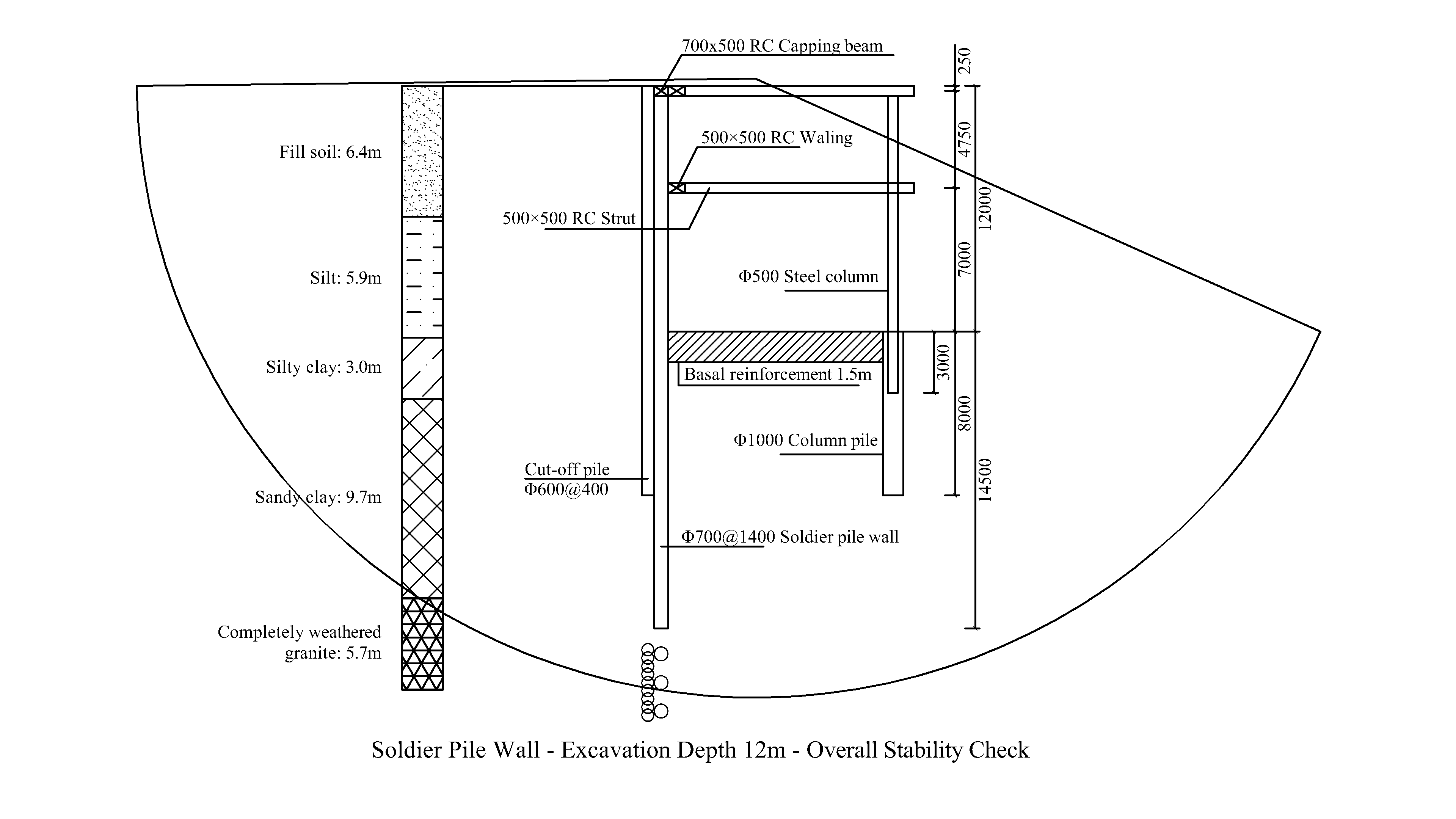}
  \caption{Overall Stability Check Drawing for Soldier Pile Wall}
  \label{fig:r-soldier-overall}
\end{figure}

\medskip\noindent\textbf{(3) Embedment Stability Check}\nopagebreak

The calculation formula is given in the diaphragm wall scheme.

Embeddment Stability Check Result:

Limit: 1.25

Stage 1: Excavation to 1.2~m (before first strut installation)
\[
  M_{\text{active}} = 28{,}065.85~\text{kN$\cdot$m/m}, \qquad M_{\text{passive}} = 118{,}626.86~\text{kN$\cdot$m/m}
\]
$K = 4.227$, result: satisfactory

Stage 2: After first strut installation (depth 0.2~m)
\[
  M_{\text{active}} = -41{,}099.60~\text{kN$\cdot$m/m}, \qquad M_{\text{passive}} = -246{,}745.00~\text{kN$\cdot$m/m}
\]
$K = 6.004$, result: satisfactory

Stage 3: Excavation to 6.0~m (before second strut installation)
\[
  M_{\text{active}} = -42{,}999.94~\text{kN$\cdot$m/m}, \qquad M_{\text{passive}} = -184{,}580.70~\text{kN$\cdot$m/m}
\]
$K = 4.293$, result: satisfactory

Stage 4: After second strut installation (depth 5.0~m)
\[
  M_{\text{active}} = -29{,}889.29~\text{kN$\cdot$m/m}, \qquad M_{\text{passive}} = -137{,}642.28~\text{kN$\cdot$m/m}
\]
$K = 4.605$, result: satisfactory.

Stage 5: Final excavation to 12.0~m
\[
  M_{\text{active}} = -31{,}756.79~\text{kN$\cdot$m/m}, \qquad M_{\text{passive}} = -90{,}829.91~\text{kN$\cdot$m/m}
\]
$K = 2.860$, result: satisfactory.

The minimum safety factor is $K_{\min} = 2.860$, controlled by final excavation to 12.0~m. The requirement is satisfied.

\medskip\noindent\textbf{(4) Seepage Stability Check}\nopagebreak

Seepage Stability Check Result:

\begin{results}
  \item Seepage resistance: 153.912~kN
  \item Seepage driving force: 91.5~kN
  \item Safety factor: 1.682
  \item Limit: 1.600
  \item Result: Satisfactory
\end{results}

\medskip\noindent\textbf{(5) Horizontal Pile Displacement Check}\nopagebreak

The calculation formula is given in the diaphragm wall scheme.

\noindent\textit{[Excavation to 1.2~m, before/after first strut installation]}\nopagebreak
\begin{results}
  \item Pile-top displacement: 0.06~mm \textbar{} absolute value 0.06~mm
  \item Maximum inward displacement: 0.62~mm @ $z$ = 8.30~m \textbar{} maximum outward displacement: $-$0.03~mm @ $z$ = 14.70~m
\end{results}

\noindent\textit{[Excavation to 6.0~m, before/after second strut installation]}\nopagebreak
\begin{results}
  \item Pile-top displacement: 0.32~mm \textbar{} absolute value 0.32~mm
  \item Maximum inward displacement: 27.72~mm @ $z$ = 5.90~m \textbar{} maximum outward displacement: $-$0.56~mm @ $z$ = 14.80~m
\end{results}

\noindent\textit{[Final excavation to 12.0~m]}\nopagebreak
\begin{results}
  \item Pile-top displacement: $-$0.94~mm \textbar{} absolute value 0.94~mm
  \item Maximum inward displacement: 44.72~mm @ $z$ = 8.20~m \textbar{} maximum outward displacement: $-$0.94~mm @ $z$ = 0.00~m
\end{results}

The final excavation controls. The controlling pile-top displacement is 0.94~mm, not greater than the 30.00~mm limit; therefore, the stated control criterion is satisfied

\begin{figure}[H]
  \centering
  \includegraphics[width=0.62\textwidth]{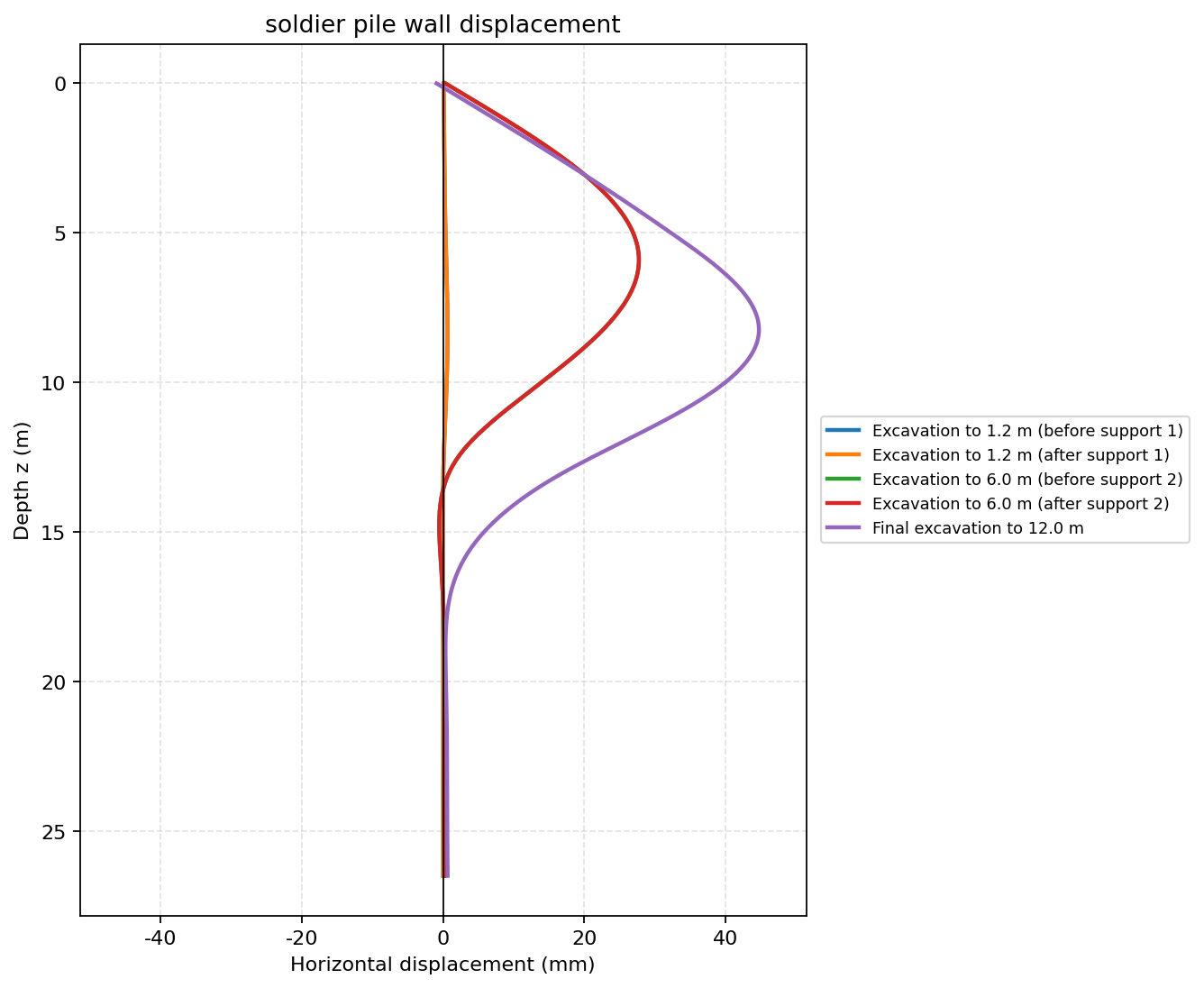}
  \caption{Horizontal Pile Displacement Curve for Soldier Pile Wall}
  \label{fig:r-soldier-displacement}
\end{figure}

\medskip\noindent\textbf{(6) Ground Surface Settlement Check}\nopagebreak

The calculation formula is given in the diaphragm wall scheme.

\noindent\textit{[Excavation to 1.2~m, before/after first strut installation]}\nopagebreak
\begin{results}
  \item Maximum settlement: 0.34~mm @ $x$ = 9.47~m \textbar{} influence width 19.39~m
\end{results}

\noindent\textit{[Excavation to 6.0~m, before/after second strut installation]}\nopagebreak
\begin{results}
  \item Maximum settlement: 17.84~mm @ $x$ = 9.66~m \textbar{} influence width 19.39~m
\end{results}

\noindent\textit{[Final excavation to 12.0~m]}\nopagebreak
\begin{results}
  \item Maximum settlement: 33.61~mm @ $x$ = 9.71~m \textbar{} influence width 19.39~m
\end{results}

Final excavation controls. The maximum settlement of 33.61~mm is not greater than the 35.00~mm limit; therefore, the requirement is satisfied.

\begin{figure}[H]
  \centering
  \includegraphics[width=0.68\textwidth]{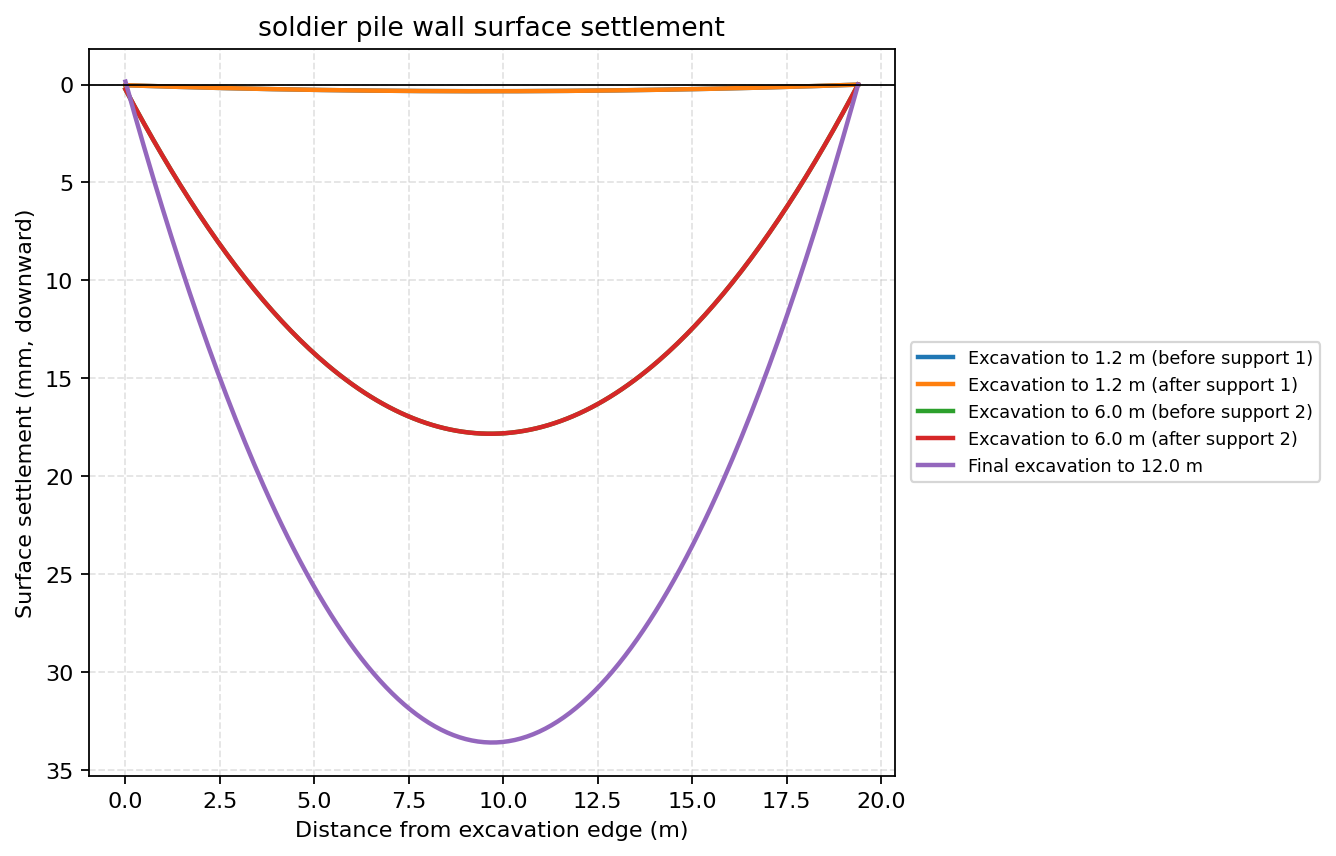}
  \caption{Surface Settlement Curve for Soldier Pile Wall Support}
  \label{fig:r-soldier-settlement}
\end{figure}

\paragraph{Cost Analysis}\mbox{}

\begin{table}[H]
  \centering
  \caption{Cost Analysis of the Soldier Pile Wall}
  \label{tab:r-cost-soldier}
  \small
  \begin{tabular}{@{}lllrr@{}}
    \toprule
    Item & Specification & Unit & \makecell[r]{Unit Price\\(CNY)} & \makecell[r]{Total\\(CNY/m)} \\
    \midrule
    Soldier pile wall & $\Phi$700@1400~mm, 26.5~m long & m\textsuperscript{3} & 1,200 & 11,655.31 \\
    Cut-off pile & $\Phi$600@400~mm, 20.0~m long & m\textsuperscript{3} & 300 & 8,831.75 \\
    RC struts & 500~mm$\times$500~mm$\times$2 levels & m\textsuperscript{3} & 1,200 & 1,760.00 \\
    RC Waling & 500~mm$\times$500~mm$\times$2 levels & m\textsuperscript{3} & 1,200 & 600.00 \\
    Steel column & $\Phi$500~mm$\times$16~mm & m & 9.5 & 1,600.00 \\
    Column pile & $\Phi$1000~mm, 8.0~m long & m\textsuperscript{3} & 850 & 1,884.96 \\
    RC Capping beam & 700~mm$\times$500~mm & m\textsuperscript{3} & 1,200 & 420.00 \\
    Shotcrete & 100~mm thick & m\textsuperscript{2} & 40 & 1,056.00 \\
    Steel mesh & $\Phi$6@200$\times$200 & m\textsuperscript{2} & 10 & 240.00 \\
    Basal reinforcement & Depth 1.5~m & m\textsuperscript{3} & 300 & 4,500.00 \\
    \midrule
    Total &  &  &  & 32,548.01 \\
    \bottomrule
  \end{tabular}
\end{table}

\subsection{Scheme Comparison and Recommendations}
\label{app:report-ch3}

\subsubsection{Evaluation Criteria}

\begin{table}[H]
  \centering
  \caption{Weights of Evaluation Criteria for Scheme Comparison}
  \label{tab:r-weights}
  \small
  \begin{tabular}{@{}llll@{}}
    \toprule
    Criterion & Weight & Subcriterion & Weight \\
    \midrule
    Safety C1 & 60\% & Soil conditions SC11 & 15\% \\
     &  & Groundwater level SC12 & 15\% \\
     &  & Adaptability to excavation depth SC13 & 15\% \\
     &  & Stability SC14 & 20\% \\
     &  & Deformation SC15 & 20\% \\
     &  & Adjacent structures SC16 & 15\% \\
    \midrule
    Cost C2 & 30\% & Construction cost SC21 & 60\% \\
     &  & Construction duration SC22 & 40\% \\
    \midrule
    Environmental impact C3 & 10\% & Air pollution SC31 & 30\% \\
     &  & Noise SC32 & 30\% \\
     &  & Vibration SC33 & 40\% \\
    \bottomrule
  \end{tabular}
\end{table}

\subsubsection{Diaphragm Wall Analysis}

\medskip\noindent\textbf{Safety (C1)}

Soil conditions (SC11), Score: 4, High stiffness and continuity suit the thick soft silt, but large rock fragments in the heterogeneous fill soil may hinder trenching..

Groundwater level (SC12), Score: 5, The continuous wall provides the most reliable cut-off for the site's high groundwater conditions.

Adaptability to excavation depth (SC13), Score: 4, The continuous wall has high bending stiffness and structural continuity, making it highly suitable for deep excavations.

Stability (SC14), Score: 4, Overall stability = 2.041, embedment stability = 2.956, anti-uplift stability = 2.501, and seepage stability = 2.331. All exceed their limits. The anti-uplift safety factor is the highest among the three schemes.

Deformation (SC15), Score: 3, Wall-top displacement = 0.67~mm, maximum wall displacement = 28.33~mm, and maximum ground surface settlement = 25.10~mm. Deformation control is moderate.

Adjacent structures (SC16), Score: 3, Ground surface settlement of 25.10~mm has a moderate effect on nearby structures and the underlying Metro Line 1. Routine monitoring is required.

The C1 score is $4 \times 0.15 + 5 \times 0.15 + 4 \times 0.15 + 4 \times 0.20 + 3 \times 0.20 + 3 \times 0.15 = 3.80$.

\medskip\noindent\textbf{Cost (C2)}

Construction cost (SC21), Score: 2, CNY 44,561.41 per meter is the highest cost among the three schemes.

Construction duration (SC22), Score: 2, Trenching, slurry support, reinforcement-cage lifting, and concrete placement result in the longest construction duration.

The C2 score is $2 \times 0.60 + 2 \times 0.40 = 2.00$.

\medskip\noindent\textbf{Environmental Impact (C3)}

Air pollution (SC31), Score: 3, Slurry preparation, transport, and concrete placement create moderate pollution and require substantial slurry management.

Noise (SC32), Score: 3, Trenching, lifting, and concrete equipment produce approximately 75--85~dB.

Vibration (SC33), Score: 4, The trenching process produces very little vibration.

The C3 score is $3 \times 0.30 + 3 \times 0.30 + 4 \times 0.40 = 3.40$.

The overall score for diaphragm wall support is $3.80 \times 0.6 + 2.00 \times 0.3 + 3.40 \times 0.1 = 3.22$.

\subsubsection{Secant Pile Wall Analysis}

\medskip\noindent\textbf{Safety (C1)}

Soil conditions (SC11), Score: 4, Overlapping piles provide good continuity in soft silt, although variable fill may affect pile verticality and overlap quality.

Groundwater level (SC12), Score: 4, The overlapping piles provide good water-cutoff performance.

Adaptability to excavation depth (SC13), Score: 4, The overlapping pile provides relatively high stiffness and continuity, making it suitable for deep excavations, though less integral than a diaphragm wall.

Stability (SC14), Score: 4, Overall stability = 2.036, embedment stability = 2.877, anti-uplift stability = 2.330, and seepage stability = 2.476. All exceed their limits. The seepage safety factor is the highest among the three schemes.

Deformation (SC15), Score: 5, Pile-top displacement = 1.95~mm, maximum pile displacement = 20.36~mm, and maximum ground surface settlement = 19.08~mm. These are the best deformation results among the three schemes.

Adjacent structures (SC16), Score: 5, Ground surface settlement of 19.08~mm is the lowest among the three schemes. Effects on nearby structures and the underlying Metro Line 1 are minimized.

The C1 score is $4 \times 0.15 + 4 \times 0.15 + 4 \times 0.15 + 4 \times 0.20 + 5 \times 0.20 + 5 \times 0.15 = 4.35$.

\medskip\noindent\textbf{Cost (C2)}

Construction cost (SC21), Score: 3, CNY 38,554.25 per meter ranks between the other two schemes.

Construction duration (SC22), Score: 3, Pile overlap, verticality, and construction sequence require careful control. The construction duration is moderate.

The C2 score is $3 \times 0.60 + 3 \times 0.40 = 3.00$.

\medskip\noindent\textbf{Environmental Impact (C3)}

Air pollution (SC31), Score: 3, Continuous operation and casing work create moderate pollution.

Noise (SC32), Score: 2, Continuous construction produces approximately 85--90~dB.

Vibration (SC33), Score: 4, The drilling process produces very little vibration.

The C3 score is $3 \times 0.30 + 2 \times 0.30 + 4 \times 0.40 = 3.10$.

The overall score for secant pile support is $4.35 \times 0.6 + 3.00 \times 0.3 + 3.10 \times 0.1 = 3.82$.

\subsubsection{Soldier Pile Wall Analysis}

\medskip\noindent\textbf{Safety (C1)}

Soil conditions (SC11), Score: 3, The discrete pile arrangement provides less continuous restraint in the thick weak silt than the other two systems.

Groundwater level (SC12), Score: 3, The soldier piles require a separate cut-off pile system, and the seepage safety factor of 1.682 is only slightly above the 1.600 limit.

Adaptability to excavation depth (SC13), Score: 4, The discrete pile has lower overall stiffness and continuity, making it less suitable for deep excavations than continuous wall systems.

Stability (SC14), Score: 3, Overall stability = 2.043, embedment stability = 2.860, anti-uplift stability = 2.259, and seepage stability = 1.682. All exceed their limits, but the seepage reserve is the smallest.

Deformation (SC15), Score: 2, Pile-top displacement is 0.94~mm, but maximum pile displacement reaches 44.72~mm and settlement reaches 33.61~mm, indicating poor overall deformation control.

Adjacent structures (SC16), Score: 2, Ground surface settlement of 33.61~mm requires special monitoring and control for nearby structures and the underlying Metro Line 1.

The C1 score is $3 \times 0.15 + 3 \times 0.15 + 4 \times 0.15 + 3 \times 0.20 + 2 \times 0.20 + 2 \times 0.15 = 2.80$.

\medskip\noindent\textbf{Cost (C2)}

Construction cost (SC21), Score: 5, CNY 32,548.01 per meter is the lowest cost among the three schemes.

Construction duration (SC22), Score: 3, Bored-pile construction is mature, but a separate cut-off pile system is required. The construction duration is moderate.

The C2 score is $5 \times 0.60 + 3 \times 0.40 = 4.20$.

\medskip\noindent\textbf{Environmental Impact (C3)}

Air pollution (SC31), Score: 3, Drilling, spoil disposal, concrete work, and vehicle transport create moderate pollution.

Noise (SC32), Score: 3, Bored-pile construction produces approximately 75--85~dB.

Vibration (SC33), Score: 4, The bored-pile process produces very little vibration.

The C3 score is $3 \times 0.30 + 3 \times 0.30 + 4 \times 0.40 = 3.40$.

The overall score for soldier pile wall support is $2.80 \times 0.6 + 4.20 \times 0.3 + 3.40 \times 0.1 = 3.26$.

\subsubsection{Optimal Scheme Recommendation}

\begin{table}[H]
  \centering
  \caption{Summary of Overall Scores for the Schemes}
  \label{tab:r-scores}
  \small
  \begin{tabular}{@{\hspace{0pt}}l@{\hspace{8pt}}c@{\hspace{8pt}}c@{\hspace{8pt}}c@{\hspace{8pt}}c@{\hspace{8pt}}c@{}}
    \toprule
    Scheme & Safety C1 (60\%) & Cost C2 (30\%) & Environmental Impact C3 (10\%) & Score & Rank \\
    \midrule
    Secant pile wall & 4.35 & 3.00 & 3.10 & 3.82 & 1 \\
    Soldier pile wall & 2.80 & 4.20 & 3.40 & 3.26 & 2 \\
    Diaphragm wall & 3.80 & 2.00 & 3.40 & 3.22 & 3 \\
    \bottomrule
  \end{tabular}
\end{table}

The comparison shows that the secant pile wall scheme has the highest overall score of 3.82 and the best safety performance. Its principal advantages are: strong deformation control, with maximum settlement of only 19.08~mm and the smallest effect on the underlying Metro Line 1 and nearby construction; reliable stability, with all four safety factors meeting the applicable requirements and the highest seepage safety factor of 2.476; continuous water cut-off and strong adaptability to silt under high groundwater and tidal influence; and a reasonable cost of CNY 38,554.25 per meter, approximately 5\% less than the diaphragm wall scheme.

\bigskip
\suppfile{Prompt and Agent Skills}{S}{S}
\label{supp:3}
Supplementary File~\ref{supp:3} is provided as an ancillary file (\path{Supplementary_File_3_Prompt_and_Agent_Skills.pdf}).

\end{document}